\documentclass[aps,prl,reprint,superscriptaddress,floatfix]{revtex4-2}

\usepackage{amsmath,amssymb,bm,graphicx,xcolor}
\usepackage[hypertexnames=false,colorlinks=true,citecolor=blue,linkcolor=blue,urlcolor=blue]{hyperref}
\usepackage{placeins,etoolbox}
\let\originalfloatpagefraction\floatpagefraction
\AtBeginDocument{%
  \edef\restorepenalties{\clubpenalty=\the\clubpenalty\relax
                         \widowpenalty=\the\widowpenalty\relax}%
}
\renewcommand{\floatpagefraction}{.5}
\AtBeginDocument{\clubpenalty=10000\widowpenalty=10000}

\begin{document}
% Save commands disabled by the first REVTeX title block.
\let\savedauthor\author
\let\savedaffiliation\affiliation
\let\savedthanks\thanks
\let\savedemail\email
\let\savedmaketitle\maketitle
\makeatletter
\let\auto@bib@innerbib\@empty
\makeatother

% Main text
\title{
Correlated electronic structure and high-temperature \texorpdfstring{$d$}{d}-wave pairing in pressurized infinite-layer \texorpdfstring{LaNiO$_2$}{LaNiO2} single crystals
}

\author{Zhongshan Yang}
\thanks{These authors contributed equally to this work.}
\affiliation{State Key Laboratory of Quantum Functional Materials, Department of Physics, and Guangdong Basic Research Center of Excellence for Quantum Science, Southern University of Science and Technology, Shenzhen 518055, China}

\author{Weiyi Guo}
\thanks{These authors contributed equally to this work.}
\affiliation{Institute of Physics, University of Amsterdam and European Theoretical Spectroscopy Facility, Science Park 904, 1098 XH Amsterdam, The Netherlands}

\author{Yichen Hua}
\thanks{These authors contributed equally to this work.}
\affiliation{State Key Laboratory of Quantum Functional Materials, Department of Physics, and Guangdong Basic Research Center of Excellence for Quantum Science, Southern University of Science and Technology, Shenzhen 518055, China}
\affiliation{Quantum Science Center of Guangdong-Hong Kong-Macao Greater Bay Area, Shenzhen 518045, China}

\author{Wei-Qiang Chen}
\email{chenwq@sustech.edu.cn}
\affiliation{State Key Laboratory of Quantum Functional Materials, Department of Physics, and Guangdong Basic Research Center of Excellence for Quantum Science, Southern University of Science and Technology, Shenzhen 518055, China}
\affiliation{Quantum Science Center of Guangdong-Hong Kong-Macao Greater Bay Area, Shenzhen 518045, China}
\affiliation{Shenzhen Key Laboratory of Advanced Quantum Functional Materials and Devices, Southern University of Science and Technology, Shenzhen 518055, China}

\author{Changming Yue}
\email{yuecm@sustech.edu.cn}
\affiliation{State Key Laboratory of Quantum Functional Materials, Department of Physics, and Guangdong Basic Research Center of Excellence for Quantum Science, Southern University of Science and Technology, Shenzhen 518055, China}
\affiliation{Quantum Science Center of Guangdong-Hong Kong-Macao Greater Bay Area, Shenzhen 518045, China}

\begin{abstract}
The resistive onset temperature for superconductivity in bulk LaNiO$_2$ single crystals reaches 96~K at 56.9~GPa, a record for infinite-layer nickelates. The onset temperature shows no sign of saturation.
To investigate how pressure promotes pairing at fixed stoichiometry, we construct a pressure-dependent single-band Hubbard model using Wannier functions and the constrained random phase approximation (cRPA). From 0 to 45.5~GPa, self-doping more than doubles the hole density in the Ni $d_{x^2-y^2}$ band while $U/t$ decreases from 6.80 to 5.43. Dynamical mean-field theory (DMFT) reveals intermediate correlations, a sizable quasiparticle weight, and a fluctuating local moment. The fluctuation-exchange approximation (FLEX) predicts a G-type antiferromagnetic instability at ambient pressure. At 29.8~GPa, antiferromagnetic fluctuations are much stronger at $q_z=\pi/c$ than at $q_z=0$. Scattering near $(\pi/a,\pi/a,\pi/c)$ connects regions of opposite gap sign on different $k_z$ planes. The leading $d_{x^2-y^2}$ pairing eigenvalue approaches unity near 100~K. These results identify a three-dimensional magnetic scattering channel that favors pairing in pressurized bulk LaNiO$_2$.
\end{abstract}
\maketitle

\paragraph*{Introduction.}
Wang \textit{et al.}~\cite{bulk} reported pressure-induced superconductivity in bulk LaNiO$_2$ single crystals. The resistive onset temperature rises from 18~K at 20.8~GPa to a record 96~K at 56.9~GPa without apparent saturation. This is the first report of a superconducting onset above the boiling point of liquid nitrogen in a bulk infinite-layer (112) nickelate. At 56.9~GPa, the resistance vanishes at 28~K. Since its discovery in Sr-doped NdNiO$_2$ films~\cite{li,dome}, superconductivity has been observed in several other 112 films~\cite{osada,reviewExp,sm}, although early searches in powders and bulk crystals found no transition~\cite{powderLi,powderWang,puphal}. Pressure enhances $T_c$ in Sr-doped Pr-, Nd-, and La-based films~\cite{pr,ndfilm,sun} and raises the onset temperature to about 74~K in freestanding Nd- and La-based membranes~\cite{lee,cai}. How pressure reshapes the electronic structure of stoichiometric LaNiO$_2$ and why $T_c$ rises so rapidly remain open questions.

\begin{figure*}[t]
\centering
\includegraphics[width=.90\textwidth,trim=18.24bp 37.44bp 82.08bp 12.48bp,clip]{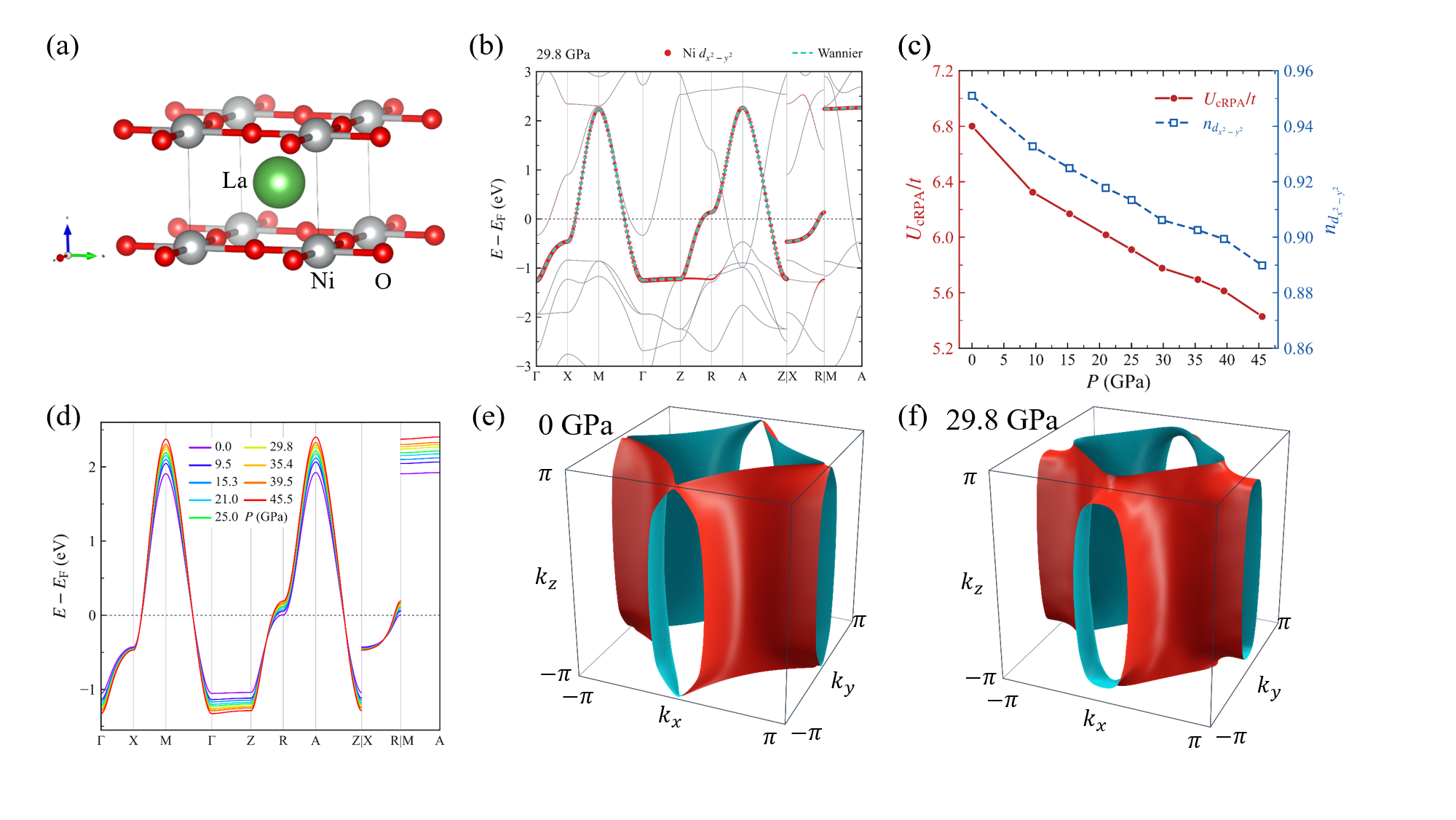}
\caption{Electronic structure of bulk LaNiO$_2$ under pressure.
(a) Infinite-layer crystal structure.
(b) DFT bands (gray) at 29.8~GPa. Red marker sizes indicate the Ni $d_{x^2-y^2}$ orbital weight. The dashed cyan curve shows the single-band Wannier interpolation.
(c) Ratio $U_{\rm cRPA}/t$ of the screened on-site repulsion to the in-plane nearest-neighbor hopping (red circles, left axis) and Wannier band filling $n$ (blue squares, right axis).
(d) Wannier dispersion from 0 to 45.5~GPa.
(e),(f) Fermi surfaces of the Wannier band at 0 and 29.8~GPa, respectively.}
\label{fig:bands}
\end{figure*}

The nominal $3d^9$ configuration of Ni$^{+}$ resembles that of Cu in the parent cuprates~\cite{anisimov,botana,reviewTheory}. In nickelates, the O $2p$ levels lie farther below the Fermi level than in cuprates, and additional bands form electron pockets~\cite{botana,hepting,karp}. These pockets have rare-earth $5d$ and interstitial character~\cite{nomura,electride,electrideExp} and leave holes in the Ni $d_{x^2-y^2}$ band at stoichiometry~\cite{zhang,kitatani}. Multiband theories allow the pockets to participate in pairing~\cite{twogap,jakubczyk}. Single-band models account for these pockets by adjusting the Ni band filling~\cite{kitatani,worm,kang}.

In LaNiO$_2$, hydrostatic compression up to 15~GPa enhances self-doping, broadens the band, and strengthens superexchange~\cite{sharmaPressure}, while uniaxial compression along $c$ can alter the topology of the electron pockets~\cite{rathnayaka}. In undoped PrNiO$_2$, Di Cataldo \textit{et al.}~\cite{dicataldo} predicted $T_c\sim100$~K near 100~GPa owing to enhanced self-doping and hopping. In Sr-doped La and Nd nickelates, enhanced in-plane hopping reduces the ratio $U/t$ of on-site repulsion to nearest-neighbor hopping and can favor pairing~\cite{sun,optimizing,sekiPressure}.

Spin excitations observed in NdNiO$_2$ films and bulk LaNiO$_2$~\cite{lu,bulkrixs} motivate a closer look at magnetic correlations. Dynamical mean-field theory (DMFT)~\cite{infd,impurity,dmft} and its cluster and diagrammatic extensions~\cite{RMP_cluster,RMP_nonlocal} reveal short-range antiferromagnetic correlations in LaNiO$_2$~\cite{ortizLa,klettCDMFT}. Spin fluctuations favor $d_{x^2-y^2}$ pairing in models of Nd-based nickelates~\cite{kitatani,worm,wuRPA}. For La$_{0.8}$Sr$_{0.2}$NiO$_2$ membranes, Zhang \textit{et al.}~\cite{zhangPressure} found pronounced $k_z$ dispersion but a spin response that depends only weakly on the out-of-plane momentum transfer $q_z$. 

Using the measured lattice constants of bulk LaNiO$_2$~\cite{bulk}, we construct a single-band Hubbard model for the Ni $d_{x^2-y^2}$ orbital at each pressure.
From 0 to 45.5~GPa, hole self-doping increases from 0.05 to 0.11 holes per Ni and $U/t$ falls from 6.8 to 5.4.
DMFT yields intermediate correlations, a sizable quasiparticle weight ($Z\simeq0.35$--$0.49$), and a small effective local moment. The zero-frequency damping decreases under pressure. Within the fluctuation-exchange approximation (FLEX)~\cite{flex,bickers,bickers2,esirgen,flexdw}, antiferromagnetic fluctuations mediate nodal $d_{x^2-y^2}$ pairing. These fluctuations depend strongly on $q_z$ and peak at $\mathbf Q=(\pi/a,\pi/a,\pi/c)$.

\begin{table}[ht]
\caption{Single-band parameters for bulk LaNiO$_2$ [Eq.~\eqref{eq:model}]. The in-plane nearest- and next-nearest-neighbor hoppings $t$ and $t'$, nearest-neighbor interlayer hopping $t_z$, and screened on-site repulsion $U_{\rm cRPA}$ are in eV. The filling $n$ counts electrons per Ni $d_{x^2-y^2}$ orbital.}
\label{tab:TabeI}
\setlength{\tabcolsep}{3pt}
\begin{ruledtabular}
\begin{tabular}{cccccc}
$P$ (GPa) & $t$ & $t'$ & $t_z$ & $U_{\rm cRPA}$ & $n$ \\
\hline
$0$ & $0.356$ & $-0.095$ & $0.040$ & $2.420$ & $0.951$ \\
$9.5$ & $0.383$ & $-0.099$ & $0.048$ & $2.419$ & $0.933$ \\
$15.3$ & $0.392$ & $-0.100$ & $0.051$ & $2.421$ & $0.925$ \\
$21$ & $0.402$ & $-0.102$ & $0.054$ & $2.420$ & $0.918$ \\
$25$ & $0.409$ & $-0.103$ & $0.056$ & $2.419$ & $0.913$ \\
$29.8$ & $0.418$ & $-0.104$ & $0.058$ & $2.417$ & $0.906$ \\
$35.4$ & $0.424$ & $-0.105$ & $0.059$ & $2.414$ & $0.903$ \\
$39.5$ & $0.430$ & $-0.106$ & $0.061$ & $2.411$ & $0.899$ \\
$45.5$ & $0.442$ & $-0.108$ & $0.064$ & $2.399$ & $0.890$ \\
\end{tabular}
\end{ruledtabular}
\end{table}

\paragraph*{Methods.}
For each measured crystal structure~\cite{bulk}, we use density functional theory (DFT) to calculate the bands and downfold them onto a single Ni $d_{x^2-y^2}$ Wannier orbital. The resulting dispersion closely follows the Ni $d_{x^2-y^2}$ weight in the DFT bands [Fig.~\ref{fig:bands}(b)].
The single-band model excludes the interstitial $s$ and La $d_{z^2}$ orbitals~\cite{nomura} but retains their contribution to hole self-doping through the filling $n=(2/N_k)\sum_{\mathbf k}\Theta(E_F-\epsilon^{\rm W}_{\mathbf k})$. Here $E_F$ is the DFT Fermi energy, $N_k$ is the number of momenta, and the factor of two accounts for spin degeneracy. The Wannier dispersion $\epsilon^{\rm W}_{\mathbf k}$ includes all intralayer and interlayer hoppings.

We calculate the screened on-site interaction $U=U_{\rm cRPA}$ using cRPA~\cite{crpa}. The single-band Hubbard Hamiltonian is
\begin{equation}
H=\sum_{\mathbf k\sigma}(\epsilon^{\rm W}_{\mathbf k}-\mu)c^\dagger_{\mathbf k\sigma}c_{\mathbf k\sigma}
+U\sum_i n_{i\uparrow}n_{i\downarrow}.
\label{eq:model}
\end{equation}

We use DMFT to study electronic renormalization and local spin fluctuations under pressure, allowing for both paramagnetic (PM) and G-type antiferromagnetic (G-AFM) solutions. The intermediate correlation strength motivates our use of FLEX to investigate spin-fluctuation-mediated pairing. Unless otherwise stated, all DMFT and FLEX calculations are performed at $T=100$~K. We also compute the leading singlet pairing eigenvalue $\lambda$ at 100~K using the ladder dynamical vertex approximation (D$\Gamma$A). Further details, including the ladder D$\Gamma$A calculation in Sec.~S4, are given in the Supplemental Material (SM)~\cite{supplemental}, which includes Refs.~\cite{KRESSE199615,vasp,PhysRevB.59.1758,PhysRevB.50.17953,PhysRevLett.77.3865,wannorig,wann,pizzi2020,marzari2012,Qiao2023Projectability,crpaw,triqs,werner,cthybg,gull2011,cthyb,bulla1998,hafermann2012ie,cthybWGDev,boehnke2011legendre,silver1990,jarrell1996,triqsMaxent,PhysRevB.96.155128,ctsegKavokine2025,glass,Toschi2007DGA,Rubtsov2005CTINT,triqsCtint,strand_tprf,TPRFnotation,Kaye2022DLR,cppdlr2024,PhysRevB.111.035135,WentzellBarbone2025CTQMC,Kaye2026CTQMC,ctintDLRDev,xsimd,Barnett2019FINUFFT,DGAmoreCode,Peil2025,vanLoonStrand2024,Wallerberger2019,Kitatani2019Pairing}.

\paragraph*{Pressure dependence of the model.}
Table~\ref{tab:TabeI} lists the main hopping amplitudes, $U_{\rm cRPA}$, and the filling $n$. From 0 to 45.5~GPa, $U_{\rm cRPA}/t$ falls from 6.80 to 5.43, primarily because $t$ increases by about 24\% while $U_{\rm cRPA}$ decreases only slightly. Single-band models of HgBa$_2$CuO$_4$ and La$_2$CuO$_4$ yield $U/|t|\approx9.48$ and 10.4, respectively~\cite{cRPA_Cuprate_2018,cRPA_Cuprates_2022}, suggesting weaker electronic correlations in bulk LaNiO$_2$ than in either cuprate.
The filling decreases from 0.951 to 0.890, so the hole density more than doubles from 4.9\% to 11.0\% [Fig.~\ref{fig:bands}(c) and Table~\ref{tab:TabeI}]. Pressure similarly reduces $U/t$ and enhances self-doping in PrNiO$_2$~\cite{dicataldo} and La$_{0.8}$Sr$_{0.2}$NiO$_2$~\cite{zhangPressure}.
The band energy at $R$ rises from 3 to 189~meV above $E_F$ [Fig.~\ref{fig:bands}(d)]. Between 0 and 29.8~GPa, the Fermi contour contracts near $k_z=\pi/c$, illustrating the pronounced $k_z$ dependence of the Fermi surface [Figs.~\ref{fig:bands}(e) and \ref{fig:bands}(f)].

\noindent\begin{minipage}{\columnwidth}
\makeatletter\def\@captype{figure}\makeatother
\centering
\includegraphics[width=.95\columnwidth]{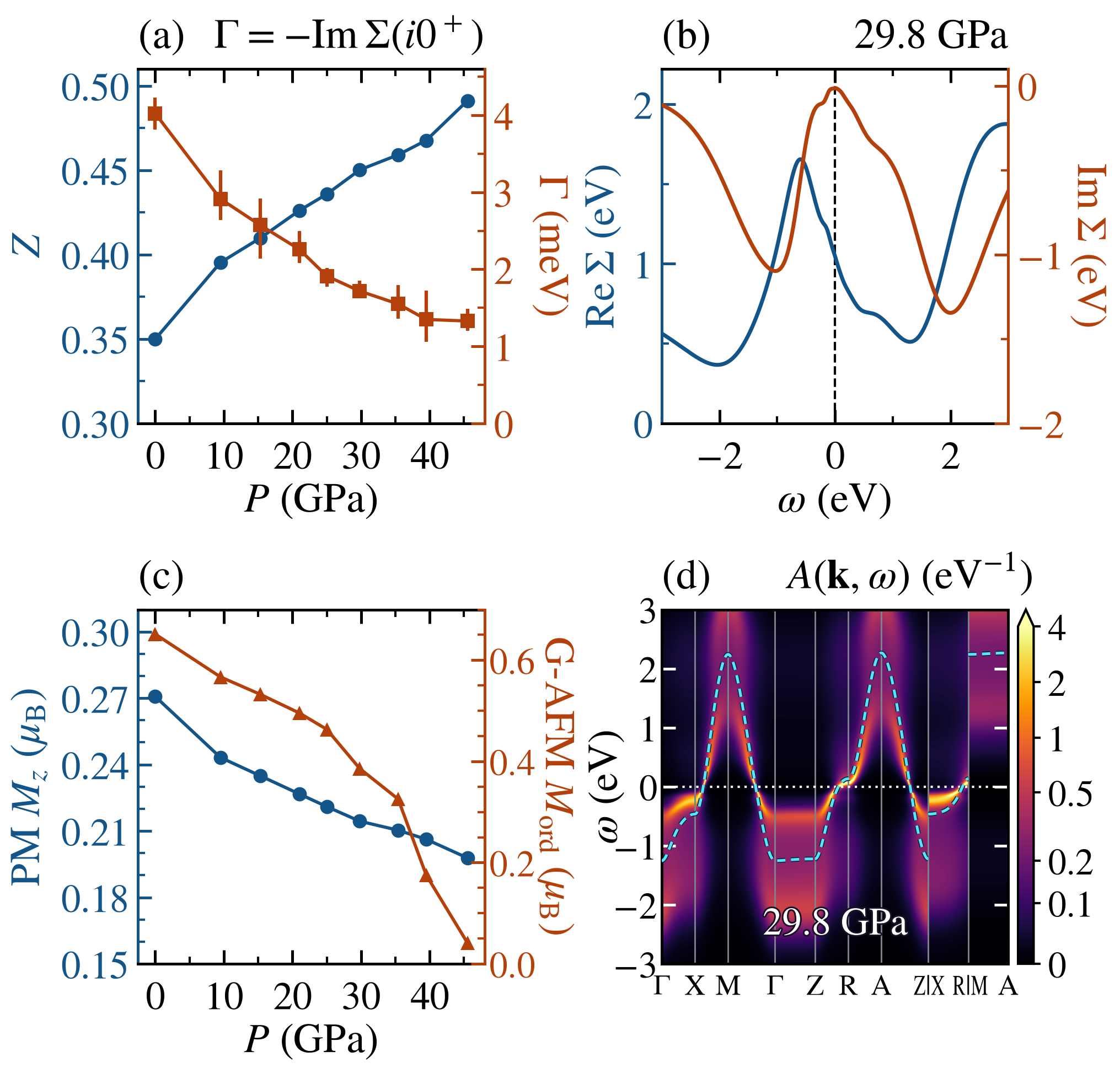}
\caption{DMFT results for bulk LaNiO$_2$ at 100~K. All results refer to the paramagnetic (PM) state except for the G-AFM curve in (c).
(a) Quasiparticle weight $Z$ (blue circles, left axis) and scattering rate $\Gamma=-\mathrm{Im}\,\Sigma(i0^+)$ (orange squares, right axis) from a quartic fit to the first six positive Matsubara points.
(b) Real (blue) and imaginary (orange) parts of the retarded self-energy at 29.8~GPa.
(c) Effective local moment $M_z$ in the PM state (blue circles, left axis) and ordered sublattice moment $M_{\rm ord}$ in the G-AFM solution (orange triangles, right axis). Symbols and bars in (a) and (c) give the mean and range over the last five iterations of each run.
(d) Spectral function at 29.8~GPa. The dashed cyan line shows the bare Wannier dispersion. In (b) and (d), $\omega=0$ marks the Fermi level.}
\label{fig:dmft}
\end{minipage}\par\medskip

\begin{figure}[ht]
\centering
\includegraphics[width=\columnwidth]{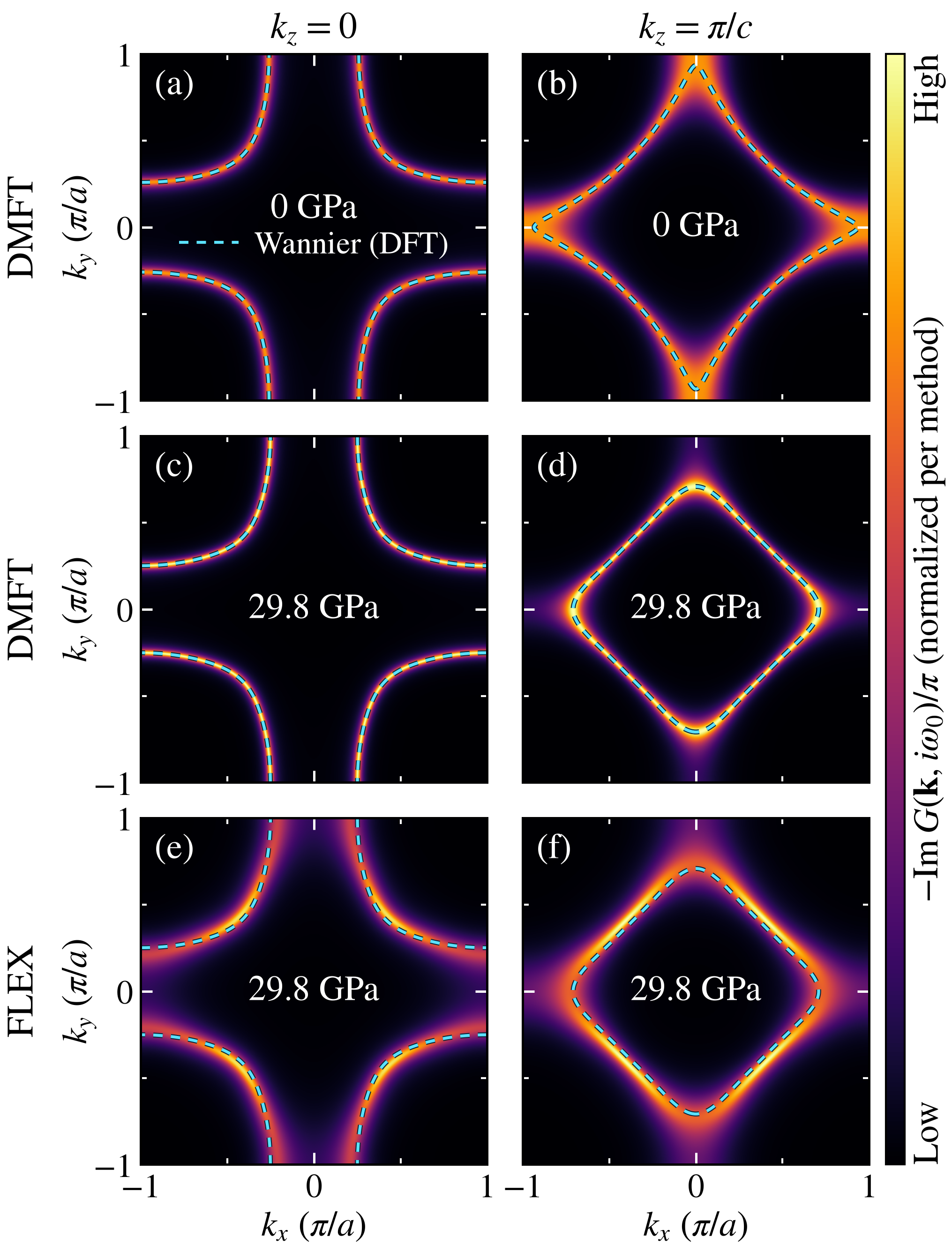}
\caption{Fermi contours of the Ni $d_{x^2-y^2}$ band at 100~K for $k_z=0$ (left) and $k_z=\pi/c$ (right).
Colors show $-\mathrm{Im}\,G(\mathbf k,i\omega_0)/\pi$ at the first Matsubara frequency, normalized separately for each method.
(a),(b) DMFT at 0~GPa. (c),(d) DMFT at 29.8~GPa. (e),(f) FLEX at 29.8~GPa. Dashed cyan lines trace the noninteracting Wannier contours at the corresponding pressure.}
\label{fig:maps}
\end{figure}

\paragraph*{DMFT results.}
As pressure increases from 0 to 45.5~GPa, the quasiparticle weight $Z$ rises from 0.35 to 0.49 and the zero-frequency damping $\Gamma=-\mathrm{Im}\,\Sigma(i0^+)$ falls from 4.02 to 1.33~meV [Fig.~\ref{fig:dmft}(a)]. We extract $Z$ and $\Gamma$ from the slope and intercept at zero frequency of a quartic fit to $\mathrm{Im}\,\Sigma(i\omega_n)$ at the first six positive Matsubara frequencies (SM, Sec.~S2). The estimated mass enhancement $m^*/m_b\simeq Z^{-1}$ falls from 2.9 to 2.0, comparable to values from photoemission on Sr-doped LaNiO$_2$ films~\cite{arpes} and DFT+DMFT calculations~\cite{wangyl2020}. The scattering rate $\Gamma=-\mathrm{Im}\,\Sigma(i0^+)$ decreases continuously from $\sim$ 4 meV to 1.2 meV. 
The quasiparticle half-width $Z\Gamma$ decreases from 1.41 to 0.65~meV over the same pressure range, consistent with enhanced coherence (SM, Fig.~S1).
At 29.8~GPa, $|\mathrm{Im}\,\Sigma^R(\omega)|$ nearly vanishes at the Fermi level, where the spectral function shows a sharp, renormalized band. Peaks in $|\mathrm{Im}\,\Sigma^R(\omega)|$ give rise to Hubbard bands at higher binding energies [Figs.~\ref{fig:dmft}(b) and \ref{fig:dmft}(d)].

In the PM state, the effective local moment is $M_z=2\mu_{\rm B}\sqrt{k_{\rm B}T\chi_{\rm loc}}$, where $\chi_{\rm loc}=\int_0^\beta d\tau\,\langle S_z(\tau)S_z(0)\rangle$ is the static local spin susceptibility, $\beta=1/(k_{\rm B}T)$, and $S_z=(n_\uparrow-n_\downarrow)/2$.
Between 0 and 45.5~GPa, $M_z$ falls from 0.271 to $0.198\,\mu_{\rm B}$ per Ni [Fig.~\ref{fig:dmft}(c)], well below the unscreened single-band Mott limit of $1\,\mu_{\rm B}$. The instantaneous moment $M_{\rm inst}=2\mu_{\rm B}\sqrt{\langle S_z^2\rangle}$ decreases only from 0.885 to $0.848\,\mu_{\rm B}$. The large difference between these moments indicates rapid screening of the local moment (SM, Sec.~S2), as expected in a moderately correlated metal.

In a separate two-sublattice DMFT calculation allowing G-AFM order, the ordered moment $M_{\rm ord}=2\mu_{\rm B}|\langle S_{z,A}\rangle|$ measures the static polarization of sublattice $A$. It decreases continuously from $0.651\,\mu_{\rm B}$ at 0~GPa to $0.041\,\mu_{\rm B}$ at 45.5~GPa [Fig.~\ref{fig:dmft}(c)]. This suppression of static magnetic polarization may favor superconductivity.

We trace the interacting Fermi contours from the maxima of $-\mathrm{Im}\,G(\mathbf k,i\omega_0)/\pi$. The low-energy ridges in the DMFT spectra sharpen under compression. At $k_z=0$, they remain centered on the zone corners [Figs.~\ref{fig:maps}(a) and \ref{fig:maps}(c)]. At $k_z=\pi/c$, broad features near the zone edges at ambient pressure resolve into a closed contour around $Z$ at 29.8~GPa [Figs.~\ref{fig:maps}(b) and \ref{fig:maps}(d)]. At this pressure, the DMFT ridges closely follow the noninteracting Wannier contours in both planes [dashed lines in Figs.~\ref{fig:maps}(c) and \ref{fig:maps}(d)]. FLEX yields similar contours but a more pronounced intensity variations along them, with maxima near the zone diagonals [Figs.~\ref{fig:maps}(e) and \ref{fig:maps}(f)].

\begin{figure}[ht]
\centering
\includegraphics[width=\columnwidth]{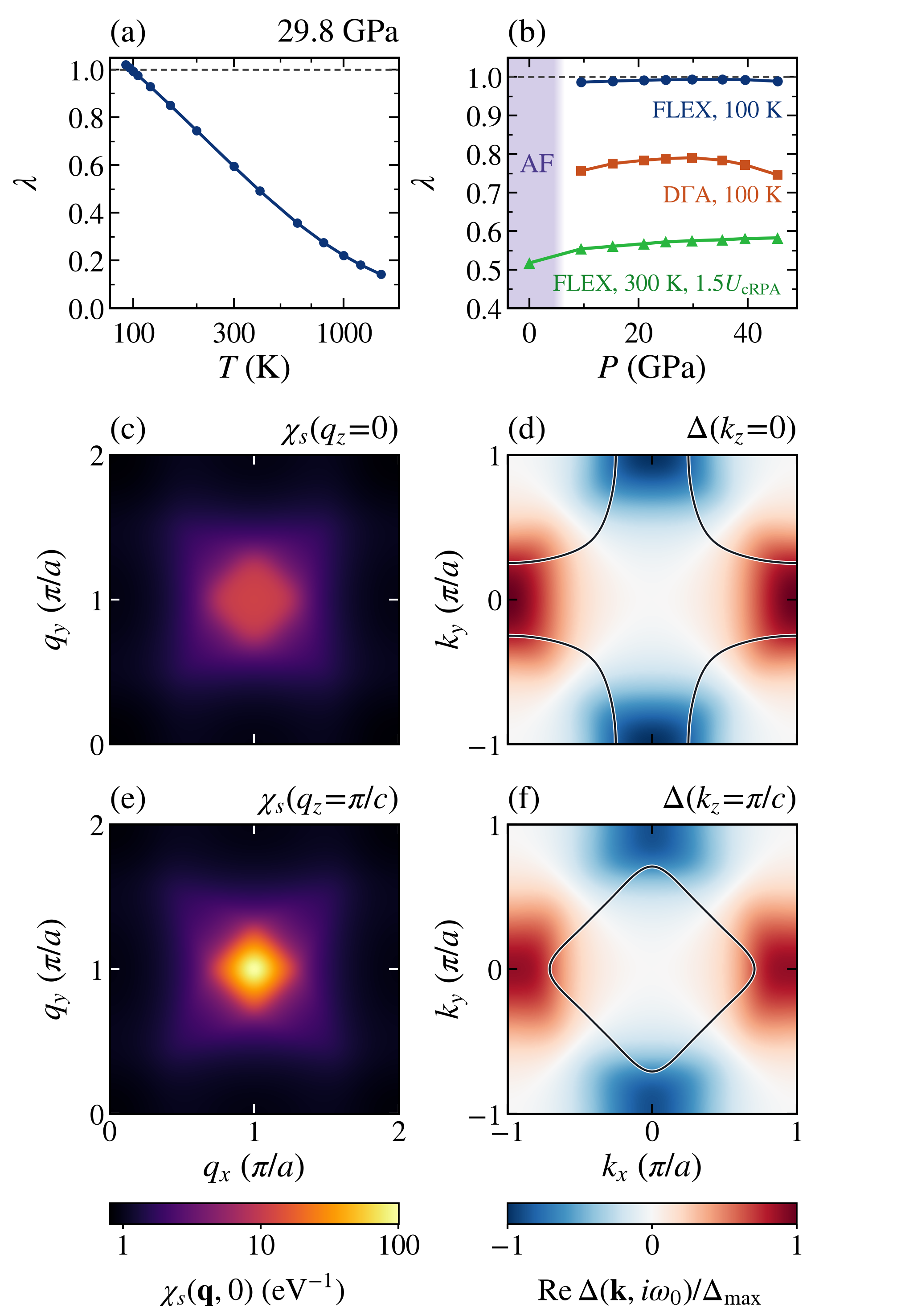}
\caption{Spin fluctuations and pairing in LaNiO$_2$ at $U=U_{\rm cRPA}(P)$ unless otherwise noted.
(a) Leading singlet eigenvalue $\lambda(T)$ from FLEX at 29.8~GPa. Dashed lines in (a) and (b) mark $\lambda=1$.
(b) Pressure dependence of $\lambda$ at 100~K from FLEX (blue circles) and ladder D$\Gamma$A (orange squares). Green triangles show FLEX at 300~K and $U=1.5U_{\rm cRPA}(P)$. Purple shading indicates the G-type antiferromagnetic instability in FLEX at 100~K. At 0~GPa, only the 300~K result is shown.
(c)--(f) FLEX results at 29.8~GPa and 100~K.
(c),(e) Static spin susceptibility at $q_z=0$ and $\pi/c$, respectively, on a common logarithmic scale.
(d),(f) Normalized real part of the leading gap eigenfunction at $i\omega_0$ for $k_z=0$ and $\pi/c$, respectively. Red and blue denote opposite signs. Solid lines trace the Fermi contours.}
\label{fig:flex}
\end{figure}

\paragraph*{Spin fluctuations and pairing.}
At ambient pressure, FLEX indicates a G-type antiferromagnetic instability above 100~K at $\mathbf Q=(\pi/a,\pi/a,\pi/c)$ [purple shading in Fig.~\ref{fig:flex}(b) and SM Sec.~S3]. This result agrees with earlier DFT+$U$ calculations favoring G-type over C-type AFM order in LaNiO$_2$ up to 15~GPa~\cite{sharmaPressure}, although multiorbital calculations find competing incommensurate instabilities~\cite{gtype}. 

The instability shifts to lower temperatures as pressure enhances hole self-doping and reduces $U/t$ [SM, Figs.~S4(a) and S4(b)]. At higher pressures, FLEX yields a paramagnetic solution at 100~K. At 29.8~GPa and 100~K, the static spin susceptibility peaks at $(\pi/a,\pi/a)$ in both the $q_z=0$ and $q_z=\pi/c$ planes. The peak is markedly sharper and higher at $q_z=\pi/c$ than at $q_z=0$ [Figs.~\ref{fig:flex}(c) and \ref{fig:flex}(e)]. Scattering near $\mathbf Q$ connects the corner-centered contours at $k_z=0$ to the closed contour around $Z$ at $k_z=\pi/c$ [Fig.~\ref{fig:maps}]. This momentum transfer compensates for the $k_z$ warping of the Fermi surface and improves nesting relative to $q_z=0$.

In contrast, the two-orbital ($e_g$) FLEX calculations of Zhang \textit{et al.}~\cite{zhangPressure} for more heavily doped La$_{0.8}$Sr$_{0.2}$NiO$_2$ membranes yield a nearly $q_z$-independent spin response at both 0 and 150~GPa. Bulk LaNiO$_2$ lies closer to half filling and to the ambient-pressure G-type instability at $\mathbf Q$ [Fig.~\ref{fig:flex}(b)]. Proximity to this instability amplifies the preference for $q_z=\pi/c$ arising from better nesting. Differences in pressure and orbital content preclude attributing the stronger $q_z$ dependence solely to the lower hole density.
Despite the pronounced $q_z$ dependence of the spin fluctuations, the leading singlet gap eigenfunction retains $d_{x^2-y^2}$ symmetry.

At 29.8~GPa, the leading $d_{x^2-y^2}$ eigenvalue $\lambda$ of the linearized Eliashberg equation reaches unity in FLEX on cooling to about 100~K [Fig.~\ref{fig:flex}(a)]. At 100~K, $\lambda$ varies only weakly and nonmonotonically with pressure in FLEX [Fig.~\ref{fig:flex}(b)]. Ladder D$\Gamma$A incorporates local vertex corrections through the frequency-dependent particle--hole irreducible vertex of the DMFT impurity problem. It yields smaller $d$-wave eigenvalues but reproduces the nonmonotonic pressure dependence. Both methods favor $\mathbf Q$ and give the same gap symmetry, although the spin response at $\mathbf Q$ is weaker in D$\Gamma$A (SM, Fig.~S3).

Two competing effects account for the nearly flat $\lambda(P)$ in FLEX at 100 K. Near half filling, strong correlations suppress quasiparticle coherence. Initial compression restores coherence and enhances $\lambda$. At higher pressures, the band moves farther from half filling, weakening antiferromagnetic fluctuations and reducing both the pairing interaction and $\lambda$. The dome-like pressure dependence of $\lambda$ found in FLEX and D$\Gamma$A appears to contrast with the monotonic rise of the experimental $T_c$, which may stem from an underestimation of electronic correlations by cRPA~\cite{hanCRPA2018,PhysRevB.98.235151,nkm7-wycf}. As shown by Seki \textit{et al.} [Fig.~1(a) of Ref.~\cite{sekiPressure}], infinite-layer nickelates exhibit an optimal correlation strength in $U/t$: below this optimum, enhancing $t$ lowers $T_c$, whereas above it, increasing $t$ mitigates excess correlations and enhances $T_c$. Indeed, FLEX calculations at 300~K with $U(P) = 1.5\,U_{\mathrm{cRPA}}(P)$, which places $U/t$ above the optimal regime, yield a monotonically increasing $\lambda(P)$ with pressure, suggesting that cRPA underestimation of $U$ may be a key reason for the discrepancy with experiment. Moreover, at low pressures, multiorbital correlations may reduce self-doping in LaNiO$_2$ below the DFT estimate. A related effect was found in a nickelate heterostructure~\cite{siliang_prl2026}. Reduced self-doping at low pressures may help explain the steep rise in the measured $T_c$ with pressure~\cite{bulk}. The discrepancy may also reflect the limitations of perturbative FLEX in describing strong local correlations near half filling.

\paragraph*{Conclusion.}
By combining DFT, Wannier downfolding and cRPA, we construct a pressure-dependent single-band Hubbard model of  Ni $d_{x^2-y^2}$ orbital for bulk LaNiO$_2$.  
Between 0 and 45.5~GPa, self-doping more than doubles the hole density. Meanwhile, pressure suppresses the correlation strength with $U_{\rm cRPA}/t$ falling from 6.80 to 5.43. DMFT reveals a moderately correlated metal with a small local moment strongly screened by spin fluctuations. With increasing pressure, the mass enhancement $m^*/m_b$ decreases from 2.9 to 2.0 and quasiparticle gains more coherence. 

At 29.8~GPa, spin fluctuations peak at the wave vector $\mathbf Q=(\pi/a,\pi/a,\pi/c)$ of the ambient-pressure G-type antiferromagnetic instability. The in-plane component of $\mathbf Q$ connects regions of opposite gap sign, favoring $d_{x^2-y^2}$-wave pairing as in earlier studies of Sr-doped nickelates~\cite{kitatani,worm,zhangPressure,sakakibara}. A distinctive feature of bulk LaNiO$_2$ is the pronounced $q_z$ dependence of the spin susceptibility, arising from enhanced Fermi-surface nesting at $q_z=\pi/c$. These three-dimensional antiferromagnetic fluctuations promote a $d$-wave pairing instability near 100~K within FLEX. The rapid increase in the experimental onset temperature with pressure, however, remains unexplained. Momentum-resolved measurements under pressure could test the predicted $q_z$ dependence by comparing the spin response at $(\pi/a,\pi/a,\pi/c)$ and $(\pi/a,\pi/a,0)$.

\paragraph*{Data availability.}
The data underlying all figures, and the full \texttt{Wannier90} Hamiltonians are available on \href{https://zenodo.org/records/25640373}{Zenodo}.

\paragraph*{Acknowledgments.}
We acknowledge support from the Guangdong Major Project of Basic Research (Grant No. 2025B0303000004), the National Key Research and Development Program of China (Grant No. 2024YFA1408101), the Guangdong Provincial Quantum Science Strategic Initiative (Grant Nos. GDZX2401004, GDZX2501001, and SZZX2401001), the National Natural Science Foundation of China (Grant Nos. 12474231 and 12334002), and the Science, Technology and Innovation Commission of Shenzhen Municipality (Grant No. ZDSYS20190902092905285).

\paragraph*{Code availability.}
\texttt{VASP} is distributed under a commercial license, whereas \href{https://wannier.org/}{\texttt{Wannier90}} is open source. 
Section~S1 of the SM describes a minor modification to the \texttt{VASP}--\texttt{Wannier90} workflow to track the Ni $d_{x^2-y^2}$ band across the Fermi level. The \texttt{TRIQS} series of codes~\cite{triqs,cthyb,cthybWGDev,triqsMaxent,PhysRevB.96.155128,ctsegKavokine2025,triqsCtint,strand_tprf,TPRFnotation,ctintDLRDev} and \texttt{DGAmore}~\cite{DGAmoreCode,Peil2025}, used for DMFT and ladder D$\Gamma$A in Secs.~S2 and S4 of the SM, are open source.

\paragraph*{AI Use Disclosure.}
In preparing this manuscript, the authors used GPT-5.6 Sol, GPT-6.1 Sol, and GPT-6.3 Astra (OpenAI) to write numerical code, visualize the data, and assist with editing. The authors directed the implementation of the numerical methods and the analysis of the results. The scientific content and views expressed in this paper are the authors' own. The authors reviewed and verified all AI-assisted output and take responsibility for the scientific claims in this paper.


% Supplemental Material
\onecolumngrid
\AddToHookNext{shipout/after}{\setcounter{page}{0}}
\clearpage
\restorepenalties
\let\floatpagefraction\originalfloatpagefraction
\setcounter{equation}{0}
\setcounter{figure}{0}
\setcounter{table}{0}
\setcounter{footnote}{0}
\renewcommand{\theHequation}{S.\arabic{equation}}
\renewcommand{\theHfigure}{S.\arabic{figure}}
\renewcommand{\theHtable}{S.\arabic{table}}
\makeatletter
\@booleanfalse\twocolumn@sw
\def\title@column#1{\minipagefootnote@init#1\minipagefootnote@foot}
\let\close@column\newpage
\frontmatter@init
\let\author\savedauthor
\let\affiliation\savedaffiliation
\let\thanks\savedthanks
\let\email\savedemail
\let\maketitle\savedmaketitle
\setbox\absbox\box\voidb@x
% Keep the second title, author notes and bibliography targets independent.
\patchcmd{\titleblock@produce}{FirstPage}{SMFirstPage}{}{}
\patchcmd{\frontmatter@footnotemark}{frontmatter.}{SM.frontmatter.}{}{}
\patchcmd{\present@bibnote}{frontmatter.}{SM.frontmatter.}{}{}
\patchcmd{\@bibsetup}{LastBibItem}{SMLastBibItem}{}{}
\patchcmd{\endthebibliography}{LastBibItem}{SMLastBibItem}{}{}
\makeatother
\newcommand{\pending}[1]{\par\smallskip\noindent{\color{red}\textbf{Draft note.} #1}\par\smallskip}
\newcommand{\QG}{\mathbf Q_{\rm G}}
\renewcommand{\theequation}{S\arabic{equation}}
\renewcommand{\thetable}{S\arabic{table}}
\renewcommand{\thefigure}{S\arabic{figure}}
\renewcommand{\citenumfont}[1]{S#1}
\renewcommand{\bibnumfmt}[1]{[S#1]}
\title{Supplemental Material for\texorpdfstring{\\}{ }Correlated electronic structure and high-temperature \texorpdfstring{$d$}{d}-wave pairing in pressurized infinite-layer \texorpdfstring{LaNiO$_2$}{LaNiO2} single crystals}
\author{Zhongshan Yang}
\thanks{These authors contributed equally to this work.}
\affiliation{State Key Laboratory of Quantum Functional Materials, Department of Physics, and Guangdong Basic Research Center of Excellence for Quantum Science, Southern University of Science and Technology, Shenzhen 518055, China}

\author{Weiyi Guo}
\thanks{These authors contributed equally to this work.}
\affiliation{Institute of Physics, University of Amsterdam and European Theoretical Spectroscopy Facility, Science Park 904, 1098 XH Amsterdam, The Netherlands}

\author{Yichen Hua}
\thanks{These authors contributed equally to this work.}
\affiliation{State Key Laboratory of Quantum Functional Materials, Department of Physics, and Guangdong Basic Research Center of Excellence for Quantum Science, Southern University of Science and Technology, Shenzhen 518055, China}
\affiliation{Quantum Science Center of Guangdong-Hong Kong-Macao Greater Bay Area, Shenzhen 518045, China}

\author{Wei-Qiang Chen}
\email{chenwq@sustech.edu.cn}
\affiliation{State Key Laboratory of Quantum Functional Materials, Department of Physics, and Guangdong Basic Research Center of Excellence for Quantum Science, Southern University of Science and Technology, Shenzhen 518055, China}
\affiliation{Quantum Science Center of Guangdong-Hong Kong-Macao Greater Bay Area, Shenzhen 518045, China}
\affiliation{Shenzhen Key Laboratory of Advanced Quantum Functional Materials and Devices, Southern University of Science and Technology, Shenzhen 518055, China}

\author{Changming Yue}
\email{yuecm@sustech.edu.cn}
\affiliation{State Key Laboratory of Quantum Functional Materials, Department of Physics, and Guangdong Basic Research Center of Excellence for Quantum Science, Southern University of Science and Technology, Shenzhen 518055, China}
\affiliation{Quantum Science Center of Guangdong-Hong Kong-Macao Greater Bay Area, Shenzhen 518045, China}
\maketitle
\raggedbottom
\section*{S1. First-principles calculations and construction of the single-band Hubbard model}
Bulk LaNiO$_2$ crystallizes in space group $P4/mmm$. In fractional coordinates, Ni occupies $(0,0,0)$, La occupies $(\tfrac12,\tfrac12,\tfrac12)$, and the two O atoms occupy $(\tfrac12,0,0)$ and $(0,\tfrac12,0)$. Table~\ref{tab:parameters} lists the lattice constants extracted from Figs.~4(e) and 4(f) of Ref.~\cite{SM:bulk} at the nine pressures studied. The measured structure retains $P4/mmm$ symmetry up to 45.5~GPa, the highest pressure for which structural data are available.

We perform non-spin-polarized density functional theory (DFT) calculations in \texttt{VASP}~\cite{SM:KRESSE199615,SM:vasp,SM:PhysRevB.59.1758} using the projector augmented-wave method~\cite{SM:PhysRevB.50.17953} and the Perdew--Burke--Ernzerhof functional~\cite{SM:PhysRevLett.77.3865}. We use a plane-wave cutoff of 550~eV, an electronic convergence threshold of $10^{-8}$~eV, and a Gaussian smearing width of 0.05~eV. Spin-orbit coupling is omitted. To determine the reference Fermi levels for the band comparison, we perform self-consistent DFT calculations on a $\Gamma$-centered $12\times12\times14$ mesh. The calculations for the Wannier projection and constrained random phase approximation (cRPA) \cite{SM:crpa} use a $10\times10\times12$ mesh.

We project onto one Ni $d_{x^2-y^2}$ Wannier orbital per primitive cell with \texttt{Wannier90}~\cite{SM:wannorig,SM:wann,SM:pizzi2020,SM:marzari2012}. To track the band crossing the Fermi level, we modify the \texttt{VASP}--\texttt{Wannier90} workflow as follows. At each $\mathbf k$ point, we select the Bloch state with the largest Ni $d_{x^2-y^2}$ weight within the outer energy window. Instead of using a fixed inner energy window, \texttt{Wannier90} reads the selected band indices and freezes these states during disentanglement. This use of orbital character is similar in spirit to the projectability criterion of Qiao \textit{et al.}~\cite{SM:Qiao2023Projectability}.

Table~\ref{tab:parameters} gives the onsite energy, main hopping amplitudes, filling and $U_{\rm cRPA}$. Please notice that some long-range hoppings are important to capture the band position near the $R$ point. All many-body calculations use the full Wannier Hamiltonian stored in \texttt{wannier90\_hr.dat}, which can be downloaded from \href{https://zenodo.org/records/25640373}{Zenodo}.

\texttt{wannier90\_hr.dat} contains a set of lattice vectors {$\mathbf R$}, including $\mathbf R=0$. We divide each tabulated matrix element $h_{\mathbf R}^{\rm file}$ by its Wigner--Seitz degeneracy $d_{\mathbf R}$ to obtain $H^{\rm W}_{0,\mathbf R}=h_{\mathbf R}^{\rm file}/d_{\mathbf R}$. With $t_{\mathbf R}=-H^{\rm W}_{0,\mathbf R}$ for $\mathbf R\ne0$ and the on-site energy $\epsilon_0=H^{\rm W}_{0,0}$, the interpolated band and its spin-summed filling $n$ are
\begin{equation}
\epsilon^{\rm W}_{\mathbf k}=\sum_{\mathbf R}H^{\rm W}_{0,\mathbf R}e^{i\mathbf k\cdot\mathbf R}
=\varepsilon-\sum_{\mathbf R\ne0}t_{\mathbf R}e^{i\mathbf k\cdot\mathbf R},\qquad
n=\frac{2}{N_k}\sum_{\mathbf k}\Theta(E_F-\epsilon^{\rm W}_{\mathbf k}).
\label{eq:wannier_interp}
\end{equation}
The second expression counts occupied states of the target band on a uniform Brillouin-zone mesh. The factor of two accounts for spin degeneracy. The effective hole concentration $1-n$ measures the deviation from half filling. To obtain $U_{\rm cRPA}$, we exclude polarization processes within the target band and evaluate the static on-site matrix element of the partially screened interaction~\cite{SM:crpa,SM:crpaw}.

\begin{table*}[ht]
\caption{Pressure-dependent structural and one-band Hubbard model parameters for
infinite-layer LaNiO$_2$ single crystals. Lattice parameters $a$ ($=b$) and $c$ are
extracted from Figs.~4(e) and 4(f) of Ref.~\cite{SM:bulk}. The onsite
energy $\varepsilon$ is measured relative to the DFT Fermi level. The in-plane hoppings $t$, $t'$, and
$t''$ correspond to ${\bf R}=(1,0,0)$, $(1,1,0)$, and $(2,0,0)$ in lattice
coordinates; the vertical and diagonal interlayer amplitudes $t_z$
and $t_{111}$ refer to ${\bf R}=(0,0,1)$ and $(1,1,1)$, respectively. The filling
$n$ counts electrons per Ni $d_{x^2-y^2}$ orbital summed over both spins.}
\label{tab:parameters}
\setlength{\tabcolsep}{4pt}
\begin{ruledtabular}
\begin{tabular}{ccccccccccc}
$P$ (GPa) & $a$ (\AA) & $c$ (\AA) & $\varepsilon$ (eV) & $t$ (eV) & $t'$ (eV) & $t''$ (eV) & $t_z$ (eV) & $t_{111}$ (eV) & $U_{\rm cRPA}$ (eV) & $n$ \\
0    & 3.9626 & 3.3620 & 0.25500 & 0.35591 & $-0.09537$ & 0.04259 & 0.04040 & $-0.01072$ & 2.420 & 0.95101 \\
9.5  & 3.8924 & 3.2733 & 0.28312 & 0.38251 & $-0.09865$ & 0.04469 & 0.04821 & $-0.01261$ & 2.419 & 0.93273 \\
15.3 & 3.8671 & 3.2401 & 0.29375 & 0.39239 & $-0.10014$ & 0.04556 & 0.05067 & $-0.01312$ & 2.421 & 0.92486 \\
21   & 3.8425 & 3.2003 & 0.30375 & 0.40225 & $-0.10159$ & 0.04632 & 0.05377 & $-0.01376$ & 2.420 & 0.91773 \\
25   & 3.8254 & 3.1725 & 0.31123 & 0.40927 & $-0.10263$ & 0.04686 & 0.05606 & $-0.01422$ & 2.419 & 0.91343 \\
29.8 & 3.8038 & 3.1528 & 0.32196 & 0.41843 & $-0.10408$ & 0.04778 & 0.05788 & $-0.01454$ & 2.417 & 0.90617 \\
35.4 & 3.7911 & 3.1364 & 0.32784 & 0.42391 & $-0.10491$ & 0.04826 & 0.05939 & $-0.01481$ & 2.414 & 0.90256 \\
39.5 & 3.7782 & 3.1155 & 0.33372 & 0.42956 & $-0.10575$ & 0.04870 & 0.06132 & $-0.01518$ & 2.411 & 0.89935 \\
45.5 & 3.7507 & 3.0908 & 0.34640 & 0.44195 & $-0.10772$ & 0.04994 & 0.06391 & $-0.01559$ & 2.399 & 0.88985 \\
\end{tabular}
\end{ruledtabular}
\end{table*}

\section*{S2. Local correlations and momentum-resolved pairing}
Throughout the Supplemental Material, $\nu,\nu'$ denote fermionic Matsubara frequencies $\nu_n=(2n+1)\pi T$, and $\omega$ denotes a bosonic Matsubara frequency $\omega_m=2m\pi T$.

\textit{DMFT self-consistency.}---At 100~K, we solve the single-band Hubbard model using single-site DMFT~\cite{SM:infd,SM:impurity,SM:dmft}. Starting from $\Sigma=0$ in the paramagnetic (PM) calculation, we evaluate
\begin{equation}
G_{{\rm loc},\sigma}(i\nu_n)=\frac{1}{N_k}\sum_{\mathbf k}
\frac{1}{i\nu_n+\mu-\epsilon_{\mathbf k}-\Sigma_\sigma(i\nu_n)},\qquad
\mathcal G_{0,\sigma}^{-1}=G_{{\rm loc},\sigma}^{-1}+\Sigma_\sigma
\end{equation}
at each iteration. A uniform $40\times40\times48$ mesh grid is used to sample the Brillouin zone.
We determine $\mu$ by bisection so that the lattice filling per spin is $n/2$. The Weiss function $\mathcal G_{0,\sigma}$ then defines the impurity bath.

\textit{Impurity solver and improved estimator.}---We solve the impurity problem with the continuous-time hybridization-expansion Monte Carlo algorithm (CT-HYB)~\cite{SM:werner,SM:cthybg,SM:gull2011} in \texttt{TRIQS/cthyb}~\cite{SM:triqs,SM:cthyb}. The left-sided equation of motion expresses the self-energy as $\Sigma_\sigma=F_\sigma G_\sigma^{-1}$~\cite{SM:bulla1998,SM:hafermann2012ie}. Our extension of \texttt{TRIQS/cthyb}~\cite{SM:cthybWGDev} measures the improved estimator $F_\sigma$ directly in the partition-function sector.
The full local Hamiltonian $H_{\rm loc}=H_{\rm loc}^{(0)}+H_{\rm int}$ governs the local trace. Only $H_{\rm int}$ enters the estimator's commutator, since the one-body term $H_{\rm loc}^{(0)}$ is already included in $\mathcal G_{0,\sigma}^{-1}$. To measure $F_\sigma$, we replace the annihilation operator at one end of a hybridization line by $Q_\sigma$. With $U=U_{\rm cRPA}$ and $\bar\sigma$ denoting the opposite spin, we use
\begin{equation}
\begin{aligned}
Q_\sigma &= [H_{\rm int},c_\sigma]=-U n_{\bar\sigma}c_\sigma,\\
F_\sigma(\tau)&=\langle \mathcal T_\tau Q_\sigma(\tau)c_\sigma^\dagger(0)\rangle
=-U\langle \mathcal T_\tau n_{\bar\sigma}(\tau)c_\sigma(\tau)c_\sigma^\dagger(0)\rangle,\qquad
\Sigma^{\rm IE}_\sigma(i\nu_n)=\frac{F_\sigma(i\nu_n)}{G_\sigma(i\nu_n)}.
\end{aligned}
\end{equation}
Here $G_\sigma$ is the impurity Green's function. Using this ratio in the DMFT update avoids subtracting two inverse Green's functions.

Following Hafermann \textit{et al.}~\cite{SM:hafermann2012ie}, we accumulate both $G$ and $F$ directly in the Legendre basis~\cite{SM:boehnke2011legendre} and form the improved estimator in Matsubara space. We measure 80 Legendre coefficients per correlator. To suppress high-frequency noise, we determine separate cutoffs for $G$ and $F$. For each $X\in\{G,F\}$, we group consecutive even and odd coefficients into pairs with amplitude $[(|X_{2j}|^2+|X_{2j+1}|^2)/2]^{1/2}$. The threshold is three times the root-mean-square amplitude over $\ell=60$--79. Starting after the last pair above the threshold in $20\leq\ell<60$, we find the first three consecutive pairs below threshold. We retain the first of these pairs in PM calculations and all three for G-type antiferromagnetism (G-AFM). For each correlator, we take the largest of the three cutoffs obtained from the two spin channels and the spin average. We enforce the equal-time discontinuities in the retained basis before transforming to Matsubara frequencies. In the PM calculation, we average the two spin self-energies only after forming the ratios. In both calculations, we give the estimated and input self-energies equal weight in the next iteration and omit any fit to the high-frequency tail.

We use 1025 positive Matsubara frequencies and 10\,001 imaginary-time points for the impurity Green's function. Each iteration uses 64 Markov chains with 2000 warm-up cycles and 1600 updates per cycle. We collect $10^4$ measurement cycles per chain for PM iterations 1--50 and $10^5$ for iterations 51--55. We increase the sampling tenfold to reduce statistical noise in the Fermi-surface maps, the static observables, and the self-energy used to obtain the spectral function by analytic continuation. For G-AFM, we use $10^4$ measurement cycles throughout.

\textit{Self-energy estimates.}---We use maximum-entropy analytic continuation~\cite{SM:silver1990,SM:jarrell1996} with \texttt{TRIQS/maxent}~\cite{SM:triqsMaxent,SM:PhysRevB.96.155128} for the real-frequency quantities in Figs.~2(b) and 2(d) of the Letter. To estimate the scattering rate $\Gamma$ and quasiparticle weight $Z$, we instead fit the first six positive Matsubara points of the PM impurity self-energy before mixing. At each pressure and for each of iterations 51--55, we perform an unweighted least-squares fit
\begin{equation}
\mathrm{Im}\,\Sigma(i\nu_n)\simeq\sum_{j=0}^{4}a_j(\nu_n/\nu_0)^j,\qquad
\nu_n=(2n+1)\pi T,\quad n=0,\ldots,5.
\label{eq:sigma_fit}
\end{equation}
For Fig.~2(a) of the Letter, the intercept gives $\Gamma=-a_0$ and the slope gives $Z=(1-a_1/\nu_0)^{-1}$. In the quasiparticle approximation $G^R(\mathbf k,E)\simeq Z/(E-\xi_{\mathbf k}^*+iZ\Gamma)$, the energy half-width is $Z\Gamma$ and the full width at half maximum is $2Z\Gamma=\hbar/\tau_{\rm qp}$. We form the product within each iteration before averaging.

\begin{figure}[!htbp]
\centering
\includegraphics[width=.96\linewidth]{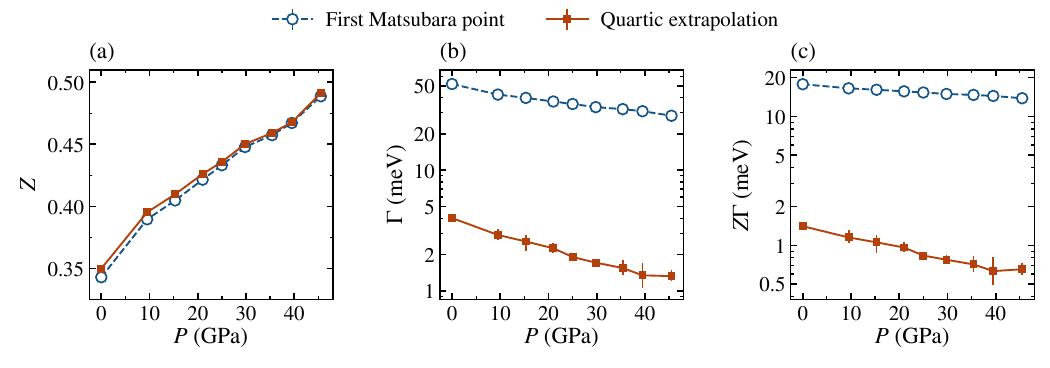}
\caption{Paramagnetic DMFT at 100~K. The first Matsubara point (open circles) and the quartic fit of Eq.~\eqref{eq:sigma_fit} (squares) give (a) $Z_1$ and $Z$, (b) $\Gamma_1$ and $\Gamma$, and (c) $Z_1\Gamma_1$ and $Z\Gamma$, respectively. Panels (b) and (c) use logarithmic vertical scales. Symbols and bars show the mean and range over iterations 51--55. The range does not measure the systematic uncertainty of the extrapolation.}
\label{fig:estimates}
\end{figure}

Fig.~\ref{fig:estimates} compares this extrapolation with estimates from the first positive Matsubara frequency, $\nu_0\simeq27.1$~meV at 100~K. The single-point estimates
\begin{equation}
 \Gamma_1=-\mathrm{Im}\,\Sigma(i\nu_0),\qquad
 Z_1=\left[1-\mathrm{Im}\,\Sigma(i\nu_0)/\nu_0\right]^{-1}
\end{equation}
depend on the same self-energy value. The low-frequency expansion $\Gamma_1=\Gamma+(Z^{-1}-1)\nu_0+O(\nu_0^2)$ explains why $Z_1$ can be close to $Z$ even when $\Gamma_1$ greatly exceeds $\Gamma$. At 29.8~GPa, for example, $Z_1=0.448$ and $Z=0.450$, whereas $\Gamma_1=33.38$~meV and $\Gamma=1.72$~meV. Only the extrapolated product $Z\Gamma$ estimates the quasiparticle half-width, here $0.77$~meV.

\begin{figure}[htbp]
\centering
\includegraphics[width=.94\linewidth]{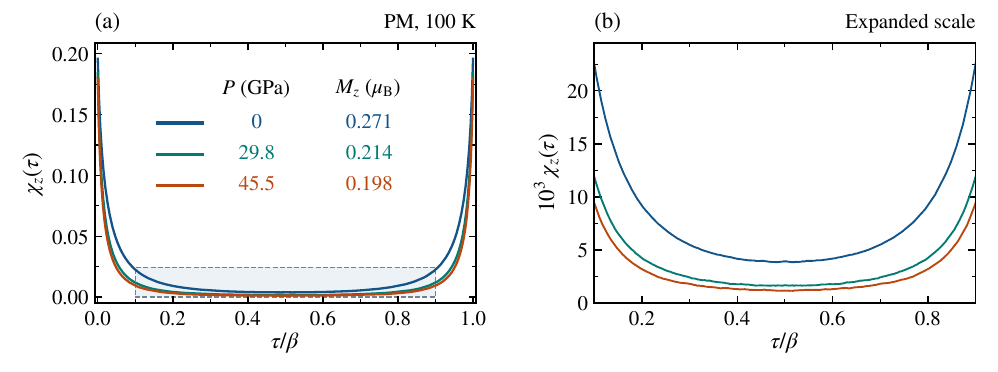}
\caption{Local spin--spin correlation in paramagnetic LaNiO$_2$ at 100~K. (a) Full imaginary-time interval. (b) Enlarged view of the shaded region in (a).}
\label{fig:chiz}
\end{figure}

\textit{Local spin correlations.}---For $S_z=(n_\uparrow-n_\downarrow)/2$, the PM state has $\langle S_z\rangle=0$. Fig.~\ref{fig:chiz} shows the local spin--spin correlation $\chi_z(\tau)=\langle S_z(\tau)S_z(0)\rangle$ at three representative pressures. The instantaneous moment is given by $M_{\rm inst}=2\mu_{\rm B}\sqrt{\chi_z(0)}$. The local moment in Fig.~2(c) of the Letter depends on the integral over the full imaginary-time interval, 
\begin{equation}
M_z=2\mu_{\rm B}\sqrt{\frac{1}{\beta}\int_0^\beta\chi_z(\tau)\,d\tau}
=2\mu_{\rm B}\sqrt{\frac{\chi_z(i\omega=0)}{\beta}},\qquad \beta=1/T.
\end{equation}

When DMFT is converged, we fix the Weiss function for each of the 5 additional iterations and use the segment solver \texttt{TRIQS/ctseg}~\cite{SM:ctsegKavokine2025} to measure spin correlations without further DMFT updates. For each configuration, let $L_\sigma=\int_0^\beta n_\sigma(\tau)\,d\tau$ be the total occupied segment length for spin $\sigma$. Imaginary-time translation invariance gives
\begin{equation}
\left(\frac{M_z}{\mu_{\rm B}}\right)^2
=\frac{4}{\beta^2}\int_0^\beta\!d\tau\int_0^\beta\!d\tau'\,
\langle \mathcal T_\tau S_z(\tau)S_z(\tau')\rangle
=\left\langle\left(\frac{L_\uparrow-L_\downarrow}{\beta}\right)^2\right\rangle .
\end{equation}

This estimator measures the zero-frequency component directly, without binning in $\tau$. We take the square root of the Monte Carlo average for each bath and then average the five moments. The bars in Figs.~2(a) and 2(c) of the Letter span the range across the five iterations. They do not represent Monte Carlo standard errors.

To resolve the imaginary-time dependence in Fig.~\ref{fig:chiz}, we also measure $\chi_{\sigma\sigma'}(\tau)=\langle n_\sigma(\tau)n_{\sigma'}(0)\rangle$ on 4097 equally spaced points between $0$ and $\beta$. We use the same fixed baths and random seeds as for the direct estimate, with $10^5$ measurement cycles per chain, and form
\begin{equation}
\chi_z(\tau)=\tfrac14\big[\chi_{\uparrow\uparrow}(\tau)+\chi_{\downarrow\downarrow}(\tau)
-\chi_{\uparrow\downarrow}(\tau)-\chi_{\downarrow\uparrow}(\tau)\big].
\end{equation}
At all pressures, we see a rapidly decaying $\chi_z(\tau)$ with $\chi_z(\beta/2)\ll \chi_z(0)$, which means the local moment is quickly screened in time, supporting a picture of a moderately correlated metal for pressurized LaNiO$_2$ single crystals.

\textit{Two-sublattice G-AFM calculation.}---For the ordered branch in Fig.~2(c) of the Letter, we allow collinear G-type order with $\QG=(\pi/a,\pi/a,\pi/c)$. A displacement $\mathbf R=(la,ma,n_zc)$ connects sites on the same sublattice for even $l+m+n_z$ and on opposite sublattices for odd $l+m+n_z$. Fourier transforming these two sets of hoppings gives the diagonal and off-diagonal entries of the lattice Hamiltonian in the $(A,B)$ basis,
\begin{equation}
\mathbf H_{\rm G}(\mathbf k)=
\begin{pmatrix}
\epsilon_{\mathbf k}^{+} & \epsilon_{\mathbf k}^{-}\\
\epsilon_{\mathbf k}^{-} & \epsilon_{\mathbf k}^{+}
\end{pmatrix},\qquad
\epsilon_{\mathbf k}^{\pm}=\tfrac12\bigl(\epsilon_{\mathbf k}\pm\epsilon_{\mathbf k+\QG}\bigr).
\end{equation}
We exploit the symmetry $\Sigma_{B\sigma}=\Sigma_{A\bar\sigma}$ and solve a single impurity problem with two spin components. We evaluate only the spin-up block on the same full Brillouin-zone mesh used in the PM calculation,
\begin{equation}
\mathbf G_{{\rm loc},\uparrow}(i\nu_n)=\frac{1}{N_k}\sum_{\mathbf k}
\left[(i\nu_n+\mu)\mathbf 1-\mathbf H_{\rm G}(\mathbf k)-
\begin{pmatrix}
\Sigma_{A\uparrow}(i\nu_n)&0\\
0&\Sigma_{A\downarrow}(i\nu_n)
\end{pmatrix}\right]^{-1}.
\end{equation}
The two diagonal entries give $G_{A\uparrow}=[\mathbf G_{{\rm loc},\uparrow}]_{AA}$ and $G_{A\downarrow}=[\mathbf G_{{\rm loc},\uparrow}]_{BB}$. We adjust $\mu$ so that $n_{A\uparrow}+n_{B\uparrow}=n_{A\uparrow}+n_{A\downarrow}=n$, with no additional spin factor. We construct the Weiss field from the corresponding scalar local Green's function and update the self-energy separately for each spin according to
\begin{equation}
\mathcal G_{0,A\sigma}^{-1}=G_{A\sigma}^{-1}+\Sigma_{A\sigma},\qquad
\Sigma_{A\sigma}^{(j+1)}=\tfrac12\bigl[\Sigma_{A\sigma}^{(j)}+\Sigma^{\mathrm{IE},(j)}_{A\sigma}\bigr].
\end{equation}

We start from the mixed PM self-energy after iteration 55 at the same pressure, shifting the $A\uparrow$ and $A\downarrow$ components by $-0.05$ and $+0.05$~eV, respectively. These shifts enter only the initial condition. We apply no staggered field during self-consistency. In the G-AFM solution, $\langle S_{z,A}\rangle=-\langle S_{z,B}\rangle$. We obtain the ordered moment per Ni from the impurity occupations on sublattice $A$, $M_{\rm ord}=\mu_{\rm B}|\langle n_{A\uparrow}-n_{A\downarrow}\rangle|=2\mu_{\rm B}|m_{\rm G}|$, with $m_{\rm G}$ defined in Sec.~S3. The two curves in Fig.~2(c) of the Letter thus represent distinct observables. In the G-AFM solution, $M_{\rm ord}$ measures the static sublattice polarization.

\textit{Fluctuation-exchange approximation.}---We iterate the FLEX equations~\cite{SM:flex,SM:bickers,SM:bickers2,SM:esirgen} to self-consistency on a $128\times128\times128$ momentum mesh, retaining the entire $k_z$ dispersion. Using the self-consistent normal-state Green's function $G$ and the singlet interaction $V_s$, we solve the linearized Eliashberg equation~\cite{SM:flexdw}
\begin{equation}
\lambda\Delta(K)=-\frac{T}{N_k}\sum_{K'} V_s(K-K')G(K')G(-K')\Delta(K'),
\label{eq:gap}
\end{equation}
and
\begin{equation}
V_s(K-K') = U + \frac{3}{2}U^2\chi_s(K-K') - \frac{1}{2}U^2\chi_c(K-K'),
\label{eq:singletV}
\end{equation}
where $K=(i\nu,\mathbf k)$, and $N_k$ is the number of momenta. We follow the leading singlet eigenvalue as a function of temperature at 29.8~GPa ($n=0.90617$, $U=2.417$~eV) and as a function of pressure at $T=$100~K. 

\begin{figure}[!htbp]
\centering
\includegraphics[width=.96\linewidth]{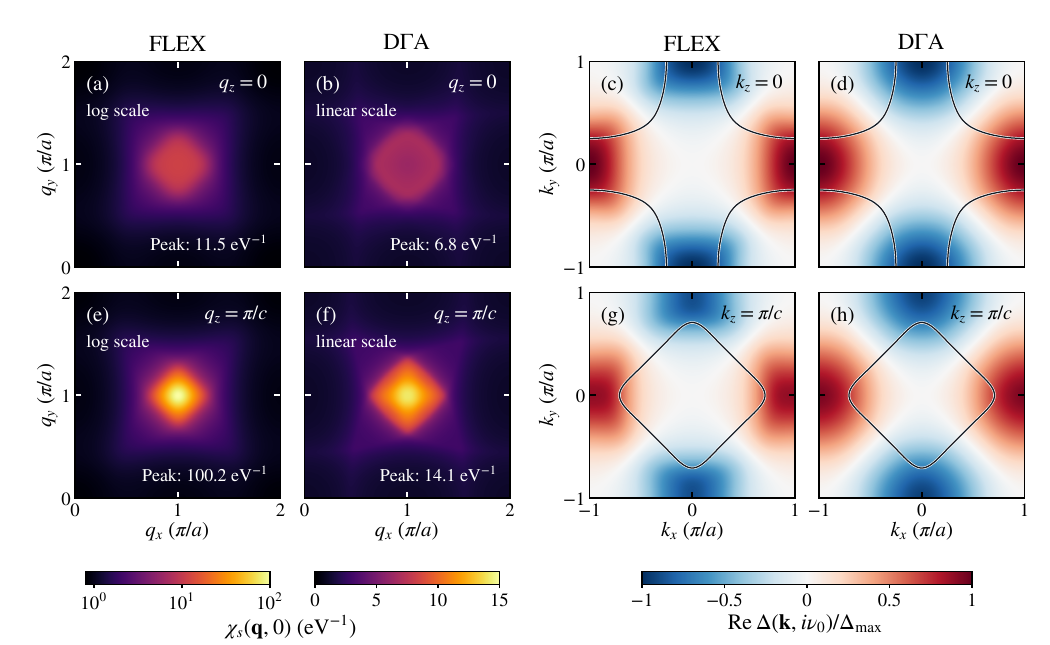}
\caption{Results of FLEX and ladder D$\Gamma$A at 29.8~GPa and 100~K on a $128^3$ mesh. (a,b,e,f)  $\chi_s(\mathbf q,0)$, the static magnetic response per spin for both methods. The two FLEX planes (a,e) share a logarithmic color scale for $\chi_s$, and the two D$\Gamma$A planes (b,f) share a linear scale for the Moriya-corrected $\widehat\chi_{\rm m}$. Labels give the peak in each plane in eV$^{-1}$. (c,d,g,h) Leading even-frequency singlet gap at $i\nu_0$. For each method we choose the phase so that $\Delta(\pi/a,0,0)$ is real and positive and divide by the largest $|\Delta|$ across the two displayed planes. The contours show the same noninteracting Wannier Fermi surface in both calculations.}
\label{fig:mapcomparison}
\end{figure}

\textit{Momentum dependence of the spin response and gap function.}---At 29.8~GPa and 100~K, both FLEX and ladder D$\Gamma$A give their largest static magnetic response at $\QG$ (Fig.~\ref{fig:mapcomparison}). The contrast between planes is weaker in D$\Gamma$A. At $\mathbf Q_{\rm C}=(\pi/a,\pi/a,0)$ and $\QG$, respectively, the susceptibility is 11.5 and 100.2~eV$^{-1}$ in FLEX, compared with 6.3 and 14.1~eV$^{-1}$ in D$\Gamma$A. In the $q_z=0$ plane, the D$\Gamma$A maximum (6.8~eV$^{-1}$) lies away from $\mathbf Q_{\rm C}$. Both leading singlet eigenfunctions change sign across the in-plane diagonals and retain the same lobe signs between $k_z=0$ and $\pi/c$.

The one-shot D$\Gamma$A self-energy at this pressure has positive $\mathrm{Im}\,\Sigma(\mathbf k,i\nu_0)$ at 2.7\% of the momenta, with a maximum of $+2.0$~meV. This violation of causality in the propagator used for pairing limits the quantitative interpretation of the D$\Gamma$A eigenvalue.

\FloatBarrier
\section*{S3. G-type antiferromagnetism at ambient pressure}
At $P=0$ and $T=100$~K, the paramagnetic FLEX solution is unstable to G-type antiferromagnetism at $n=0.95101$ and $U_{\rm cRPA}=2.420$~eV. 

For Ni sites $\mathbf R=(la,ma,n_zc)$, the wave vector $\QG=(\pi/a,\pi/a,\pi/c)$ gives
\begin{equation}
e^{i\QG\cdot\mathbf R}=(-1)^{l+m+n_z}.
\end{equation}
The spin pattern alternates between nearest neighbors both within each NiO$_2$ layer and along $c$. The competing vector $(\pi/a,\pi/a,0)$ would align spins in adjacent layers parallel to one another. Distinguishing these possibilities requires the out-of-plane momentum dependence at ambient pressure.
We diagnose the instability of the paramagnetic FLEX solution using the magnetic Stoner factor~\cite{SM:flex,SM:bickers}. With the particle--hole bubble defined per spin, we have
\begin{equation}
\chi_0(\mathbf q,0)=-\frac{T}{N_k}\sum_{\mathbf k,n}G(i\nu_n,\mathbf k)G(i\nu_n,\mathbf k+\mathbf q),\qquad
\chi_s(\mathbf q,0)=\frac{\chi_0(\mathbf q,0)}{1-U\chi_0(\mathbf q,0)}.
\end{equation}
As $\max_{\mathbf q}U\chi_0(\mathbf q,0)$ approaches unity from below, the location of the maximum identifies the incipient ordering vector. This criterion tests the stability of the paramagnetic solution. A direct measure of long-range order in a symmetry-broken calculation is the staggered magnetization $m_{\rm G}=N^{-1}\sum_{\mathbf R}e^{i\QG\cdot\mathbf R}\langle S_z(\mathbf R)\rangle$ for $N$ Ni sites and a spin axis along the ordered moment.

\begin{figure}[!htbp]
\centering
\includegraphics[width=.72\linewidth]{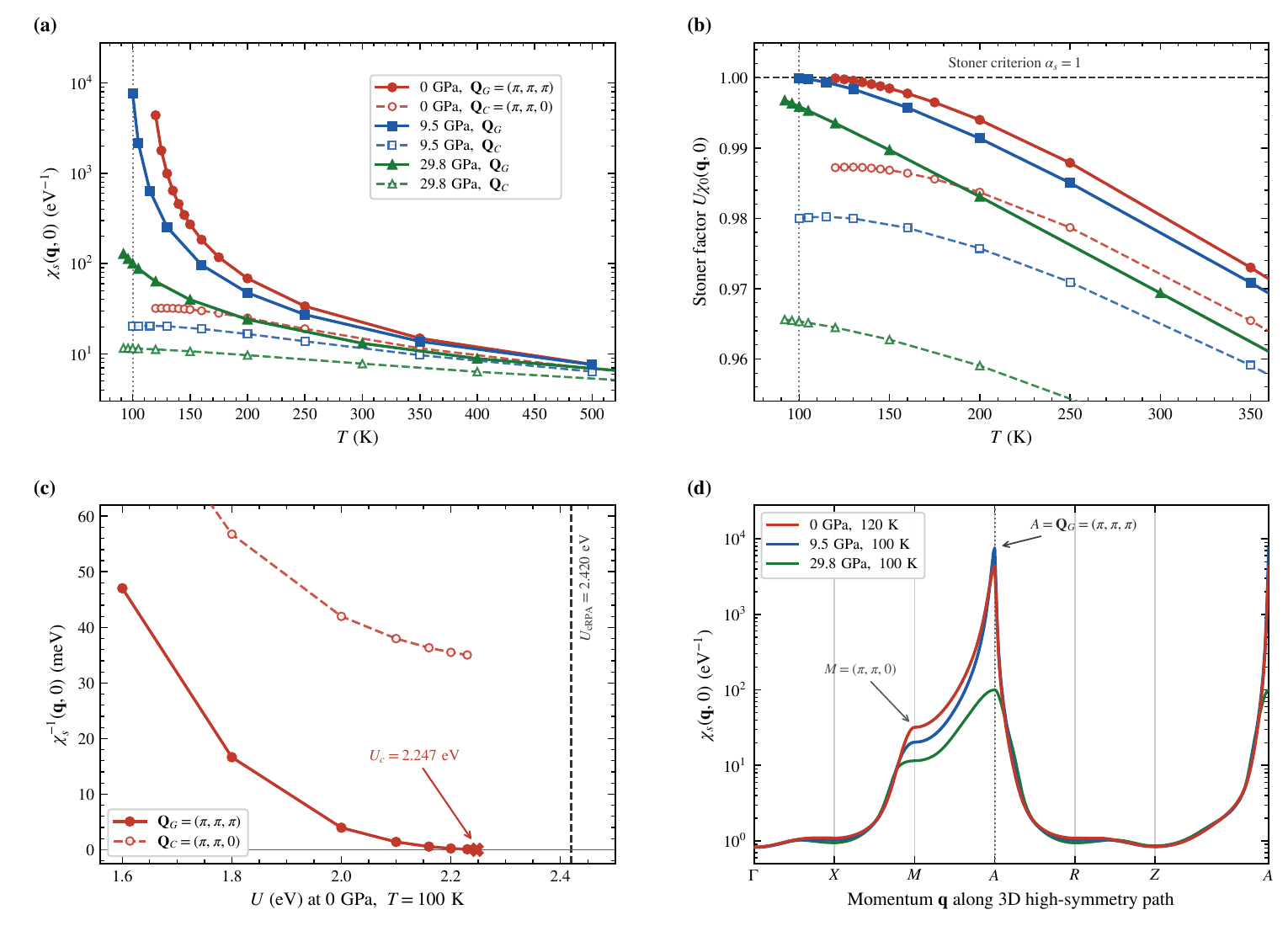}
\caption{Magnetic instability diagnostics in paramagnetic FLEX. (a) Static spin susceptibility $\chi_s(\mathbf{q},0)$ and (b) Stoner factor $U\chi_0(\mathbf{q},0)$ as functions of temperature at $U = U_{\mathrm{cRPA}}(P)$ for $\mathbf{Q}_G=(\pi/a,\pi/a,\pi/c)$ and $\mathbf{Q}_C=(\pi/a,\pi/a,0)$. Panels (a) and (b) share a legend. The dotted line marks $100\ \mathrm{K}$. (c) $\chi_s^{-1}(\mathbf{q},0)$ versus $U$ at $0\ \mathrm{GPa}$ and $100\ \mathrm{K}$, with $U_c < U_{\mathrm{cRPA}}$. (d) $\chi_s(\mathbf{q},0)$ along $\Gamma\text{--}X\text{--}M\text{--}A\text{--}R\text{--}Z\text{--}A$ at $0\ \mathrm{GPa}$ ($120\ \mathrm{K}$), $9.5\ \mathrm{GPa}$ ($100\ \mathrm{K}$), and $29.8\ \mathrm{GPa}$ ($100\ \mathrm{K}$).}
\label{fig:ambient}
\end{figure}

We restrict FLEX to the paramagnetic phase. During the self-consistency loop, we increase the effective interaction $U_{\mathrm{eff}}$ toward $U_{\mathrm{cRPA}}$ while maintaining $\max_{\mathbf{q}} U_{\mathrm{eff}}\chi_0(\mathbf{q},0) < 1$. The paramagnetic state becomes unstable when $U_{\mathrm{eff}}$ saturates below $U_{\mathrm{cRPA}}$ with $U_{\mathrm{cRPA}}\chi_0(\mathbf{Q}_G,0) > 1$.

Figs.~\ref{fig:ambient}(a) and \ref{fig:ambient}(b) show the temperature dependence of $\chi_s(\mathbf{q},0)$ and $U\chi_0(\mathbf{q},0)$ at $U = U_{\mathrm{cRPA}}$. On cooling at ambient pressure, $\chi_s(\mathbf{Q}_G,0)$ grows rapidly and $U\chi_0(\mathbf{Q}_G,0)$ approaches unity above $100\ \mathrm{K}$, leaving no paramagnetic solution at $100\ \mathrm{K}$. At $9.5\ \mathrm{GPa}$, the paramagnetic solution lies close to the instability at 100~K and breaks down just below this temperature. At $29.8\ \mathrm{GPa}$, FLEX yields a paramagnetic solution at $100\ \mathrm{K}$. For all three pressures, $U\chi_0(\mathbf{Q}_C,0)$ at $\mathbf{Q}_C = (\pi/a,\pi/a,0)$ saturates below unity.

At 0~GPa and 100~K, a scan in $U$ shows that $\chi_s^{-1}(\mathbf{Q}_G,0)$ vanishes at a critical interaction $U_c < U_{\mathrm{cRPA}}$, while $\chi_s^{-1}(\mathbf{Q}_C,0)$ stays finite [Fig.~\ref{fig:ambient}(c)]. Along the three-dimensional high-symmetry path in Fig.~\ref{fig:ambient}(d), $\chi_s(\mathbf{q},0)$ has a single peak at $A = \mathbf{Q}_G$, with no competing peak at $M$, $R$, or any incommensurate momentum.

Extrapolating $\chi_s^{-1}(\QG,0)$ at 100~K linearly from 9.5 and 15.3~GPa to zero gives an intercept near 8.9~GPa. The purple shading in Fig.~4(b) of the Letter indicates the low-pressure instability schematically; its edge does not mark the critical pressure.

At 29.8~GPa, the dominant magnetic fluctuations still occur at $\QG$ [Figs.~4(c) and 4(e) of the Letter]. The low-temperature spin-glass behavior reported for bulk samples~\cite{SM:bulk,SM:glass} is distinct from the G-type spin pattern of the ideal model.

\FloatBarrier
\section*{S4. Four-point vertex and pairing in ladder D$\Gamma$A}
\label{sec:ctint_dga}

We use the ladder dynamical vertex approximation (D$\Gamma$A)~\cite{SM:Toschi2007DGA,SM:RMP_nonlocal}, as implemented in \texttt{DGAmore}~\cite{SM:DGAmoreCode,SM:Peil2025}, to obtain an independent estimate of the pairing eigenvalue at 100~K. We reconstruct the PM Weiss function from the output of DMFT iteration 50 using all 80 Legendre coefficients of each correlator in the improved estimator of Sec.~S2. With the Weiss function fixed at the 50th iteration, we solve the impurity problem by continuous-time interaction-expansion Monte Carlo (CT-INT)~\cite{SM:Rubtsov2005CTINT} using \texttt{TRIQS/ctint}~\cite{SM:triqs,SM:triqsCtint}. At each pressure, we run 512 independent chains, each with 500 warm-up cycles and 20\,000 measurement cycles. Each cycle consists of 400 attempted updates ($\approx 4.2\times10^9$ attempted moves per pressure, including warm-up). We pool the sign-weighted sums before subtracting disconnected contributions.

\textit{Two-particle Green's function.}---We follow the \texttt{TRIQS/tprf} notation for response functions~\cite{SM:strand_tprf,SM:TPRFnotation}. A bar over a spin-orbital leg labels a creation operator. The one- and two-particle Green's functions of the impurity are
\begin{align}
 G_{a\bar b}(\tau_1,\tau_2)&=-\langle\mathcal T_\tau c_a(\tau_1)c^\dagger_{\bar b}(\tau_2)\rangle_{\rm imp},\nonumber\\
 G^{(2)}_{\bar a b\bar c d}(\tau_1,\tau_2,\tau_3,\tau_4)
 &=\langle\mathcal T_\tau c^\dagger_{\bar a}(\tau_1)c_b(\tau_2)
 c^\dagger_{\bar c}(\tau_3)c_d(\tau_4)\rangle_{\rm imp}.
\end{align}
For a single band, we abbreviate the spin sequence $(\sigma,\sigma,\sigma',\sigma')$ by $\sigma\sigma'$. In the horizontal particle--hole (PH) channel, the four legs carry fermionic frequencies $(\nu,\nu+\omega,\nu'+\omega,\nu')$, where $\omega$ is the bosonic transfer. We suppress the factor $i$ in Matsubara arguments in this section. With $\tau=(\tau_1,\tau_2,\tau_3,\tau_4)$,
\begin{equation}
 G^{(2),{\rm ph}}_{\sigma\sigma'}(\omega,\nu,\nu')
 =\frac{1}{\beta}\int_0^\beta d^4\tau\,
 e^{-i\nu\tau_1+i(\nu+\omega)\tau_2-i(\nu'+\omega)\tau_3+i\nu'\tau_4}
 G^{(2)}_{\sigma\sigma'}(\tau).
 \label{eq:ctint_g4}
\end{equation}
The integral over the common time origin cancels the factor $1/\beta$, leaving three independent frequencies.

\textit{Connected part and amputation.}---For any spin-diagonal one-particle function $g$, define the two disconnected contractions $W[g]$ and the product of external legs $L[g]$ at $(\omega,\nu,\nu')$ by
\begin{align}
 W_{\sigma\sigma'}[g]&=\beta\delta_{\omega,0}\,g_\sigma(\nu)g_{\sigma'}(\nu')
 -\beta\delta_{\sigma\sigma'}\delta_{\nu,\nu'}\,g_\sigma(\nu)g_\sigma(\nu+\omega),
 \label{eq:ctint_wick}\\
 L_{\sigma\sigma'}[g]&=g_\sigma(\nu)g_\sigma(\nu+\omega)g_{\sigma'}(\nu'+\omega)g_{\sigma'}(\nu').
 \label{eq:ctint_legs}
\end{align}
The connected two-particle Green's function $G^{(2),{\rm ph}}_c$ excludes both contractions. Amputating the four interacting impurity propagators $G$ yields the full vertex $F^{\rm ph}$,
\begin{equation}
 G^{(2),{\rm ph}}_{c,\sigma\sigma'}
 =G^{(2),{\rm ph}}_{\sigma\sigma'}-W_{\sigma\sigma'}[G]
 =L_{\sigma\sigma'}[G]\,F^{\rm ph}_{\sigma\sigma'} .
 \label{eq:ctint_amputation}
\end{equation}
With all four legs explicit, $G^{(2)}_{c,\bar a b\bar c d}$ has external propagators attached to $F_{a\bar b c\bar d}$. For a single band, the amputation is a scalar division at each frequency triple.

\textit{Generalized PH susceptibility.}---To obtain the generalized susceptibility, we subtract only the direct contraction from the two-particle Green's function. The exchange bubble therefore contributes to the susceptibility,
\begin{align}
 \chi^{(0),{\rm ph}}_{\sigma\sigma'}(\omega,\nu,\nu')
 &=-\beta\delta_{\sigma\sigma'}\delta_{\nu,\nu'}G_\sigma(\nu)G_\sigma(\nu+\omega),\nonumber\\
 \chi^{\rm ph}_{\sigma\sigma'}(\omega,\nu,\nu')
 &=G^{(2),{\rm ph}}_{\sigma\sigma'}(\omega,\nu,\nu')
 -\beta\delta_{\omega,0}G_\sigma(\nu)G_{\sigma'}(\nu')\nonumber\\
 &=\chi^{(0),{\rm ph}}_{\sigma\sigma'}(\omega,\nu,\nu')
 +G^{(2),{\rm ph}}_{c,\sigma\sigma'}(\omega,\nu,\nu').
 \label{eq:dga_gchi_spin}
\end{align}
We average each two-particle quantity $Y$ over simultaneous reversal of both spins and form the density and magnetic combinations $Y_{\mathrm d}=Y_{\uparrow\uparrow}+Y_{\uparrow\downarrow}$ and $Y_{\mathrm m}=Y_{\uparrow\uparrow}-Y_{\uparrow\downarrow}$. The bubble enters each channel once. In the paramagnetic state, $G_\uparrow=G_\downarrow=G$, so that
\begin{equation}
 F^{\rm ph}_{r,\rm loc}(\omega,\nu,\nu')=
 \frac{\chi^{\rm ph}_{r,\rm imp}(\omega,\nu,\nu')-\chi^{(0),{\rm ph}}_{\rm loc}(\omega,\nu,\nu')}
 {G(\nu)G(\nu+\omega)G(\nu'+\omega)G(\nu')},\qquad r=\mathrm d,\mathrm m .
 \label{eq:dga_input}
\end{equation}
In \texttt{TRIQS/ctint}, we measure the four-point scattering estimator $M^{(4)}$ below. We obtain $F^{\rm ph}$ by amputation and the PH-irreducible vertex $\Gamma^{\rm ph}$ by a separate Bethe--Salpeter inversion.

\textit{From two to three frequencies.}---The discrete Lehmann representation (DLR) selects Matsubara frequencies for a given spectral cutoff and accuracy~\cite{SM:Kaye2022DLR,SM:cppdlr2024}. We extend the \texttt{TRIQS/ctint} measurement of three-point functions on a two-frequency DLR grid~\cite{SM:PhysRevB.111.035135,SM:WentzellBarbone2025CTQMC,SM:Kaye2026CTQMC} to the four-point function in Eq.~\eqref{eq:ctint_g4} on a three-frequency grid~\cite{SM:ctintDLRDev}.

For a configuration with determinant matrix $D_\sigma$ and annihilation and creation times $\tau_i$ and $\tau'_j$, the scattering matrix is
\begin{equation}
 X_\sigma(\nu,\nu')=\sum_{ij} e^{i\nu\tau'_j}(D_\sigma^{-1})_{ji}e^{-i\nu'\tau_i}.
\end{equation}
The direct and exchange contractions give
\begin{align}
 M^{(4)}_{\sigma\sigma'}(\omega,\nu,\nu')
 =\frac{1}{\beta}\Big\langle&
 X_\sigma(\nu+\omega,\nu)X_{\sigma'}(\nu',\nu'+\omega)
 \nonumber\\[-2pt]
 &-\delta_{\sigma\sigma'}X_\sigma(\nu',\nu)X_\sigma(\nu+\omega,\nu'+\omega)\Big\rangle_s ,
 \label{eq:ctint_m4}
\end{align}
where $\langle A\rangle_s=\sum_{\mathcal C}s_{\mathcal C} A_{\mathcal C}/\sum_{\mathcal C}s_{\mathcal C}$ and $s_{\mathcal C}$ is the configuration sign.

The 57\,320 triples in Eq.~\eqref{eq:ctint_m4} require only 40\,724 distinct frequency pairs $(\nu,\nu')$ per spin. We compute each $X_\sigma(\nu,\nu')$ once per configuration by a factored direct Fourier sum. A dense matrix multiplication contracts the first time index, and dot products contract the second. We use \texttt{xsimd}~\cite{SM:xsimd} for single-instruction, multiple-data (SIMD) evaluation of the phase tables, dot products, and complex Wick contractions. No three-dimensional transform or interpolation enters the Monte Carlo loop.

For the one-particle measurement, we Fourier transform the unequal-time contributions with respect to the time difference on a one-dimensional DLR grid. A calibration step selects either direct summation or a nonuniform fast Fourier transform (NFFT) with \texttt{FINUFFT}~\cite{SM:Barnett2019FINUFFT} (type 3 or type 1 followed by frequency selection). The requested NFFT tolerance is $10^{-8}$.

\textit{Interpolation grid and truncation.}---For a spectral cutoff $E_{\max}=8$~eV ($\Lambda=\beta E_{\max}\simeq928$) and DLR tolerance $\varepsilon=10^{-6}$, we obtain 15 pairs of opposite real-frequency poles and a single pole at zero. Permutations of the external legs give four products of three fermionic kernels and twelve products each containing two fermionic kernels and one bosonic kernel. We select candidate triples by column-pivoted QR factorization of the transposed one-dimensional Matsubara kernels. For each kernel, we define $w_j=|R_{jj}/R_{11}|$ from its triangular factor $R$ and retain triples with $w_iw_jw_k\geq\varepsilon$.

Let $\mathcal K$ be the row Gram matrix of the combined kernels. A pivoted Cholesky factorization selects an independent set $S$ of 9985 triples, stopping when the largest remaining diagonal residual is at most $\varepsilon^2\max_x \mathcal K_{xx}$. This threshold controls the numerical rank. It provides no bound on the statistical error of the measured vertex. We then add the frequency-reversed partners of these pivots,
\begin{equation}
 \mathcal R(\omega,\nu,\nu')=(-\omega,-\nu,-\nu')
 \quad\Longleftrightarrow\quad (m,n,p)\mapsto(-m,-n-1,-p-1).
\end{equation}
The union $S\cup\mathcal RS$ contains 13\,116 triples. To resolve narrow high-frequency structures, we also sample the lines of zero crossed particle--hole transfer ($\nu'=\nu$) and zero total particle--particle frequency ($\nu'=-\omega-\nu$) for $(\omega,\nu,\nu')=(\omega_m,\nu_n,\nu_p)$ with $-80\leq m\leq80$ and $-80\leq n,p\leq79$. These lines add 44\,204 distinct triples, bringing the total to 57\,320. These bounds apply only to the added diagonals. Some DLR pivots lie outside the reconstruction box.

\textit{Connected correlator and reconstruction.}---We separate the equal-time term of the one-particle scattering amplitude $M$ and restore it after interpolating its dynamic part. Let $\widetilde{\mathcal G}_0$ denote the Weiss propagator including the CT-INT interaction shift. The one- and two-particle estimators give
\begin{align}
 G_\sigma(\nu)&=\widetilde{\mathcal G}_{0,\sigma}(\nu)
 +\widetilde{\mathcal G}_{0,\sigma}(\nu)M_\sigma(\nu)\widetilde{\mathcal G}_{0,\sigma}(\nu),\nonumber\\
 G^{(2),{\rm ph}}_{c,\sigma\sigma'}(\omega,\nu,\nu')
 &=L_{\sigma\sigma'}[\widetilde{\mathcal G}_0]\left[M^{(4)}_{\sigma\sigma'}(\omega,\nu,\nu')-W_{\sigma\sigma'}[M]\right].
 \label{eq:ctint_dress}
\end{align}
We form $W[M]$ by pooling the one-particle measurements before taking products of their averages. Equation~\eqref{eq:ctint_dress} attaches four shifted Weiss propagators. Equation~\eqref{eq:ctint_amputation} removes four \emph{interacting} propagators. We reconstruct $G^{(2),{\rm ph}}_c$ before amputation to avoid amplifying high-frequency noise in the interpolation.

For each spin component, the prediction at an unmeasured triple $x=(\omega,\nu,\nu')$ is
\begin{equation}
 \widehat G^{(2),{\rm ph}}_c(x)=\tfrac12\left[
 \mathcal K_{xS}\mathcal K_{SS}^{-1}G^{(2),{\rm ph}}_c(S)
 +\mathcal K_{\mathcal R x,S}\mathcal K_{SS}^{-1}G^{(2),{\rm ph}}_c(\mathcal R S)
 \right].
 \label{eq:ctint_mirror}
\end{equation}
The second term pairs each pivot with its reflected sample. Both predictions use the same factorization of $\mathcal K_{SS}$, shared by the MPI processes on each node. Neither the reflected points nor the extra diagonal points enlarge the linear system. At sampled triples, we retain the measured connected values.

\textit{Interface to DGAmore.}---We retain the \texttt{TRIQS/tprf} notation in the equations below. In this subsection, the superscript $\mathrm D$ identifies the convention used by \texttt{DGAmore}~\cite{SM:DGAmoreCode,SM:Peil2025}. The PH operator order in this convention is $(c_\sigma,c^\dagger_\sigma,c_{\sigma'},c^\dagger_{\sigma'})$ at $(\nu,\nu-\omega,\nu'-\omega,\nu')$. Interchanging the operators within both pairs gives no net fermionic sign. For the connected part, we use
\begin{align}
 G^{(2),\mathrm D}_{c,\sigma\sigma'}(\omega,\nu,\nu')
 &=G^{(2),{\rm ph}}_{c,\sigma\sigma'}(\omega,\nu-\omega,\nu'-\omega)
 =\left[G^{(2),{\rm ph}}_{c,\sigma\sigma'}(\omega,-\nu,-\nu')\right]^* .
 \label{eq:ctint_ph}
\end{align}
The last equality follows from Hermiticity and keeps both fermionic arguments inside the reconstructed box. It leaves $\omega$ unchanged, unlike the DLR reflection in Eq.~\eqref{eq:ctint_mirror}. Equivalently, exchanging the two PH pairs reverses the transfer and transposes the fermionic indices. In the spin channels used here,
\begin{equation}
 \chi^{\mathrm D}_r(\omega,\nu,\nu')=\chi^{\rm ph}_r(-\omega,\nu',\nu),
 \qquad
 F^{\mathrm D}_r(\omega,\nu,\nu')=-F^{\rm ph}_r(-\omega,\nu',\nu).
 \label{eq:dga_map}
\end{equation}
The same minus sign applies to $\Gamma^{\rm ph}$ in energy units. This sign follows from the vertex definition. Together, the two operator interchanges contribute a factor of $+1$. Appendix~A of Ref.~\cite{SM:vanLoonStrand2024} compares the PH conventions and normalization of the four-point correlator in \texttt{TRIQS/tprf} and \texttt{w2dynamics}. We pass the correlator in the \texttt{w2dynamics} format~\cite{SM:Wallerberger2019},
\begin{equation}
 G^{(2),{\rm in}}_r(\omega,\nu,\nu')
 =\frac{1}{\beta}G^{(2),\mathrm D}_{c,r}(\omega,\nu,\nu')
 -\delta_{\nu,\nu'}G(\nu)G(\nu-\omega)
 +2\delta_{r,\mathrm d}\delta_{\omega,0}G(\nu)G(\nu').
\end{equation}
\texttt{DGAmore} symmetrizes the correlator with respect to $\nu,\nu'$, multiplies by $\beta$, and removes the direct density term at $\omega=0$. We store the correlator without the vertex sign change. The input self-energy includes the physical Hartree term once.

\textit{Ladder D$\Gamma$A and pairing vertex.}---From the \texttt{w2dynamics}-formatted impurity inputs above, we use J.~Peil's \texttt{DGAmore} code~\cite{SM:DGAmoreCode,SM:Peil2025} to perform one Moriya-corrected particle--hole (PH) ladder D$\Gamma$A step, evaluate the nonlocal self-energy $\Sigma_{\rm D\Gamma A}$ via the Schwinger--Dyson equation, and construct the particle--particle (PP) pairing vertex. This implementation follows Refs.~\cite{SM:Toschi2007DGA,SM:RMP_nonlocal,SM:Kitatani2019Pairing}; full equations are given in Chaps.~3 and 4 of Ref.~\cite{SM:Peil2025}.

We use $128^3$ meshes for both $\mathbf k$ and $\mathbf q$, with $K=(i\nu,\mathbf k)$, $K'=(i\nu',\mathbf k')$, and $Q=(i\omega,\mathbf q)$. The one-particle input spans $\nu_n$ with $-1024\le n\le1023$. For each of the 161 transfers $\omega_m$ ($-80\le m\le80$), \texttt{DGAmore} inverts the local PH Bethe--Salpeter equation on the $160\times160$ fermionic core $\mathcal C=\{\nu_n:-80\le n\le79\}$, pads the irreducible vertex $\Gamma_r$ ($r=\mathrm d,\mathrm m$) with its bare value across a 300-frequency shell on each side ($\mathcal B=\{\nu_n:-380\le n\le379\}$), and sums the shell analytically~\cite{SM:Peil2025}. Evaluating the lattice PH ladders with $G_{\rm in}(K)=[i\nu+\mu_{\rm in}-\epsilon_{\mathbf k}-\Sigma_{\rm imp}(\nu)]^{-1}$ yields the physical susceptibilities $\chi_r(Q)$, where $\chi_{\mathrm m}$ has the same per-spin normalization as $\chi_s$ in Sec.~S3 (the connected total-density response is $2\chi_{\mathrm d}$ and the $S_z$ response is $\chi_{\mathrm m}/2$). In each channel, a scalar Moriya shift $\lambda_r$ matches the momentum-averaged susceptibility to its local counterpart over the 161 bosonic frequencies,
\begin{equation}
 \widehat\chi_r(Q)=\left[\chi_r(Q)^{-1}+\lambda_r\right]^{-1},
 \qquad
 \frac{T}{N_q}\sum_{\mathbf q,\omega}\widehat\chi_r(Q)=T\sum_\omega\chi_{r,\rm loc}(\omega),
 \label{eq:dga_moriya}
\end{equation}
including the fermionic shell on both sides.

We then evaluate the nonlocal self-energy $\Sigma_{\rm D\Gamma A}(K)$ for $\nu\in\mathcal C$ from the Schwinger--Dyson equation using the Moriya-corrected density and magnetic PH ladders. Double-counted local PH diagrams are subtracted, and the finite-box local Schwinger--Dyson estimate is replaced by the measured impurity self-energy $\Sigma_{\rm imp}(\nu)$, which is also retained outside $\mathcal C$. Dyson's equation gives the updated lattice propagator
\begin{equation}
 G_{\rm D\Gamma A}(K)=
 \left[i\nu+\mu_{\rm D\Gamma A}-\epsilon_{\mathbf k}-\Sigma_{\rm D\Gamma A}(K)\right]^{-1},
\end{equation}
where $\mu_{\rm D\Gamma A}$ is adjusted to preserve the input lattice filling $n_{\rm in}$. This propagator enters the Cooper bubble below and is not fed back into the PH ladders.

To construct the zero-momentum, zero-frequency pairing interaction on $\mathcal P=\{\nu_n:-40\le n\le39\}$ (keeping both PH transfers $\nu-\nu'$ and $-\nu-\nu'$ within $|\omega_m|\le\omega_{80}$), \texttt{DGAmore} projects the Moriya-corrected density and magnetic full ladder vertices into the singlet ($a=s$, $\xi_s=+1$) and triplet ($a=t$, $\xi_t=-1$) channels, and subtracts the duplicated local full vertex together with the local PP-reducible diagrams isolated from the opposite-spin impurity PP Bethe--Salpeter equation on $\mathcal P$~\cite{SM:Kitatani2019Pairing,SM:Peil2025}. This gives a direct interaction $V_a^{\rm dir}(K',K)$ depending on momentum only through the transfer $\mathbf k-\mathbf k'$; adding the outgoing-pair-exchanged term yields the irreducible PP vertex $\Gamma^{\rm pp}_a(0;K',K)=V_a^{\rm dir}(K',K)+\xi_a V_a^{\rm dir}(K',-K)$.

\textit{Linearized Eliashberg equation.}---Using $G_{\rm D\Gamma A}$ and $\Gamma^{\rm pp}_a$ in \texttt{DGAmore}~\cite{SM:DGAmoreCode,SM:Peil2025}, we solve the linearized Eliashberg equation on $128^3\times\mathcal P$. Because both orderings of the outgoing pair are included in $\Gamma^{\rm pp}_a$, the gap equation carries an explicit factor $1/2$~\cite{SM:TPRFnotation},
\begin{equation}
 \lambda_a\Delta_a(K)=-\frac{T}{2N_k}\sum_{\mathbf k'}\sum_{\nu'\in\mathcal P}
 \Gamma^{\rm pp}_a(0;K',K)G_{\rm D\Gamma A}(K')G_{\rm D\Gamma A}(-K')\Delta_a(K').
 \label{eq:dga_gap}
\end{equation}
In the singlet channel, Eq.~\eqref{eq:dga_gap} has the same form as the FLEX Eliashberg equation~\eqref{eq:gap}, with $\Gamma^{\rm pp}_s(0;K',K)/2$ playing the role of $V_s(K-K')$ and $G_{\rm D\Gamma A}$ replacing the self-consistent FLEX Green's function; for bare vertices, $\Gamma^{\rm pp}_a/2$ reduces to $U$ for singlets and vanishes for triplets.

We solve separately in the four sectors labeled by spin channel $a\in\{s,t\}$ and frequency parity $\epsilon=\pm1$, projecting the gap onto the target sector before and after each kernel application so that Fermi statistics fix the momentum parity,
\begin{equation}
 \Delta_a(-\nu,\mathbf k)=\epsilon\Delta_a(\nu,\mathbf k),\qquad
 \Delta_a(\nu,-\mathbf k)=\xi_a\epsilon\Delta_a(\nu,\mathbf k).
\end{equation}
To avoid storing the $(N_k|\mathcal P|)\times(N_k|\mathcal P|)$ pairing matrix, each matrix--vector product multiplies $\Delta_a(K')$ pointwise by the Cooper bubble $G_{\rm D\Gamma A}(K')G_{\rm D\Gamma A}(-K')$, evaluates the momentum convolution with $V_a^{\rm dir}$ in real space via three-dimensional fast Fourier transforms, adds the outgoing-pair-exchanged contribution $\xi_a V_a^{\rm dir}(K',-K)$, and projects back onto the parity sector. Using this matrix-free operator, the parallel solver employs a Krylov--Schur (restarted Arnoldi) iteration to compute the two eigenvalues with the largest real parts in each of the four sectors, starting from a random initial gap without imposing a $d$-wave form factor and using an initial tolerance of $10^{-6}$. The D$\Gamma$A curve in Fig.~4(b) of the Letter shows the leading even-frequency ($\epsilon=+1$) singlet eigenvalue at 100~K, which is distinct from the Moriya shifts $\lambda_{\mathrm d}$ and $\lambda_{\mathrm m}$ in Eq.~\eqref{eq:dga_moriya}.

\FloatBarrier

\begin{thebibliography}{105}%
\makeatletter
\providecommand \@ifxundefined [1]{%
 \@ifx{#1\undefined}
}%
\providecommand \@ifnum [1]{%
 \ifnum #1\expandafter \@firstoftwo
 \else \expandafter \@secondoftwo
 \fi
}%
\providecommand \@ifx [1]{%
 \ifx #1\expandafter \@firstoftwo
 \else \expandafter \@secondoftwo
 \fi
}%
\providecommand \natexlab [1]{#1}%
\providecommand \enquote  [1]{``#1''}%
\providecommand \bibnamefont  [1]{#1}%
\providecommand \bibfnamefont [1]{#1}%
\providecommand \citenamefont [1]{#1}%
\providecommand \href@noop [0]{\@secondoftwo}%
\providecommand \href [0]{\begingroup \@sanitize@url \@href}%
\providecommand \@href[1]{\@@startlink{#1}\@@href}%
\providecommand \@@href[1]{\endgroup#1\@@endlink}%
\providecommand \@sanitize@url [0]{\catcode `\\12\catcode `\$12\catcode
  `\&12\catcode `\#12\catcode `\^12\catcode `\_12\catcode `\%12\relax}%
\providecommand \@@startlink[1]{}%
\providecommand \@@endlink[0]{}%
\providecommand \url  [0]{\begingroup\@sanitize@url \@url }%
\providecommand \@url [1]{\endgroup\@href {#1}{\urlprefix }}%
\providecommand \urlprefix  [0]{URL }%
\providecommand \Eprint [0]{\href }%
\providecommand \doibase [0]{https://doi.org/}%
\providecommand \selectlanguage [0]{\@gobble}%
\providecommand \bibinfo  [0]{\@secondoftwo}%
\providecommand \bibfield  [0]{\@secondoftwo}%
\providecommand \translation [1]{[#1]}%
\providecommand \BibitemOpen [0]{}%
\providecommand \bibitemStop [0]{}%
\providecommand \bibitemNoStop [0]{.\EOS\space}%
\providecommand \EOS [0]{\spacefactor3000\relax}%
\providecommand \BibitemShut  [1]{\csname bibitem#1\endcsname}%
\let\auto@bib@innerbib\@empty
%</preamble>
\bibitem [{\citenamefont {Wang}\ \emph {et~al.}(2026)\citenamefont {Wang},
  \citenamefont {Xiao}, \citenamefont {Wang}, \citenamefont {Liu},
  \citenamefont {Li}, \citenamefont {Sun}, \citenamefont {Yang}, \citenamefont
  {Tao}, \citenamefont {Liu},\ and\ \citenamefont {Zhang}}]{bulk}%
  \BibitemOpen
  \bibfield  {author} {\bibinfo {author} {\bibfnamefont {Y.}~\bibnamefont
  {Wang}}, \bibinfo {author} {\bibfnamefont {L.}~\bibnamefont {Xiao}}, \bibinfo
  {author} {\bibfnamefont {L.}~\bibnamefont {Wang}}, \bibinfo {author}
  {\bibfnamefont {J.}~\bibnamefont {Liu}}, \bibinfo {author} {\bibfnamefont
  {F.}~\bibnamefont {Li}}, \bibinfo {author} {\bibfnamefont {B.}~\bibnamefont
  {Sun}}, \bibinfo {author} {\bibfnamefont {B.}~\bibnamefont {Yang}}, \bibinfo
  {author} {\bibfnamefont {X.}~\bibnamefont {Tao}}, \bibinfo {author}
  {\bibfnamefont {G.}~\bibnamefont {Liu}},\ and\ \bibinfo {author}
  {\bibfnamefont {J.}~\bibnamefont {Zhang}},\ }\href@noop {} {\bibinfo {title}
  {{Superconductivity above 90 K in pressurized infinite-layer LaNiO$_2$ single
  crystals}}},\ \bibinfo {howpublished}
  {\href{https://arxiv.org/abs/2612.33721v1}{arXiv:2612.33721v1}} (\bibinfo
  {year} {2026})\BibitemShut {NoStop}%
\bibitem [{\citenamefont {Li}\ \emph {et~al.}(2019)\citenamefont {Li},
  \citenamefont {Lee}, \citenamefont {Wang}, \citenamefont {Osada},
  \citenamefont {Crossley}, \citenamefont {Lee}, \citenamefont {Cui},
  \citenamefont {Hikita},\ and\ \citenamefont {Hwang}}]{li}%
  \BibitemOpen
  \bibfield  {author} {\bibinfo {author} {\bibfnamefont {D.}~\bibnamefont
  {Li}}, \bibinfo {author} {\bibfnamefont {K.}~\bibnamefont {Lee}}, \bibinfo
  {author} {\bibfnamefont {B.~Y.}\ \bibnamefont {Wang}}, \bibinfo {author}
  {\bibfnamefont {M.}~\bibnamefont {Osada}}, \bibinfo {author} {\bibfnamefont
  {S.}~\bibnamefont {Crossley}}, \bibinfo {author} {\bibfnamefont {H.~R.}\
  \bibnamefont {Lee}}, \bibinfo {author} {\bibfnamefont {Y.}~\bibnamefont
  {Cui}}, \bibinfo {author} {\bibfnamefont {Y.}~\bibnamefont {Hikita}},\ and\
  \bibinfo {author} {\bibfnamefont {H.~Y.}\ \bibnamefont {Hwang}},\ }\bibfield
  {title} {\bibinfo {title} {{Superconductivity in an infinite-layer
  nickelate}},\ }\href {https://doi.org/10.1038/s41586-019-1496-5} {\bibfield
  {journal} {\bibinfo  {journal} {Nature}\ }\textbf {\bibinfo {volume} {572}},\
  \bibinfo {pages} {624} (\bibinfo {year} {2019})}\BibitemShut {NoStop}%
\bibitem [{\citenamefont {Li}\ \emph {et~al.}(2020{\natexlab{a}})\citenamefont
  {Li}, \citenamefont {Wang}, \citenamefont {Lee}, \citenamefont {Harvey},
  \citenamefont {Osada}, \citenamefont {Goodge}, \citenamefont {Kourkoutis},\
  and\ \citenamefont {Hwang}}]{dome}%
  \BibitemOpen
  \bibfield  {author} {\bibinfo {author} {\bibfnamefont {D.}~\bibnamefont
  {Li}}, \bibinfo {author} {\bibfnamefont {B.~Y.}\ \bibnamefont {Wang}},
  \bibinfo {author} {\bibfnamefont {K.}~\bibnamefont {Lee}}, \bibinfo {author}
  {\bibfnamefont {S.~P.}\ \bibnamefont {Harvey}}, \bibinfo {author}
  {\bibfnamefont {M.}~\bibnamefont {Osada}}, \bibinfo {author} {\bibfnamefont
  {B.~H.}\ \bibnamefont {Goodge}}, \bibinfo {author} {\bibfnamefont {L.~F.}\
  \bibnamefont {Kourkoutis}},\ and\ \bibinfo {author} {\bibfnamefont {H.~Y.}\
  \bibnamefont {Hwang}},\ }\bibfield  {title} {\bibinfo {title}
  {{Superconducting Dome in Nd$_{1-x}$Sr$_x$NiO$_2$ Infinite Layer Films}},\
  }\href {https://doi.org/10.1103/PhysRevLett.125.027001} {\bibfield  {journal}
  {\bibinfo  {journal} {Physical Review Letters}\ }\textbf {\bibinfo {volume}
  {125}},\ \bibinfo {pages} {027001} (\bibinfo {year}
  {2020}{\natexlab{a}})}\BibitemShut {NoStop}%
\bibitem [{\citenamefont {Osada}\ \emph {et~al.}(2021)\citenamefont {Osada},
  \citenamefont {Wang}, \citenamefont {Goodge}, \citenamefont {Harvey},
  \citenamefont {Lee}, \citenamefont {Li}, \citenamefont {Kourkoutis},\ and\
  \citenamefont {Hwang}}]{osada}%
  \BibitemOpen
  \bibfield  {author} {\bibinfo {author} {\bibfnamefont {M.}~\bibnamefont
  {Osada}}, \bibinfo {author} {\bibfnamefont {B.~Y.}\ \bibnamefont {Wang}},
  \bibinfo {author} {\bibfnamefont {B.~H.}\ \bibnamefont {Goodge}}, \bibinfo
  {author} {\bibfnamefont {S.~P.}\ \bibnamefont {Harvey}}, \bibinfo {author}
  {\bibfnamefont {K.}~\bibnamefont {Lee}}, \bibinfo {author} {\bibfnamefont
  {D.}~\bibnamefont {Li}}, \bibinfo {author} {\bibfnamefont {L.~F.}\
  \bibnamefont {Kourkoutis}},\ and\ \bibinfo {author} {\bibfnamefont {H.~Y.}\
  \bibnamefont {Hwang}},\ }\bibfield  {title} {\bibinfo {title} {{Nickelate
  Superconductivity without Rare-Earth Magnetism: (La,Sr)NiO$_2$}},\ }\href
  {https://doi.org/10.1002/adma.202104083} {\bibfield  {journal} {\bibinfo
  {journal} {Advanced Materials}\ }\textbf {\bibinfo {volume} {33}},\ \bibinfo
  {pages} {2104083} (\bibinfo {year} {2021})}\BibitemShut {NoStop}%
\bibitem [{\citenamefont {Wang}\ \emph
  {et~al.}(2024{\natexlab{a}})\citenamefont {Wang}, \citenamefont {Lee},\ and\
  \citenamefont {Goodge}}]{reviewExp}%
  \BibitemOpen
  \bibfield  {author} {\bibinfo {author} {\bibfnamefont {B.~Y.}\ \bibnamefont
  {Wang}}, \bibinfo {author} {\bibfnamefont {K.}~\bibnamefont {Lee}},\ and\
  \bibinfo {author} {\bibfnamefont {B.~H.}\ \bibnamefont {Goodge}},\ }\bibfield
   {title} {\bibinfo {title} {{Experimental Progress in Superconducting
  Nickelates}},\ }\href
  {https://doi.org/10.1146/annurev-conmatphys-032922-093307} {\bibfield
  {journal} {\bibinfo  {journal} {Annual Review of Condensed Matter Physics}\
  }\textbf {\bibinfo {volume} {15}},\ \bibinfo {pages} {305} (\bibinfo {year}
  {2024}{\natexlab{a}})}\BibitemShut {NoStop}%
\bibitem [{\citenamefont {Chow}\ \emph {et~al.}(2025)\citenamefont {Chow},
  \citenamefont {Luo},\ and\ \citenamefont {Ariando}}]{sm}%
  \BibitemOpen
  \bibfield  {author} {\bibinfo {author} {\bibfnamefont {S.~L.~E.}\
  \bibnamefont {Chow}}, \bibinfo {author} {\bibfnamefont {Z.}~\bibnamefont
  {Luo}},\ and\ \bibinfo {author} {\bibfnamefont {A.}~\bibnamefont {Ariando}},\
  }\bibfield  {title} {\bibinfo {title} {{Bulk superconductivity near 40 K in
  hole-doped SmNiO$_2$ at ambient pressure}},\ }\href
  {https://doi.org/10.1038/s41586-025-08893-4} {\bibfield  {journal} {\bibinfo
  {journal} {Nature}\ }\textbf {\bibinfo {volume} {642}},\ \bibinfo {pages}
  {58} (\bibinfo {year} {2025})}\BibitemShut {NoStop}%
\bibitem [{\citenamefont {Li}\ \emph {et~al.}(2020{\natexlab{b}})\citenamefont
  {Li}, \citenamefont {He}, \citenamefont {Si}, \citenamefont {Zhu},
  \citenamefont {Zhang},\ and\ \citenamefont {Wen}}]{powderLi}%
  \BibitemOpen
  \bibfield  {author} {\bibinfo {author} {\bibfnamefont {Q.}~\bibnamefont
  {Li}}, \bibinfo {author} {\bibfnamefont {C.}~\bibnamefont {He}}, \bibinfo
  {author} {\bibfnamefont {J.}~\bibnamefont {Si}}, \bibinfo {author}
  {\bibfnamefont {X.}~\bibnamefont {Zhu}}, \bibinfo {author} {\bibfnamefont
  {Y.}~\bibnamefont {Zhang}},\ and\ \bibinfo {author} {\bibfnamefont {H.-H.}\
  \bibnamefont {Wen}},\ }\bibfield  {title} {\bibinfo {title} {{Absence of
  superconductivity in bulk Nd$_{1-x}$Sr$_x$NiO$_2$}},\ }\href
  {https://doi.org/10.1038/s43246-020-0018-1} {\bibfield  {journal} {\bibinfo
  {journal} {Communications Materials}\ }\textbf {\bibinfo {volume} {1}},\
  \bibinfo {pages} {16} (\bibinfo {year} {2020}{\natexlab{b}})}\BibitemShut
  {NoStop}%
\bibitem [{\citenamefont {Wang}\ \emph
  {et~al.}(2020{\natexlab{a}})\citenamefont {Wang}, \citenamefont {Zheng},
  \citenamefont {Krivyakina}, \citenamefont {Chmaissem}, \citenamefont {Lopes},
  \citenamefont {Lynn}, \citenamefont {Gallington}, \citenamefont {Ren},
  \citenamefont {Rosenkranz}, \citenamefont {Mitchell},\ and\ \citenamefont
  {Phelan}}]{powderWang}%
  \BibitemOpen
  \bibfield  {author} {\bibinfo {author} {\bibfnamefont {B.-X.}\ \bibnamefont
  {Wang}}, \bibinfo {author} {\bibfnamefont {H.}~\bibnamefont {Zheng}},
  \bibinfo {author} {\bibfnamefont {E.}~\bibnamefont {Krivyakina}}, \bibinfo
  {author} {\bibfnamefont {O.}~\bibnamefont {Chmaissem}}, \bibinfo {author}
  {\bibfnamefont {P.~P.}\ \bibnamefont {Lopes}}, \bibinfo {author}
  {\bibfnamefont {J.~W.}\ \bibnamefont {Lynn}}, \bibinfo {author}
  {\bibfnamefont {L.~C.}\ \bibnamefont {Gallington}}, \bibinfo {author}
  {\bibfnamefont {Y.}~\bibnamefont {Ren}}, \bibinfo {author} {\bibfnamefont
  {S.}~\bibnamefont {Rosenkranz}}, \bibinfo {author} {\bibfnamefont {J.~F.}\
  \bibnamefont {Mitchell}},\ and\ \bibinfo {author} {\bibfnamefont
  {D.}~\bibnamefont {Phelan}},\ }\bibfield  {title} {\bibinfo {title}
  {{Synthesis and characterization of bulk Nd$_{1-x}$Sr$_x$NiO$_2$ and
  Nd$_{1-x}$Sr$_x$NiO$_3$}},\ }\href
  {https://doi.org/10.1103/PhysRevMaterials.4.084409} {\bibfield  {journal}
  {\bibinfo  {journal} {Physical Review Materials}\ }\textbf {\bibinfo {volume}
  {4}},\ \bibinfo {pages} {084409} (\bibinfo {year}
  {2020}{\natexlab{a}})}\BibitemShut {NoStop}%
\bibitem [{\citenamefont {Puphal}\ \emph {et~al.}(2021)\citenamefont {Puphal},
  \citenamefont {Wu}, \citenamefont {F{\"u}rsich}, \citenamefont {Lee},
  \citenamefont {Pakdaman}, \citenamefont {Bruin}, \citenamefont {Nuss},
  \citenamefont {Suyolcu}, \citenamefont {van Aken}, \citenamefont {Keimer},
  \citenamefont {Isobe},\ and\ \citenamefont {Hepting}}]{puphal}%
  \BibitemOpen
  \bibfield  {author} {\bibinfo {author} {\bibfnamefont {P.}~\bibnamefont
  {Puphal}}, \bibinfo {author} {\bibfnamefont {Y.-M.}\ \bibnamefont {Wu}},
  \bibinfo {author} {\bibfnamefont {K.}~\bibnamefont {F{\"u}rsich}}, \bibinfo
  {author} {\bibfnamefont {H.}~\bibnamefont {Lee}}, \bibinfo {author}
  {\bibfnamefont {M.}~\bibnamefont {Pakdaman}}, \bibinfo {author}
  {\bibfnamefont {J.~A.~N.}\ \bibnamefont {Bruin}}, \bibinfo {author}
  {\bibfnamefont {J.}~\bibnamefont {Nuss}}, \bibinfo {author} {\bibfnamefont
  {Y.~E.}\ \bibnamefont {Suyolcu}}, \bibinfo {author} {\bibfnamefont {P.~A.}\
  \bibnamefont {van Aken}}, \bibinfo {author} {\bibfnamefont {B.}~\bibnamefont
  {Keimer}}, \bibinfo {author} {\bibfnamefont {M.}~\bibnamefont {Isobe}},\ and\
  \bibinfo {author} {\bibfnamefont {M.}~\bibnamefont {Hepting}},\ }\bibfield
  {title} {\bibinfo {title} {{Topotactic transformation of single crystals:
  From perovskite to infinite-layer nickelates}},\ }\href
  {https://doi.org/10.1126/sciadv.abl8091} {\bibfield  {journal} {\bibinfo
  {journal} {Science Advances}\ }\textbf {\bibinfo {volume} {7}},\ \bibinfo
  {pages} {eabl8091} (\bibinfo {year} {2021})}\BibitemShut {NoStop}%
\bibitem [{\citenamefont {Wang}\ \emph {et~al.}(2022)\citenamefont {Wang},
  \citenamefont {Yang}, \citenamefont {Yang}, \citenamefont {Chen},
  \citenamefont {Zhang}, \citenamefont {Zhang}, \citenamefont {Zhu},
  \citenamefont {Uwatoko}, \citenamefont {Gu}, \citenamefont {Dong},
  \citenamefont {Sun}, \citenamefont {Jin},\ and\ \citenamefont {Cheng}}]{pr}%
  \BibitemOpen
  \bibfield  {author} {\bibinfo {author} {\bibfnamefont {N.~N.}\ \bibnamefont
  {Wang}}, \bibinfo {author} {\bibfnamefont {M.~W.}\ \bibnamefont {Yang}},
  \bibinfo {author} {\bibfnamefont {Z.}~\bibnamefont {Yang}}, \bibinfo {author}
  {\bibfnamefont {K.~Y.}\ \bibnamefont {Chen}}, \bibinfo {author}
  {\bibfnamefont {H.}~\bibnamefont {Zhang}}, \bibinfo {author} {\bibfnamefont
  {Q.~H.}\ \bibnamefont {Zhang}}, \bibinfo {author} {\bibfnamefont {Z.~H.}\
  \bibnamefont {Zhu}}, \bibinfo {author} {\bibfnamefont {Y.}~\bibnamefont
  {Uwatoko}}, \bibinfo {author} {\bibfnamefont {L.}~\bibnamefont {Gu}},
  \bibinfo {author} {\bibfnamefont {X.~L.}\ \bibnamefont {Dong}}, \bibinfo
  {author} {\bibfnamefont {J.~P.}\ \bibnamefont {Sun}}, \bibinfo {author}
  {\bibfnamefont {K.~J.}\ \bibnamefont {Jin}},\ and\ \bibinfo {author}
  {\bibfnamefont {J.-G.}\ \bibnamefont {Cheng}},\ }\bibfield  {title} {\bibinfo
  {title} {{Pressure-induced monotonic enhancement of $T_c$ to over 30 K in
  superconducting Pr$_{0.82}$Sr$_{0.18}$NiO$_2$ thin films}},\ }\href
  {https://doi.org/10.1038/s41467-022-32065-x} {\bibfield  {journal} {\bibinfo
  {journal} {Nature Communications}\ }\textbf {\bibinfo {volume} {13}},\
  \bibinfo {pages} {4367} (\bibinfo {year} {2022})}\BibitemShut {NoStop}%
\bibitem [{\citenamefont {Wang}\ \emph
  {et~al.}(2024{\natexlab{b}})\citenamefont {Wang}, \citenamefont {Wang},
  \citenamefont {Gao}, \citenamefont {Chen}, \citenamefont {Hou}, \citenamefont
  {Ren}, \citenamefont {Uwatoko}, \citenamefont {Wang}, \citenamefont {Zhu},
  \citenamefont {Sun},\ and\ \citenamefont {Cheng}}]{ndfilm}%
  \BibitemOpen
  \bibfield  {author} {\bibinfo {author} {\bibfnamefont {N.~N.}\ \bibnamefont
  {Wang}}, \bibinfo {author} {\bibfnamefont {G.}~\bibnamefont {Wang}}, \bibinfo
  {author} {\bibfnamefont {Q.}~\bibnamefont {Gao}}, \bibinfo {author}
  {\bibfnamefont {K.~Y.}\ \bibnamefont {Chen}}, \bibinfo {author}
  {\bibfnamefont {J.}~\bibnamefont {Hou}}, \bibinfo {author} {\bibfnamefont
  {X.~L.}\ \bibnamefont {Ren}}, \bibinfo {author} {\bibfnamefont
  {Y.}~\bibnamefont {Uwatoko}}, \bibinfo {author} {\bibfnamefont {B.~S.}\
  \bibnamefont {Wang}}, \bibinfo {author} {\bibfnamefont {Z.~H.}\ \bibnamefont
  {Zhu}}, \bibinfo {author} {\bibfnamefont {J.~P.}\ \bibnamefont {Sun}},\ and\
  \bibinfo {author} {\bibfnamefont {J.-G.}\ \bibnamefont {Cheng}},\ }\bibfield
  {title} {\bibinfo {title} {{Pressure-induced linear enhancement of the
  superconducting transition in Nd$_{0.8}$Sr$_{0.2}$NiO$_2$ thin films}},\
  }\href {https://doi.org/10.1088/1361-648X/ad136c} {\bibfield  {journal}
  {\bibinfo  {journal} {Journal of Physics: Condensed Matter}\ }\textbf
  {\bibinfo {volume} {36}},\ \bibinfo {pages} {125601} (\bibinfo {year}
  {2024}{\natexlab{b}})}\BibitemShut {NoStop}%
\bibitem [{\citenamefont {Sun}\ \emph {et~al.}(2026)\citenamefont {Sun},
  \citenamefont {Sun}, \citenamefont {Wu}, \citenamefont {Dong}, \citenamefont
  {Shi}, \citenamefont {Zhu}, \citenamefont {Yu}, \citenamefont {Held},
  \citenamefont {Wang}, \citenamefont {Si}, \citenamefont {Nie},\ and\
  \citenamefont {Cheng}}]{sun}%
  \BibitemOpen
  \bibfield  {author} {\bibinfo {author} {\bibfnamefont {J.}~\bibnamefont
  {Sun}}, \bibinfo {author} {\bibfnamefont {W.}~\bibnamefont {Sun}}, \bibinfo
  {author} {\bibfnamefont {W.}~\bibnamefont {Wu}}, \bibinfo {author}
  {\bibfnamefont {Q.}~\bibnamefont {Dong}}, \bibinfo {author} {\bibfnamefont
  {T.}~\bibnamefont {Shi}}, \bibinfo {author} {\bibfnamefont {L.}~\bibnamefont
  {Zhu}}, \bibinfo {author} {\bibfnamefont {Y.}~\bibnamefont {Yu}}, \bibinfo
  {author} {\bibfnamefont {K.}~\bibnamefont {Held}}, \bibinfo {author}
  {\bibfnamefont {B.}~\bibnamefont {Wang}}, \bibinfo {author} {\bibfnamefont
  {L.}~\bibnamefont {Si}}, \bibinfo {author} {\bibfnamefont {Y.}~\bibnamefont
  {Nie}},\ and\ \bibinfo {author} {\bibfnamefont {J.}~\bibnamefont {Cheng}},\
  }\bibfield  {title} {\bibinfo {title} {{Positive pressure effect on the
  superconducting transition in an infinite-layer nickelate
  La$_{0.8}$Sr$_{0.2}$NiO$_2$ thin film}},\ }\href
  {https://doi.org/10.1103/4h3v-tjwz} {\bibfield  {journal} {\bibinfo
  {journal} {Physical Review B}\ }\textbf {\bibinfo {volume} {114}},\ \bibinfo
  {pages} {194509} (\bibinfo {year} {2026})}\BibitemShut {NoStop}%
\bibitem [{\citenamefont {Lee}\ \emph {et~al.}(2026)\citenamefont {Lee},
  \citenamefont {Wang}, \citenamefont {Wei}, \citenamefont {Zhang},
  \citenamefont {Chariton}, \citenamefont {Prakapenka}, \citenamefont {Yu},
  \citenamefont {Mao}, \citenamefont {Lin},\ and\ \citenamefont {Hwang}}]{lee}%
  \BibitemOpen
  \bibfield  {author} {\bibinfo {author} {\bibfnamefont {Y.}~\bibnamefont
  {Lee}}, \bibinfo {author} {\bibfnamefont {M.}~\bibnamefont {Wang}}, \bibinfo
  {author} {\bibfnamefont {X.}~\bibnamefont {Wei}}, \bibinfo {author}
  {\bibfnamefont {D.}~\bibnamefont {Zhang}}, \bibinfo {author} {\bibfnamefont
  {S.}~\bibnamefont {Chariton}}, \bibinfo {author} {\bibfnamefont {V.~B.}\
  \bibnamefont {Prakapenka}}, \bibinfo {author} {\bibfnamefont
  {Y.}~\bibnamefont {Yu}}, \bibinfo {author} {\bibfnamefont {W.~L.}\
  \bibnamefont {Mao}}, \bibinfo {author} {\bibfnamefont {Y.}~\bibnamefont
  {Lin}},\ and\ \bibinfo {author} {\bibfnamefont {H.~Y.}\ \bibnamefont
  {Hwang}},\ }\bibfield  {title} {\bibinfo {title} {{High-temperature
  superconductivity in Nd$_{0.85}$Sr$_{0.15}$NiO$_2$ membranes under
  pressure}},\ }\href {https://doi.org/10.1038/s41586-026-11385-8} {\bibfield
  {journal} {\bibinfo  {journal} {Nature}\ }\textbf {\bibinfo {volume} {660}},\
  \bibinfo {pages} {689} (\bibinfo {year} {2026})}\BibitemShut {NoStop}%
\bibitem [{\citenamefont {Cai}\ \emph {et~al.}(2026)\citenamefont {Cai},
  \citenamefont {Tian}, \citenamefont {Yan}, \citenamefont {Zhao},
  \citenamefont {Hao}, \citenamefont {Zhang}, \citenamefont {Sun},
  \citenamefont {Ding}, \citenamefont {Wu}, \citenamefont {Mao}, \citenamefont
  {Bozovic}, \citenamefont {Nie},\ and\ \citenamefont {Sun}}]{cai}%
  \BibitemOpen
  \bibfield  {author} {\bibinfo {author} {\bibfnamefont {S.}~\bibnamefont
  {Cai}}, \bibinfo {author} {\bibfnamefont {Y.}~\bibnamefont {Tian}}, \bibinfo
  {author} {\bibfnamefont {S.}~\bibnamefont {Yan}}, \bibinfo {author}
  {\bibfnamefont {J.}~\bibnamefont {Zhao}}, \bibinfo {author} {\bibfnamefont
  {B.}~\bibnamefont {Hao}}, \bibinfo {author} {\bibfnamefont {J.}~\bibnamefont
  {Zhang}}, \bibinfo {author} {\bibfnamefont {S.}~\bibnamefont {Sun}}, \bibinfo
  {author} {\bibfnamefont {Y.}~\bibnamefont {Ding}}, \bibinfo {author}
  {\bibfnamefont {Q.}~\bibnamefont {Wu}}, \bibinfo {author} {\bibfnamefont
  {H.-k.}\ \bibnamefont {Mao}}, \bibinfo {author} {\bibfnamefont
  {I.}~\bibnamefont {Bozovic}}, \bibinfo {author} {\bibfnamefont
  {Y.}~\bibnamefont {Nie}},\ and\ \bibinfo {author} {\bibfnamefont
  {L.}~\bibnamefont {Sun}},\ }\href@noop {} {\bibinfo {title} {{Enhanced and
  robust superconductivity in La$_{0.8}$Sr$_{0.2}$NiO$_2$ membranes compressed
  up to 210 GPa}}},\ \bibinfo {howpublished}
  {\href{https://arxiv.org/abs/2608.02042}{arXiv:2608.02042}} (\bibinfo {year}
  {2026})\BibitemShut {NoStop}%
\bibitem [{\citenamefont {Anisimov}\ \emph {et~al.}(1999)\citenamefont
  {Anisimov}, \citenamefont {Bukhvalov},\ and\ \citenamefont
  {Rice}}]{anisimov}%
  \BibitemOpen
  \bibfield  {author} {\bibinfo {author} {\bibfnamefont {V.~I.}\ \bibnamefont
  {Anisimov}}, \bibinfo {author} {\bibfnamefont {D.}~\bibnamefont
  {Bukhvalov}},\ and\ \bibinfo {author} {\bibfnamefont {T.~M.}\ \bibnamefont
  {Rice}},\ }\bibfield  {title} {\bibinfo {title} {{Electronic structure of
  possible nickelate analogs to the cuprates}},\ }\href
  {https://doi.org/10.1103/PhysRevB.59.7901} {\bibfield  {journal} {\bibinfo
  {journal} {Physical Review B}\ }\textbf {\bibinfo {volume} {59}},\ \bibinfo
  {pages} {7901} (\bibinfo {year} {1999})}\BibitemShut {NoStop}%
\bibitem [{\citenamefont {Botana}\ and\ \citenamefont {Norman}(2020)}]{botana}%
  \BibitemOpen
  \bibfield  {author} {\bibinfo {author} {\bibfnamefont {A.~S.}\ \bibnamefont
  {Botana}}\ and\ \bibinfo {author} {\bibfnamefont {M.~R.}\ \bibnamefont
  {Norman}},\ }\bibfield  {title} {\bibinfo {title} {{Similarities and
  Differences between LaNiO$_2$ and CaCuO$_2$ and Implications for
  Superconductivity}},\ }\href {https://doi.org/10.1103/physrevx.10.011024}
  {\bibfield  {journal} {\bibinfo  {journal} {Physical Review X}\ }\textbf
  {\bibinfo {volume} {10}},\ \bibinfo {pages} {011024} (\bibinfo {year}
  {2020})}\BibitemShut {NoStop}%
\bibitem [{\citenamefont {Nomura}\ and\ \citenamefont
  {Arita}(2022)}]{reviewTheory}%
  \BibitemOpen
  \bibfield  {author} {\bibinfo {author} {\bibfnamefont {Y.}~\bibnamefont
  {Nomura}}\ and\ \bibinfo {author} {\bibfnamefont {R.}~\bibnamefont {Arita}},\
  }\bibfield  {title} {\bibinfo {title} {{Superconductivity in infinite-layer
  nickelates}},\ }\href {https://doi.org/10.1088/1361-6633/ac5a60} {\bibfield
  {journal} {\bibinfo  {journal} {Reports on Progress in Physics}\ }\textbf
  {\bibinfo {volume} {85}},\ \bibinfo {pages} {052501} (\bibinfo {year}
  {2022})}\BibitemShut {NoStop}%
\bibitem [{\citenamefont {Hepting}\ \emph {et~al.}(2020)\citenamefont
  {Hepting}, \citenamefont {Li}, \citenamefont {Jia}, \citenamefont {Lu},
  \citenamefont {Paris}, \citenamefont {Tseng}, \citenamefont {Feng},
  \citenamefont {Osada}, \citenamefont {Been}, \citenamefont {Hikita},
  \citenamefont {Chuang}, \citenamefont {Hussain}, \citenamefont {Zhou},
  \citenamefont {Nag}, \citenamefont {Garcia-Fernandez}, \citenamefont {Rossi},
  \citenamefont {Huang}, \citenamefont {Huang}, \citenamefont {Shen},
  \citenamefont {Schmitt}, \citenamefont {Hwang}, \citenamefont {Moritz},
  \citenamefont {Zaanen}, \citenamefont {Devereaux},\ and\ \citenamefont
  {Lee}}]{hepting}%
  \BibitemOpen
  \bibfield  {author} {\bibinfo {author} {\bibfnamefont {M.}~\bibnamefont
  {Hepting}}, \bibinfo {author} {\bibfnamefont {D.}~\bibnamefont {Li}},
  \bibinfo {author} {\bibfnamefont {C.~J.}\ \bibnamefont {Jia}}, \bibinfo
  {author} {\bibfnamefont {H.}~\bibnamefont {Lu}}, \bibinfo {author}
  {\bibfnamefont {E.}~\bibnamefont {Paris}}, \bibinfo {author} {\bibfnamefont
  {Y.}~\bibnamefont {Tseng}}, \bibinfo {author} {\bibfnamefont
  {X.}~\bibnamefont {Feng}}, \bibinfo {author} {\bibfnamefont {M.}~\bibnamefont
  {Osada}}, \bibinfo {author} {\bibfnamefont {E.}~\bibnamefont {Been}},
  \bibinfo {author} {\bibfnamefont {Y.}~\bibnamefont {Hikita}}, \bibinfo
  {author} {\bibfnamefont {Y.-D.}\ \bibnamefont {Chuang}}, \bibinfo {author}
  {\bibfnamefont {Z.}~\bibnamefont {Hussain}}, \bibinfo {author} {\bibfnamefont
  {K.~J.}\ \bibnamefont {Zhou}}, \bibinfo {author} {\bibfnamefont
  {A.}~\bibnamefont {Nag}}, \bibinfo {author} {\bibfnamefont {M.}~\bibnamefont
  {Garcia-Fernandez}}, \bibinfo {author} {\bibfnamefont {M.}~\bibnamefont
  {Rossi}}, \bibinfo {author} {\bibfnamefont {H.~Y.}\ \bibnamefont {Huang}},
  \bibinfo {author} {\bibfnamefont {D.~J.}\ \bibnamefont {Huang}}, \bibinfo
  {author} {\bibfnamefont {Z.~X.}\ \bibnamefont {Shen}}, \bibinfo {author}
  {\bibfnamefont {T.}~\bibnamefont {Schmitt}}, \bibinfo {author} {\bibfnamefont
  {H.~Y.}\ \bibnamefont {Hwang}}, \bibinfo {author} {\bibfnamefont
  {B.}~\bibnamefont {Moritz}}, \bibinfo {author} {\bibfnamefont
  {J.}~\bibnamefont {Zaanen}}, \bibinfo {author} {\bibfnamefont {T.~P.}\
  \bibnamefont {Devereaux}},\ and\ \bibinfo {author} {\bibfnamefont {W.~S.}\
  \bibnamefont {Lee}},\ }\bibfield  {title} {\bibinfo {title} {{Electronic
  structure of the parent compound of superconducting infinite-layer
  nickelates}},\ }\href {https://doi.org/10.1038/s41563-019-0585-z} {\bibfield
  {journal} {\bibinfo  {journal} {Nature Materials}\ }\textbf {\bibinfo
  {volume} {19}},\ \bibinfo {pages} {381} (\bibinfo {year} {2020})}\BibitemShut
  {NoStop}%
\bibitem [{\citenamefont {Karp}\ \emph {et~al.}(2020)\citenamefont {Karp},
  \citenamefont {Botana}, \citenamefont {Norman}, \citenamefont {Park},
  \citenamefont {Zingl},\ and\ \citenamefont {Millis}}]{karp}%
  \BibitemOpen
  \bibfield  {author} {\bibinfo {author} {\bibfnamefont {J.}~\bibnamefont
  {Karp}}, \bibinfo {author} {\bibfnamefont {A.~S.}\ \bibnamefont {Botana}},
  \bibinfo {author} {\bibfnamefont {M.~R.}\ \bibnamefont {Norman}}, \bibinfo
  {author} {\bibfnamefont {H.}~\bibnamefont {Park}}, \bibinfo {author}
  {\bibfnamefont {M.}~\bibnamefont {Zingl}},\ and\ \bibinfo {author}
  {\bibfnamefont {A.}~\bibnamefont {Millis}},\ }\bibfield  {title} {\bibinfo
  {title} {{Many-Body Electronic Structure of NdNiO$_2$ and CaCuO$_2$}},\
  }\href {https://doi.org/10.1103/PhysRevX.10.021061} {\bibfield  {journal}
  {\bibinfo  {journal} {Physical Review X}\ }\textbf {\bibinfo {volume} {10}},\
  \bibinfo {pages} {021061} (\bibinfo {year} {2020})}\BibitemShut {NoStop}%
\bibitem [{\citenamefont {Nomura}\ \emph {et~al.}(2019)\citenamefont {Nomura},
  \citenamefont {Hirayama}, \citenamefont {Tadano}, \citenamefont {Yoshimoto},
  \citenamefont {Nakamura},\ and\ \citenamefont {Arita}}]{nomura}%
  \BibitemOpen
  \bibfield  {author} {\bibinfo {author} {\bibfnamefont {Y.}~\bibnamefont
  {Nomura}}, \bibinfo {author} {\bibfnamefont {M.}~\bibnamefont {Hirayama}},
  \bibinfo {author} {\bibfnamefont {T.}~\bibnamefont {Tadano}}, \bibinfo
  {author} {\bibfnamefont {Y.}~\bibnamefont {Yoshimoto}}, \bibinfo {author}
  {\bibfnamefont {K.}~\bibnamefont {Nakamura}},\ and\ \bibinfo {author}
  {\bibfnamefont {R.}~\bibnamefont {Arita}},\ }\bibfield  {title} {\bibinfo
  {title} {{Formation of a two-dimensional single-component correlated electron
  system and band engineering in the nickelate superconductor NdNiO$_2$}},\
  }\href {https://doi.org/10.1103/physrevb.100.205138} {\bibfield  {journal}
  {\bibinfo  {journal} {Physical Review B}\ }\textbf {\bibinfo {volume}
  {100}},\ \bibinfo {pages} {205138} (\bibinfo {year} {2019})}\BibitemShut
  {NoStop}%
\bibitem [{\citenamefont {Foyevtsova}\ \emph {et~al.}(2023)\citenamefont
  {Foyevtsova}, \citenamefont {Elfimov},\ and\ \citenamefont
  {Sawatzky}}]{electride}%
  \BibitemOpen
  \bibfield  {author} {\bibinfo {author} {\bibfnamefont {K.}~\bibnamefont
  {Foyevtsova}}, \bibinfo {author} {\bibfnamefont {I.}~\bibnamefont
  {Elfimov}},\ and\ \bibinfo {author} {\bibfnamefont {G.~A.}\ \bibnamefont
  {Sawatzky}},\ }\bibfield  {title} {\bibinfo {title} {{Distinct electridelike
  nature of infinite-layer nickelates and the resulting theoretical challenges
  to calculate their electronic structure}},\ }\href
  {https://doi.org/10.1103/PhysRevB.108.205124} {\bibfield  {journal} {\bibinfo
   {journal} {Physical Review B}\ }\textbf {\bibinfo {volume} {108}},\ \bibinfo
  {pages} {205124} (\bibinfo {year} {2023})}\BibitemShut {NoStop}%
\bibitem [{\citenamefont {Li}\ \emph {et~al.}(2025)\citenamefont {Li},
  \citenamefont {Chen}, \citenamefont {Ding}, \citenamefont {Zhuang},
  \citenamefont {Guo}, \citenamefont {Chen}, \citenamefont {Fan}, \citenamefont
  {Ye}, \citenamefont {An}, \citenamefont {Sangphet}, \citenamefont {Tang},
  \citenamefont {Wang}, \citenamefont {Huang}, \citenamefont {Xu},
  \citenamefont {Feng},\ and\ \citenamefont {Peng}}]{electrideExp}%
  \BibitemOpen
  \bibfield  {author} {\bibinfo {author} {\bibfnamefont {C.}~\bibnamefont
  {Li}}, \bibinfo {author} {\bibfnamefont {Y.}~\bibnamefont {Chen}}, \bibinfo
  {author} {\bibfnamefont {X.}~\bibnamefont {Ding}}, \bibinfo {author}
  {\bibfnamefont {Y.}~\bibnamefont {Zhuang}}, \bibinfo {author} {\bibfnamefont
  {N.}~\bibnamefont {Guo}}, \bibinfo {author} {\bibfnamefont {Z.}~\bibnamefont
  {Chen}}, \bibinfo {author} {\bibfnamefont {Y.}~\bibnamefont {Fan}}, \bibinfo
  {author} {\bibfnamefont {J.}~\bibnamefont {Ye}}, \bibinfo {author}
  {\bibfnamefont {Z.}~\bibnamefont {An}}, \bibinfo {author} {\bibfnamefont
  {S.}~\bibnamefont {Sangphet}}, \bibinfo {author} {\bibfnamefont
  {S.}~\bibnamefont {Tang}}, \bibinfo {author} {\bibfnamefont {X.}~\bibnamefont
  {Wang}}, \bibinfo {author} {\bibfnamefont {H.}~\bibnamefont {Huang}},
  \bibinfo {author} {\bibfnamefont {H.}~\bibnamefont {Xu}}, \bibinfo {author}
  {\bibfnamefont {D.}~\bibnamefont {Feng}},\ and\ \bibinfo {author}
  {\bibfnamefont {R.}~\bibnamefont {Peng}},\ }\bibfield  {title} {\bibinfo
  {title} {{Observation of Electridelike $s$ States Coexisting with Correlated
  $d$ Electrons in NdNiO$_2$}},\ }\href {https://doi.org/10.1103/tptb-8hb4}
  {\bibfield  {journal} {\bibinfo  {journal} {Physical Review Letters}\
  }\textbf {\bibinfo {volume} {135}},\ \bibinfo {pages} {116501} (\bibinfo
  {year} {2025})}\BibitemShut {NoStop}%
\bibitem [{\citenamefont {Zhang}\ \emph {et~al.}(2020)\citenamefont {Zhang},
  \citenamefont {Yang},\ and\ \citenamefont {Zhang}}]{zhang}%
  \BibitemOpen
  \bibfield  {author} {\bibinfo {author} {\bibfnamefont {G.-M.}\ \bibnamefont
  {Zhang}}, \bibinfo {author} {\bibfnamefont {Y.-f.}\ \bibnamefont {Yang}},\
  and\ \bibinfo {author} {\bibfnamefont {F.-C.}\ \bibnamefont {Zhang}},\
  }\bibfield  {title} {\bibinfo {title} {{Self-doped Mott insulator for parent
  compounds of nickelate superconductors}},\ }\href
  {https://doi.org/10.1103/PhysRevB.101.020501} {\bibfield  {journal} {\bibinfo
   {journal} {Physical Review B}\ }\textbf {\bibinfo {volume} {101}},\ \bibinfo
  {pages} {020501} (\bibinfo {year} {2020})}\BibitemShut {NoStop}%
\bibitem [{\citenamefont {Kitatani}\ \emph {et~al.}(2020)\citenamefont
  {Kitatani}, \citenamefont {Si}, \citenamefont {Janson}, \citenamefont
  {Arita}, \citenamefont {Zhong},\ and\ \citenamefont {Held}}]{kitatani}%
  \BibitemOpen
  \bibfield  {author} {\bibinfo {author} {\bibfnamefont {M.}~\bibnamefont
  {Kitatani}}, \bibinfo {author} {\bibfnamefont {L.}~\bibnamefont {Si}},
  \bibinfo {author} {\bibfnamefont {O.}~\bibnamefont {Janson}}, \bibinfo
  {author} {\bibfnamefont {R.}~\bibnamefont {Arita}}, \bibinfo {author}
  {\bibfnamefont {Z.}~\bibnamefont {Zhong}},\ and\ \bibinfo {author}
  {\bibfnamefont {K.}~\bibnamefont {Held}},\ }\bibfield  {title} {\bibinfo
  {title} {{Nickelate superconductors---a renaissance of the one-band Hubbard
  model}},\ }\href {https://doi.org/10.1038/s41535-020-00260-y} {\bibfield
  {journal} {\bibinfo  {journal} {npj Quantum Materials}\ }\textbf {\bibinfo
  {volume} {5}},\ \bibinfo {pages} {59} (\bibinfo {year} {2020})}\BibitemShut
  {NoStop}%
\bibitem [{\citenamefont {Li}\ and\ \citenamefont {Louie}(2024)}]{twogap}%
  \BibitemOpen
  \bibfield  {author} {\bibinfo {author} {\bibfnamefont {Z.}~\bibnamefont
  {Li}}\ and\ \bibinfo {author} {\bibfnamefont {S.~G.}\ \bibnamefont {Louie}},\
  }\bibfield  {title} {\bibinfo {title} {{Two-Gap Superconductivity and the
  Decisive Role of Rare-Earth $d$ Electrons in Infinite-Layer Nickelates}},\
  }\href {https://doi.org/10.1103/PhysRevLett.133.126401} {\bibfield  {journal}
  {\bibinfo  {journal} {Physical Review Letters}\ }\textbf {\bibinfo {volume}
  {133}},\ \bibinfo {pages} {126401} (\bibinfo {year} {2024})}\BibitemShut
  {NoStop}%
\bibitem [{\citenamefont {Jakubczyk}\ \emph {et~al.}(2025)\citenamefont
  {Jakubczyk}, \citenamefont {Consiglio}, \citenamefont {{Di Sante}},
  \citenamefont {Thomale},\ and\ \citenamefont {Timm}}]{jakubczyk}%
  \BibitemOpen
  \bibfield  {author} {\bibinfo {author} {\bibfnamefont {F.}~\bibnamefont
  {Jakubczyk}}, \bibinfo {author} {\bibfnamefont {A.}~\bibnamefont
  {Consiglio}}, \bibinfo {author} {\bibfnamefont {D.}~\bibnamefont {{Di
  Sante}}}, \bibinfo {author} {\bibfnamefont {R.}~\bibnamefont {Thomale}},\
  and\ \bibinfo {author} {\bibfnamefont {C.}~\bibnamefont {Timm}},\ }\bibfield
  {title} {\bibinfo {title} {{Orbital-selective spin-triplet superconductivity
  in infinite-layer LaNiO$_2$}},\ }\href {https://doi.org/10.1103/bq5m-yw6f}
  {\bibfield  {journal} {\bibinfo  {journal} {Physical Review B}\ }\textbf
  {\bibinfo {volume} {112}},\ \bibinfo {pages} {L100503} (\bibinfo {year}
  {2025})}\BibitemShut {NoStop}%
\bibitem [{\citenamefont {Worm}\ \emph {et~al.}(2024)\citenamefont {Worm},
  \citenamefont {Wang}, \citenamefont {Kitatani}, \citenamefont {Biało},
  \citenamefont {Gao}, \citenamefont {Ren}, \citenamefont {Choi}, \citenamefont
  {Csontosová}, \citenamefont {Zhou}, \citenamefont {Zhou}, \citenamefont
  {Zhu}, \citenamefont {Si}, \citenamefont {Chang}, \citenamefont {Tomczak},\
  and\ \citenamefont {Held}}]{worm}%
  \BibitemOpen
  \bibfield  {author} {\bibinfo {author} {\bibfnamefont {P.}~\bibnamefont
  {Worm}}, \bibinfo {author} {\bibfnamefont {Q.}~\bibnamefont {Wang}}, \bibinfo
  {author} {\bibfnamefont {M.}~\bibnamefont {Kitatani}}, \bibinfo {author}
  {\bibfnamefont {I.}~\bibnamefont {Biało}}, \bibinfo {author} {\bibfnamefont
  {Q.}~\bibnamefont {Gao}}, \bibinfo {author} {\bibfnamefont {X.}~\bibnamefont
  {Ren}}, \bibinfo {author} {\bibfnamefont {J.}~\bibnamefont {Choi}}, \bibinfo
  {author} {\bibfnamefont {D.}~\bibnamefont {Csontosová}}, \bibinfo {author}
  {\bibfnamefont {K.-J.}\ \bibnamefont {Zhou}}, \bibinfo {author}
  {\bibfnamefont {X.}~\bibnamefont {Zhou}}, \bibinfo {author} {\bibfnamefont
  {Z.}~\bibnamefont {Zhu}}, \bibinfo {author} {\bibfnamefont {L.}~\bibnamefont
  {Si}}, \bibinfo {author} {\bibfnamefont {J.}~\bibnamefont {Chang}}, \bibinfo
  {author} {\bibfnamefont {J.~M.}\ \bibnamefont {Tomczak}},\ and\ \bibinfo
  {author} {\bibfnamefont {K.}~\bibnamefont {Held}},\ }\bibfield  {title}
  {\bibinfo {title} {{Spin fluctuations sufficient to mediate superconductivity
  in nickelates}},\ }\href {https://doi.org/10.1103/physrevb.109.235126}
  {\bibfield  {journal} {\bibinfo  {journal} {Physical Review B}\ }\textbf
  {\bibinfo {volume} {109}},\ \bibinfo {pages} {235126} (\bibinfo {year}
  {2024})}\BibitemShut {NoStop}%
\bibitem [{\citenamefont {Kang}\ and\ \citenamefont {Kotliar}(2021)}]{kang}%
  \BibitemOpen
  \bibfield  {author} {\bibinfo {author} {\bibfnamefont {C.-J.}\ \bibnamefont
  {Kang}}\ and\ \bibinfo {author} {\bibfnamefont {G.}~\bibnamefont {Kotliar}},\
  }\bibfield  {title} {\bibinfo {title} {{Optical Properties of the
  Infinite-Layer La$_{1-x}$Sr$_x$NiO$_2$ and Hidden Hund's Physics}},\ }\href
  {https://doi.org/10.1103/PhysRevLett.126.127401} {\bibfield  {journal}
  {\bibinfo  {journal} {Physical Review Letters}\ }\textbf {\bibinfo {volume}
  {126}},\ \bibinfo {pages} {127401} (\bibinfo {year} {2021})}\BibitemShut
  {NoStop}%
\bibitem [{\citenamefont {Sharma}\ \emph {et~al.}(2024)\citenamefont {Sharma},
  \citenamefont {Jung}, \citenamefont {LaBollita},\ and\ \citenamefont
  {Botana}}]{sharmaPressure}%
  \BibitemOpen
  \bibfield  {author} {\bibinfo {author} {\bibfnamefont {S.}~\bibnamefont
  {Sharma}}, \bibinfo {author} {\bibfnamefont {M.-C.}\ \bibnamefont {Jung}},
  \bibinfo {author} {\bibfnamefont {H.}~\bibnamefont {LaBollita}},\ and\
  \bibinfo {author} {\bibfnamefont {A.~S.}\ \bibnamefont {Botana}},\ }\bibfield
   {title} {\bibinfo {title} {{Pressure effects on the electronic structure and
  magnetic properties of infinite-layer nickelates}},\ }\href
  {https://doi.org/10.1103/PhysRevB.110.155156} {\bibfield  {journal} {\bibinfo
   {journal} {Physical Review B}\ }\textbf {\bibinfo {volume} {110}},\ \bibinfo
  {pages} {155156} (\bibinfo {year} {2024})}\BibitemShut {NoStop}%
\bibitem [{\citenamefont {Rathnayaka}\ \emph {et~al.}(2025)\citenamefont
  {Rathnayaka}, \citenamefont {Yano}, \citenamefont {Mor{\'e}e}, \citenamefont
  {Kawashima}, \citenamefont {Akimitsu}, \citenamefont {Brown}, \citenamefont
  {Neuefeind},\ and\ \citenamefont {Louca}}]{rathnayaka}%
  \BibitemOpen
  \bibfield  {author} {\bibinfo {author} {\bibfnamefont {S.}~\bibnamefont
  {Rathnayaka}}, \bibinfo {author} {\bibfnamefont {S.}~\bibnamefont {Yano}},
  \bibinfo {author} {\bibfnamefont {J.-B.}\ \bibnamefont {Mor{\'e}e}}, \bibinfo
  {author} {\bibfnamefont {K.}~\bibnamefont {Kawashima}}, \bibinfo {author}
  {\bibfnamefont {J.}~\bibnamefont {Akimitsu}}, \bibinfo {author}
  {\bibfnamefont {C.~M.}\ \bibnamefont {Brown}}, \bibinfo {author}
  {\bibfnamefont {J.}~\bibnamefont {Neuefeind}},\ and\ \bibinfo {author}
  {\bibfnamefont {D.}~\bibnamefont {Louca}},\ }\bibfield  {title} {\bibinfo
  {title} {{Sensitivity of electronic structure to crystal distortions in
  infinite-layered LaNiO$_2$}},\ }\href
  {https://doi.org/10.1103/PhysRevB.111.014518} {\bibfield  {journal} {\bibinfo
   {journal} {Physical Review B}\ }\textbf {\bibinfo {volume} {111}},\ \bibinfo
  {pages} {014518} (\bibinfo {year} {2025})}\BibitemShut {NoStop}%
\bibitem [{\citenamefont {{Di Cataldo}}\ \emph {et~al.}(2024)\citenamefont {{Di
  Cataldo}}, \citenamefont {Worm}, \citenamefont {Tomczak}, \citenamefont
  {Si},\ and\ \citenamefont {Held}}]{dicataldo}%
  \BibitemOpen
  \bibfield  {author} {\bibinfo {author} {\bibfnamefont {S.}~\bibnamefont {{Di
  Cataldo}}}, \bibinfo {author} {\bibfnamefont {P.}~\bibnamefont {Worm}},
  \bibinfo {author} {\bibfnamefont {J.~M.}\ \bibnamefont {Tomczak}}, \bibinfo
  {author} {\bibfnamefont {L.}~\bibnamefont {Si}},\ and\ \bibinfo {author}
  {\bibfnamefont {K.}~\bibnamefont {Held}},\ }\bibfield  {title} {\bibinfo
  {title} {{Unconventional superconductivity without doping in infinite-layer
  nickelates under pressure}},\ }\href
  {https://doi.org/10.1038/s41467-024-48169-5} {\bibfield  {journal} {\bibinfo
  {journal} {Nature Communications}\ }\textbf {\bibinfo {volume} {15}},\
  \bibinfo {pages} {3952} (\bibinfo {year} {2024})}\BibitemShut {NoStop}%
\bibitem [{\citenamefont {Kitatani}\ \emph {et~al.}(2023)\citenamefont
  {Kitatani}, \citenamefont {Si}, \citenamefont {Worm}, \citenamefont
  {Tomczak}, \citenamefont {Arita},\ and\ \citenamefont {Held}}]{optimizing}%
  \BibitemOpen
  \bibfield  {author} {\bibinfo {author} {\bibfnamefont {M.}~\bibnamefont
  {Kitatani}}, \bibinfo {author} {\bibfnamefont {L.}~\bibnamefont {Si}},
  \bibinfo {author} {\bibfnamefont {P.}~\bibnamefont {Worm}}, \bibinfo {author}
  {\bibfnamefont {J.~M.}\ \bibnamefont {Tomczak}}, \bibinfo {author}
  {\bibfnamefont {R.}~\bibnamefont {Arita}},\ and\ \bibinfo {author}
  {\bibfnamefont {K.}~\bibnamefont {Held}},\ }\bibfield  {title} {\bibinfo
  {title} {{Optimizing Superconductivity: From Cuprates via Nickelates to
  Palladates}},\ }\href {https://doi.org/10.1103/PhysRevLett.130.166002}
  {\bibfield  {journal} {\bibinfo  {journal} {Physical Review Letters}\
  }\textbf {\bibinfo {volume} {130}},\ \bibinfo {pages} {166002} (\bibinfo
  {year} {2023})}\BibitemShut {NoStop}%
\bibitem [{\citenamefont {Seki}\ \emph {et~al.}(2026)\citenamefont {Seki},
  \citenamefont {Kono}, \citenamefont {Tanaka}, \citenamefont {Ushio},
  \citenamefont {Nakaoka}, \citenamefont {Ochi}, \citenamefont {Kuroki},\ and\
  \citenamefont {Sakakibara}}]{sekiPressure}%
  \BibitemOpen
  \bibfield  {author} {\bibinfo {author} {\bibfnamefont {M.}~\bibnamefont
  {Seki}}, \bibinfo {author} {\bibfnamefont {R.}~\bibnamefont {Kono}}, \bibinfo
  {author} {\bibfnamefont {N.}~\bibnamefont {Tanaka}}, \bibinfo {author}
  {\bibfnamefont {K.}~\bibnamefont {Ushio}}, \bibinfo {author} {\bibfnamefont
  {D.}~\bibnamefont {Nakaoka}}, \bibinfo {author} {\bibfnamefont
  {M.}~\bibnamefont {Ochi}}, \bibinfo {author} {\bibfnamefont {K.}~\bibnamefont
  {Kuroki}},\ and\ \bibinfo {author} {\bibfnamefont {H.}~\bibnamefont
  {Sakakibara}},\ }\href@noop {} {\bibinfo {title} {{Theoretical study of
  superconductivity in freestanding infinite-layer nickelate membranes under
  pressure: mitigation of excess correlation enhances $T_c$}}},\ \bibinfo
  {howpublished} {\href{https://arxiv.org/abs/2605.24565}{arXiv:2605.24565}}
  (\bibinfo {year} {2026})\BibitemShut {NoStop}%
\bibitem [{\citenamefont {Lu}\ \emph {et~al.}(2021)\citenamefont {Lu},
  \citenamefont {Rossi}, \citenamefont {Nag}, \citenamefont {Osada},
  \citenamefont {Li}, \citenamefont {Lee}, \citenamefont {Wang}, \citenamefont
  {Garcia-Fernandez}, \citenamefont {Agrestini}, \citenamefont {Shen},
  \citenamefont {Been}, \citenamefont {Moritz}, \citenamefont {Devereaux},
  \citenamefont {Zaanen}, \citenamefont {Hwang}, \citenamefont {Zhou},\ and\
  \citenamefont {Lee}}]{lu}%
  \BibitemOpen
  \bibfield  {author} {\bibinfo {author} {\bibfnamefont {H.}~\bibnamefont
  {Lu}}, \bibinfo {author} {\bibfnamefont {M.}~\bibnamefont {Rossi}}, \bibinfo
  {author} {\bibfnamefont {A.}~\bibnamefont {Nag}}, \bibinfo {author}
  {\bibfnamefont {M.}~\bibnamefont {Osada}}, \bibinfo {author} {\bibfnamefont
  {D.~F.}\ \bibnamefont {Li}}, \bibinfo {author} {\bibfnamefont
  {K.}~\bibnamefont {Lee}}, \bibinfo {author} {\bibfnamefont {B.~Y.}\
  \bibnamefont {Wang}}, \bibinfo {author} {\bibfnamefont {M.}~\bibnamefont
  {Garcia-Fernandez}}, \bibinfo {author} {\bibfnamefont {S.}~\bibnamefont
  {Agrestini}}, \bibinfo {author} {\bibfnamefont {Z.~X.}\ \bibnamefont {Shen}},
  \bibinfo {author} {\bibfnamefont {E.~M.}\ \bibnamefont {Been}}, \bibinfo
  {author} {\bibfnamefont {B.}~\bibnamefont {Moritz}}, \bibinfo {author}
  {\bibfnamefont {T.~P.}\ \bibnamefont {Devereaux}}, \bibinfo {author}
  {\bibfnamefont {J.}~\bibnamefont {Zaanen}}, \bibinfo {author} {\bibfnamefont
  {H.~Y.}\ \bibnamefont {Hwang}}, \bibinfo {author} {\bibfnamefont {K.-J.}\
  \bibnamefont {Zhou}},\ and\ \bibinfo {author} {\bibfnamefont {W.~S.}\
  \bibnamefont {Lee}},\ }\bibfield  {title} {\bibinfo {title} {{Magnetic
  excitations in infinite-layer nickelates}},\ }\href
  {https://doi.org/10.1126/science.abd7726} {\bibfield  {journal} {\bibinfo
  {journal} {Science}\ }\textbf {\bibinfo {volume} {373}},\ \bibinfo {pages}
  {213} (\bibinfo {year} {2021})}\BibitemShut {NoStop}%
\bibitem [{\citenamefont {Hayashida}\ \emph {et~al.}(2024)\citenamefont
  {Hayashida}, \citenamefont {Sundaramurthy}, \citenamefont {Puphal},
  \citenamefont {Garcia-Fernandez}, \citenamefont {Zhou}, \citenamefont {Fenk},
  \citenamefont {Isobe}, \citenamefont {Minola}, \citenamefont {Wu},
  \citenamefont {Suyolcu}, \citenamefont {van Aken}, \citenamefont {Keimer},\
  and\ \citenamefont {Hepting}}]{bulkrixs}%
  \BibitemOpen
  \bibfield  {author} {\bibinfo {author} {\bibfnamefont {S.}~\bibnamefont
  {Hayashida}}, \bibinfo {author} {\bibfnamefont {V.}~\bibnamefont
  {Sundaramurthy}}, \bibinfo {author} {\bibfnamefont {P.}~\bibnamefont
  {Puphal}}, \bibinfo {author} {\bibfnamefont {M.}~\bibnamefont
  {Garcia-Fernandez}}, \bibinfo {author} {\bibfnamefont {K.-J.}\ \bibnamefont
  {Zhou}}, \bibinfo {author} {\bibfnamefont {B.}~\bibnamefont {Fenk}}, \bibinfo
  {author} {\bibfnamefont {M.}~\bibnamefont {Isobe}}, \bibinfo {author}
  {\bibfnamefont {M.}~\bibnamefont {Minola}}, \bibinfo {author} {\bibfnamefont
  {Y.-M.}\ \bibnamefont {Wu}}, \bibinfo {author} {\bibfnamefont {Y.~E.}\
  \bibnamefont {Suyolcu}}, \bibinfo {author} {\bibfnamefont {P.~A.}\
  \bibnamefont {van Aken}}, \bibinfo {author} {\bibfnamefont {B.}~\bibnamefont
  {Keimer}},\ and\ \bibinfo {author} {\bibfnamefont {M.}~\bibnamefont
  {Hepting}},\ }\bibfield  {title} {\bibinfo {title} {{Investigation of spin
  excitations and charge order in bulk crystals of the infinite-layer nickelate
  LaNiO$_2$}},\ }\href {https://doi.org/10.1103/PhysRevB.109.235106} {\bibfield
   {journal} {\bibinfo  {journal} {Physical Review B}\ }\textbf {\bibinfo
  {volume} {109}},\ \bibinfo {pages} {235106} (\bibinfo {year}
  {2024})}\BibitemShut {NoStop}%
\bibitem [{\citenamefont {Metzner}\ and\ \citenamefont
  {Vollhardt}(1989)}]{infd}%
  \BibitemOpen
  \bibfield  {author} {\bibinfo {author} {\bibfnamefont {W.}~\bibnamefont
  {Metzner}}\ and\ \bibinfo {author} {\bibfnamefont {D.}~\bibnamefont
  {Vollhardt}},\ }\bibfield  {title} {\bibinfo {title} {{Correlated Lattice
  Fermions in $d=\infty$ Dimensions}},\ }\href
  {https://doi.org/10.1103/physrevlett.62.324} {\bibfield  {journal} {\bibinfo
  {journal} {Physical Review Letters}\ }\textbf {\bibinfo {volume} {62}},\
  \bibinfo {pages} {324} (\bibinfo {year} {1989})}\BibitemShut {NoStop}%
\bibitem [{\citenamefont {Georges}\ and\ \citenamefont
  {Kotliar}(1992)}]{impurity}%
  \BibitemOpen
  \bibfield  {author} {\bibinfo {author} {\bibfnamefont {A.}~\bibnamefont
  {Georges}}\ and\ \bibinfo {author} {\bibfnamefont {G.}~\bibnamefont
  {Kotliar}},\ }\bibfield  {title} {\bibinfo {title} {{Hubbard model in
  infinite dimensions}},\ }\href {https://doi.org/10.1103/PhysRevB.45.6479}
  {\bibfield  {journal} {\bibinfo  {journal} {Physical Review B}\ }\textbf
  {\bibinfo {volume} {45}},\ \bibinfo {pages} {6479} (\bibinfo {year}
  {1992})}\BibitemShut {NoStop}%
\bibitem [{\citenamefont {Georges}\ \emph {et~al.}(1996)\citenamefont
  {Georges}, \citenamefont {Kotliar}, \citenamefont {Krauth},\ and\
  \citenamefont {Rozenberg}}]{dmft}%
  \BibitemOpen
  \bibfield  {author} {\bibinfo {author} {\bibfnamefont {A.}~\bibnamefont
  {Georges}}, \bibinfo {author} {\bibfnamefont {G.}~\bibnamefont {Kotliar}},
  \bibinfo {author} {\bibfnamefont {W.}~\bibnamefont {Krauth}},\ and\ \bibinfo
  {author} {\bibfnamefont {M.~J.}\ \bibnamefont {Rozenberg}},\ }\bibfield
  {title} {\bibinfo {title} {{Dynamical mean-field theory of strongly
  correlated fermion systems and the limit of infinite dimensions}},\ }\href
  {https://doi.org/10.1103/revmodphys.68.13} {\bibfield  {journal} {\bibinfo
  {journal} {Reviews of Modern Physics}\ }\textbf {\bibinfo {volume} {68}},\
  \bibinfo {pages} {13} (\bibinfo {year} {1996})}\BibitemShut {NoStop}%
\bibitem [{\citenamefont {Maier}\ \emph {et~al.}(2005)\citenamefont {Maier},
  \citenamefont {Jarrell}, \citenamefont {Pruschke},\ and\ \citenamefont
  {Hettler}}]{RMP_cluster}%
  \BibitemOpen
  \bibfield  {author} {\bibinfo {author} {\bibfnamefont {T.}~\bibnamefont
  {Maier}}, \bibinfo {author} {\bibfnamefont {M.}~\bibnamefont {Jarrell}},
  \bibinfo {author} {\bibfnamefont {T.}~\bibnamefont {Pruschke}},\ and\
  \bibinfo {author} {\bibfnamefont {M.~H.}\ \bibnamefont {Hettler}},\
  }\bibfield  {title} {\bibinfo {title} {Quantum cluster theories},\ }\href
  {https://doi.org/10.1103/RevModPhys.77.1027} {\bibfield  {journal} {\bibinfo
  {journal} {Rev. Mod. Phys.}\ }\textbf {\bibinfo {volume} {77}},\ \bibinfo
  {pages} {1027} (\bibinfo {year} {2005})}\BibitemShut {NoStop}%
\bibitem [{\citenamefont {Rohringer}\ \emph {et~al.}(2018)\citenamefont
  {Rohringer}, \citenamefont {Hafermann}, \citenamefont {Toschi}, \citenamefont
  {Katanin}, \citenamefont {Antipov}, \citenamefont {Katsnelson}, \citenamefont
  {Lichtenstein}, \citenamefont {Rubtsov},\ and\ \citenamefont
  {Held}}]{RMP_nonlocal}%
  \BibitemOpen
  \bibfield  {author} {\bibinfo {author} {\bibfnamefont {G.}~\bibnamefont
  {Rohringer}}, \bibinfo {author} {\bibfnamefont {H.}~\bibnamefont
  {Hafermann}}, \bibinfo {author} {\bibfnamefont {A.}~\bibnamefont {Toschi}},
  \bibinfo {author} {\bibfnamefont {A.~A.}\ \bibnamefont {Katanin}}, \bibinfo
  {author} {\bibfnamefont {A.~E.}\ \bibnamefont {Antipov}}, \bibinfo {author}
  {\bibfnamefont {M.~I.}\ \bibnamefont {Katsnelson}}, \bibinfo {author}
  {\bibfnamefont {A.~I.}\ \bibnamefont {Lichtenstein}}, \bibinfo {author}
  {\bibfnamefont {A.~N.}\ \bibnamefont {Rubtsov}},\ and\ \bibinfo {author}
  {\bibfnamefont {K.}~\bibnamefont {Held}},\ }\bibfield  {title} {\bibinfo
  {title} {Diagrammatic routes to nonlocal correlations beyond dynamical mean
  field theory},\ }\href {https://doi.org/10.1103/RevModPhys.90.025003}
  {\bibfield  {journal} {\bibinfo  {journal} {Rev. Mod. Phys.}\ }\textbf
  {\bibinfo {volume} {90}},\ \bibinfo {pages} {025003} (\bibinfo {year}
  {2018})}\BibitemShut {NoStop}%
\bibitem [{\citenamefont {Ortiz}\ \emph {et~al.}(2022)\citenamefont {Ortiz},
  \citenamefont {Puphal}, \citenamefont {Klett}, \citenamefont {Hotz},
  \citenamefont {Kremer}, \citenamefont {Trepka}, \citenamefont {Hemmida},
  \citenamefont {{Krug von Nidda}}, \citenamefont {Isobe}, \citenamefont
  {Khasanov}, \citenamefont {Luetkens}, \citenamefont {Hansmann}, \citenamefont
  {Keimer}, \citenamefont {Sch{\"a}fer},\ and\ \citenamefont
  {Hepting}}]{ortizLa}%
  \BibitemOpen
  \bibfield  {author} {\bibinfo {author} {\bibfnamefont {R.~A.}\ \bibnamefont
  {Ortiz}}, \bibinfo {author} {\bibfnamefont {P.}~\bibnamefont {Puphal}},
  \bibinfo {author} {\bibfnamefont {M.}~\bibnamefont {Klett}}, \bibinfo
  {author} {\bibfnamefont {F.}~\bibnamefont {Hotz}}, \bibinfo {author}
  {\bibfnamefont {R.~K.}\ \bibnamefont {Kremer}}, \bibinfo {author}
  {\bibfnamefont {H.}~\bibnamefont {Trepka}}, \bibinfo {author} {\bibfnamefont
  {M.}~\bibnamefont {Hemmida}}, \bibinfo {author} {\bibfnamefont {H.-A.}\
  \bibnamefont {{Krug von Nidda}}}, \bibinfo {author} {\bibfnamefont
  {M.}~\bibnamefont {Isobe}}, \bibinfo {author} {\bibfnamefont
  {R.}~\bibnamefont {Khasanov}}, \bibinfo {author} {\bibfnamefont
  {H.}~\bibnamefont {Luetkens}}, \bibinfo {author} {\bibfnamefont
  {P.}~\bibnamefont {Hansmann}}, \bibinfo {author} {\bibfnamefont
  {B.}~\bibnamefont {Keimer}}, \bibinfo {author} {\bibfnamefont
  {T.}~\bibnamefont {Sch{\"a}fer}},\ and\ \bibinfo {author} {\bibfnamefont
  {M.}~\bibnamefont {Hepting}},\ }\bibfield  {title} {\bibinfo {title}
  {{Magnetic correlations in infinite-layer nickelates: An experimental and
  theoretical multimethod study}},\ }\href
  {https://doi.org/10.1103/PhysRevResearch.4.023093} {\bibfield  {journal}
  {\bibinfo  {journal} {Physical Review Research}\ }\textbf {\bibinfo {volume}
  {4}},\ \bibinfo {pages} {023093} (\bibinfo {year} {2022})}\BibitemShut
  {NoStop}%
\bibitem [{\citenamefont {Klett}\ \emph {et~al.}(2022)\citenamefont {Klett},
  \citenamefont {Hansmann},\ and\ \citenamefont {Sch{\"a}fer}}]{klettCDMFT}%
  \BibitemOpen
  \bibfield  {author} {\bibinfo {author} {\bibfnamefont {M.}~\bibnamefont
  {Klett}}, \bibinfo {author} {\bibfnamefont {P.}~\bibnamefont {Hansmann}},\
  and\ \bibinfo {author} {\bibfnamefont {T.}~\bibnamefont {Sch{\"a}fer}},\
  }\bibfield  {title} {\bibinfo {title} {{Magnetic properties and pseudogap
  formation in infinite-layer nickelates: Insights from the single-band Hubbard
  model}},\ }\href {https://doi.org/10.3389/fphy.2022.834682} {\bibfield
  {journal} {\bibinfo  {journal} {Frontiers in Physics}\ }\textbf {\bibinfo
  {volume} {10}},\ \bibinfo {pages} {834682} (\bibinfo {year}
  {2022})}\BibitemShut {NoStop}%
\bibitem [{\citenamefont {Wu}\ \emph {et~al.}(2020)\citenamefont {Wu},
  \citenamefont {{Di Sante}}, \citenamefont {Schwemmer}, \citenamefont {Hanke},
  \citenamefont {Hwang}, \citenamefont {Raghu},\ and\ \citenamefont
  {Thomale}}]{wuRPA}%
  \BibitemOpen
  \bibfield  {author} {\bibinfo {author} {\bibfnamefont {X.}~\bibnamefont
  {Wu}}, \bibinfo {author} {\bibfnamefont {D.}~\bibnamefont {{Di Sante}}},
  \bibinfo {author} {\bibfnamefont {T.}~\bibnamefont {Schwemmer}}, \bibinfo
  {author} {\bibfnamefont {W.}~\bibnamefont {Hanke}}, \bibinfo {author}
  {\bibfnamefont {H.~Y.}\ \bibnamefont {Hwang}}, \bibinfo {author}
  {\bibfnamefont {S.}~\bibnamefont {Raghu}},\ and\ \bibinfo {author}
  {\bibfnamefont {R.}~\bibnamefont {Thomale}},\ }\bibfield  {title} {\bibinfo
  {title} {{Robust $d_{x^2-y^2}$-wave superconductivity of infinite-layer
  nickelates}},\ }\href {https://doi.org/10.1103/PhysRevB.101.060504}
  {\bibfield  {journal} {\bibinfo  {journal} {Physical Review B}\ }\textbf
  {\bibinfo {volume} {101}},\ \bibinfo {pages} {060504(R)} (\bibinfo {year}
  {2020})}\BibitemShut {NoStop}%
\bibitem [{\citenamefont {Zhang}\ \emph {et~al.}(2026)\citenamefont {Zhang},
  \citenamefont {Lu},\ and\ \citenamefont {Xiang}}]{zhangPressure}%
  \BibitemOpen
  \bibfield  {author} {\bibinfo {author} {\bibfnamefont {J.-F.}\ \bibnamefont
  {Zhang}}, \bibinfo {author} {\bibfnamefont {Z.-Y.}\ \bibnamefont {Lu}},\ and\
  \bibinfo {author} {\bibfnamefont {T.}~\bibnamefont {Xiang}},\ }\href@noop {}
  {\bibinfo {title} {{Microscopic Origin of Pressure-Enhanced and Robust
  Superconductivity in Infinite-Layer La$_{0.8}$Sr$_{0.2}$NiO$_2$}}},\ \bibinfo
  {howpublished} {\href{https://arxiv.org/abs/2609.00586}{arXiv:2609.00586}}
  (\bibinfo {year} {2026})\BibitemShut {NoStop}%
\bibitem [{\citenamefont {Bickers}\ \emph {et~al.}(1989)\citenamefont
  {Bickers}, \citenamefont {Scalapino},\ and\ \citenamefont {White}}]{flex}%
  \BibitemOpen
  \bibfield  {author} {\bibinfo {author} {\bibfnamefont {N.~E.}\ \bibnamefont
  {Bickers}}, \bibinfo {author} {\bibfnamefont {D.~J.}\ \bibnamefont
  {Scalapino}},\ and\ \bibinfo {author} {\bibfnamefont {S.~R.}\ \bibnamefont
  {White}},\ }\bibfield  {title} {\bibinfo {title} {{Conserving Approximations
  for Strongly Correlated Electron Systems: Bethe-Salpeter Equation and
  Dynamics for the Two-Dimensional Hubbard Model}},\ }\href
  {https://doi.org/10.1103/physrevlett.62.961} {\bibfield  {journal} {\bibinfo
  {journal} {Physical Review Letters}\ }\textbf {\bibinfo {volume} {62}},\
  \bibinfo {pages} {961} (\bibinfo {year} {1989})}\BibitemShut {NoStop}%
\bibitem [{\citenamefont {Bickers}\ and\ \citenamefont
  {Scalapino}(1989)}]{bickers}%
  \BibitemOpen
  \bibfield  {author} {\bibinfo {author} {\bibfnamefont {N.~E.}\ \bibnamefont
  {Bickers}}\ and\ \bibinfo {author} {\bibfnamefont {D.~J.}\ \bibnamefont
  {Scalapino}},\ }\bibfield  {title} {\bibinfo {title} {{Conserving
  approximations for strongly fluctuating electron systems. I. Formalism and
  calculational approach}},\ }\href
  {https://doi.org/10.1016/0003-4916(89)90359-x} {\bibfield  {journal}
  {\bibinfo  {journal} {Annals of Physics}\ }\textbf {\bibinfo {volume}
  {193}},\ \bibinfo {pages} {206} (\bibinfo {year} {1989})}\BibitemShut
  {NoStop}%
\bibitem [{\citenamefont {Bickers}\ and\ \citenamefont
  {White}(1991)}]{bickers2}%
  \BibitemOpen
  \bibfield  {author} {\bibinfo {author} {\bibfnamefont {N.~E.}\ \bibnamefont
  {Bickers}}\ and\ \bibinfo {author} {\bibfnamefont {S.~R.}\ \bibnamefont
  {White}},\ }\bibfield  {title} {\bibinfo {title} {{Conserving approximations
  for strongly fluctuating electron systems. II. Numerical results and parquet
  extension}},\ }\href {https://doi.org/10.1103/physrevb.43.8044} {\bibfield
  {journal} {\bibinfo  {journal} {Physical Review B}\ }\textbf {\bibinfo
  {volume} {43}},\ \bibinfo {pages} {8044} (\bibinfo {year}
  {1991})}\BibitemShut {NoStop}%
\bibitem [{\citenamefont {Esirgen}\ and\ \citenamefont
  {Bickers}(1997)}]{esirgen}%
  \BibitemOpen
  \bibfield  {author} {\bibinfo {author} {\bibfnamefont {G.}~\bibnamefont
  {Esirgen}}\ and\ \bibinfo {author} {\bibfnamefont {N.~E.}\ \bibnamefont
  {Bickers}},\ }\bibfield  {title} {\bibinfo {title} {{Fluctuation-exchange
  theory for general lattice Hamiltonians}},\ }\href
  {https://doi.org/10.1103/physrevb.55.2122} {\bibfield  {journal} {\bibinfo
  {journal} {Physical Review B}\ }\textbf {\bibinfo {volume} {55}},\ \bibinfo
  {pages} {2122} (\bibinfo {year} {1997})}\BibitemShut {NoStop}%
\bibitem [{\citenamefont {Monthoux}\ and\ \citenamefont
  {Scalapino}(1994)}]{flexdw}%
  \BibitemOpen
  \bibfield  {author} {\bibinfo {author} {\bibfnamefont {P.}~\bibnamefont
  {Monthoux}}\ and\ \bibinfo {author} {\bibfnamefont {D.~J.}\ \bibnamefont
  {Scalapino}},\ }\bibfield  {title} {\bibinfo {title} {{Self-consistent
  $d_{x^2-y^2}$ pairing in a two-dimensional Hubbard model}},\ }\href
  {https://doi.org/10.1103/PhysRevLett.72.1874} {\bibfield  {journal} {\bibinfo
   {journal} {Physical Review Letters}\ }\textbf {\bibinfo {volume} {72}},\
  \bibinfo {pages} {1874} (\bibinfo {year} {1994})}\BibitemShut {NoStop}%
\bibitem [{\citenamefont {Aryasetiawan}\ \emph {et~al.}(2004)\citenamefont
  {Aryasetiawan}, \citenamefont {Imada}, \citenamefont {Georges}, \citenamefont
  {Kotliar}, \citenamefont {Biermann},\ and\ \citenamefont
  {Lichtenstein}}]{crpa}%
  \BibitemOpen
  \bibfield  {author} {\bibinfo {author} {\bibfnamefont {F.}~\bibnamefont
  {Aryasetiawan}}, \bibinfo {author} {\bibfnamefont {M.}~\bibnamefont {Imada}},
  \bibinfo {author} {\bibfnamefont {A.}~\bibnamefont {Georges}}, \bibinfo
  {author} {\bibfnamefont {G.}~\bibnamefont {Kotliar}}, \bibinfo {author}
  {\bibfnamefont {S.}~\bibnamefont {Biermann}},\ and\ \bibinfo {author}
  {\bibfnamefont {A.~I.}\ \bibnamefont {Lichtenstein}},\ }\bibfield  {title}
  {\bibinfo {title} {{Frequency-dependent local interactions and low-energy
  effective models from electronic structure calculations}},\ }\href
  {https://doi.org/10.1103/physrevb.70.195104} {\bibfield  {journal} {\bibinfo
  {journal} {Physical Review B}\ }\textbf {\bibinfo {volume} {70}},\ \bibinfo
  {pages} {195104} (\bibinfo {year} {2004})}\BibitemShut {NoStop}%
\bibitem [{sup()}]{supplemental}%
  \BibitemOpen
  \href@noop {} {}\bibinfo {howpublished} {See Supplemental Material for
  computational details, the magnetic instability at ambient pressure, and the
  four-point measurements and vertex reconstruction used in the ladder
  D$\Gamma$A pairing calculation}\BibitemShut {NoStop}%
\bibitem [{\citenamefont {Kresse}\ and\ \citenamefont
  {Furthm{\"u}ller}(1996)}]{KRESSE199615}%
  \BibitemOpen
  \bibfield  {author} {\bibinfo {author} {\bibfnamefont {G.}~\bibnamefont
  {Kresse}}\ and\ \bibinfo {author} {\bibfnamefont {J.}~\bibnamefont
  {Furthm{\"u}ller}},\ }\bibfield  {title} {\bibinfo {title} {Efficiency of
  ab-initio total energy calculations for metals and semiconductors using a
  plane-wave basis set},\ }\href {https://doi.org/10.1016/0927-0256(96)00008-0}
  {\bibfield  {journal} {\bibinfo  {journal} {Computational Materials Science}\
  }\textbf {\bibinfo {volume} {6}},\ \bibinfo {pages} {15} (\bibinfo {year}
  {1996})}\BibitemShut {NoStop}%
\bibitem [{\citenamefont {Kresse}\ and\ \citenamefont
  {Furthmüller}(1996)}]{vasp}%
  \BibitemOpen
  \bibfield  {author} {\bibinfo {author} {\bibfnamefont {G.}~\bibnamefont
  {Kresse}}\ and\ \bibinfo {author} {\bibfnamefont {J.}~\bibnamefont
  {Furthmüller}},\ }\bibfield  {title} {\bibinfo {title} {{Efficient iterative
  schemes for ab initio total-energy calculations using a plane-wave basis
  set}},\ }\href {https://doi.org/10.1103/physrevb.54.11169} {\bibfield
  {journal} {\bibinfo  {journal} {Physical Review B}\ }\textbf {\bibinfo
  {volume} {54}},\ \bibinfo {pages} {11169} (\bibinfo {year}
  {1996})}\BibitemShut {NoStop}%
\bibitem [{\citenamefont {Kresse}\ and\ \citenamefont
  {Joubert}(1999)}]{PhysRevB.59.1758}%
  \BibitemOpen
  \bibfield  {author} {\bibinfo {author} {\bibfnamefont {G.}~\bibnamefont
  {Kresse}}\ and\ \bibinfo {author} {\bibfnamefont {D.}~\bibnamefont
  {Joubert}},\ }\bibfield  {title} {\bibinfo {title} {From ultrasoft
  pseudopotentials to the projector augmented-wave method},\ }\href
  {https://doi.org/10.1103/PhysRevB.59.1758} {\bibfield  {journal} {\bibinfo
  {journal} {Phys. Rev. B}\ }\textbf {\bibinfo {volume} {59}},\ \bibinfo
  {pages} {1758} (\bibinfo {year} {1999})}\BibitemShut {NoStop}%
\bibitem [{\citenamefont {Bl{\"o}chl}(1994)}]{PhysRevB.50.17953}%
  \BibitemOpen
  \bibfield  {author} {\bibinfo {author} {\bibfnamefont {P.~E.}\ \bibnamefont
  {Bl{\"o}chl}},\ }\bibfield  {title} {\bibinfo {title} {Projector
  augmented-wave method},\ }\href {https://doi.org/10.1103/PhysRevB.50.17953}
  {\bibfield  {journal} {\bibinfo  {journal} {Phys. Rev. B}\ }\textbf {\bibinfo
  {volume} {50}},\ \bibinfo {pages} {17953} (\bibinfo {year}
  {1994})}\BibitemShut {NoStop}%
\bibitem [{\citenamefont {Perdew}\ \emph {et~al.}(1996)\citenamefont {Perdew},
  \citenamefont {Burke},\ and\ \citenamefont
  {Ernzerhof}}]{PhysRevLett.77.3865}%
  \BibitemOpen
  \bibfield  {author} {\bibinfo {author} {\bibfnamefont {J.~P.}\ \bibnamefont
  {Perdew}}, \bibinfo {author} {\bibfnamefont {K.}~\bibnamefont {Burke}},\ and\
  \bibinfo {author} {\bibfnamefont {M.}~\bibnamefont {Ernzerhof}},\ }\bibfield
  {title} {\bibinfo {title} {Generalized gradient approximation made simple},\
  }\href {https://doi.org/10.1103/PhysRevLett.77.3865} {\bibfield  {journal}
  {\bibinfo  {journal} {Phys. Rev. Lett.}\ }\textbf {\bibinfo {volume} {77}},\
  \bibinfo {pages} {3865} (\bibinfo {year} {1996})}\BibitemShut {NoStop}%
\bibitem [{\citenamefont {Mostofi}\ \emph {et~al.}(2008)\citenamefont
  {Mostofi}, \citenamefont {Yates}, \citenamefont {Lee}, \citenamefont {Souza},
  \citenamefont {Vanderbilt},\ and\ \citenamefont {Marzari}}]{wannorig}%
  \BibitemOpen
  \bibfield  {author} {\bibinfo {author} {\bibfnamefont {A.~A.}\ \bibnamefont
  {Mostofi}}, \bibinfo {author} {\bibfnamefont {J.~R.}\ \bibnamefont {Yates}},
  \bibinfo {author} {\bibfnamefont {Y.-S.}\ \bibnamefont {Lee}}, \bibinfo
  {author} {\bibfnamefont {I.}~\bibnamefont {Souza}}, \bibinfo {author}
  {\bibfnamefont {D.}~\bibnamefont {Vanderbilt}},\ and\ \bibinfo {author}
  {\bibfnamefont {N.}~\bibnamefont {Marzari}},\ }\bibfield  {title} {\bibinfo
  {title} {{wannier90: A tool for obtaining maximally-localised Wannier
  functions}},\ }\href {https://doi.org/10.1016/j.cpc.2007.11.016} {\bibfield
  {journal} {\bibinfo  {journal} {Computer Physics Communications}\ }\textbf
  {\bibinfo {volume} {178}},\ \bibinfo {pages} {685} (\bibinfo {year}
  {2008})}\BibitemShut {NoStop}%
\bibitem [{\citenamefont {Mostofi}\ \emph {et~al.}(2014)\citenamefont
  {Mostofi}, \citenamefont {Yates}, \citenamefont {Pizzi}, \citenamefont {Lee},
  \citenamefont {Souza}, \citenamefont {Vanderbilt},\ and\ \citenamefont
  {Marzari}}]{wann}%
  \BibitemOpen
  \bibfield  {author} {\bibinfo {author} {\bibfnamefont {A.~A.}\ \bibnamefont
  {Mostofi}}, \bibinfo {author} {\bibfnamefont {J.~R.}\ \bibnamefont {Yates}},
  \bibinfo {author} {\bibfnamefont {G.}~\bibnamefont {Pizzi}}, \bibinfo
  {author} {\bibfnamefont {Y.-S.}\ \bibnamefont {Lee}}, \bibinfo {author}
  {\bibfnamefont {I.}~\bibnamefont {Souza}}, \bibinfo {author} {\bibfnamefont
  {D.}~\bibnamefont {Vanderbilt}},\ and\ \bibinfo {author} {\bibfnamefont
  {N.}~\bibnamefont {Marzari}},\ }\bibfield  {title} {\bibinfo {title} {{An
  updated version of wannier90: A tool for obtaining maximally-localised
  Wannier functions}},\ }\href {https://doi.org/10.1016/j.cpc.2014.05.003}
  {\bibfield  {journal} {\bibinfo  {journal} {Computer Physics Communications}\
  }\textbf {\bibinfo {volume} {185}},\ \bibinfo {pages} {2309} (\bibinfo {year}
  {2014})}\BibitemShut {NoStop}%
\bibitem [{\citenamefont {Pizzi}\ \emph {et~al.}(2020)\citenamefont {Pizzi},
  \citenamefont {Vitale}, \citenamefont {Arita}, \citenamefont {Bl{\"{u}}gel},
  \citenamefont {Freimuth}, \citenamefont {G{\'{e}}ranton}, \citenamefont
  {Gibertini}, \citenamefont {Gresch}, \citenamefont {Johnson}, \citenamefont
  {Koretsune} \emph {et~al.}}]{pizzi2020}%
  \BibitemOpen
  \bibfield  {author} {\bibinfo {author} {\bibfnamefont {G.}~\bibnamefont
  {Pizzi}}, \bibinfo {author} {\bibfnamefont {V.}~\bibnamefont {Vitale}},
  \bibinfo {author} {\bibfnamefont {R.}~\bibnamefont {Arita}}, \bibinfo
  {author} {\bibfnamefont {S.}~\bibnamefont {Bl{\"{u}}gel}}, \bibinfo {author}
  {\bibfnamefont {F.}~\bibnamefont {Freimuth}}, \bibinfo {author}
  {\bibfnamefont {G.}~\bibnamefont {G{\'{e}}ranton}}, \bibinfo {author}
  {\bibfnamefont {M.}~\bibnamefont {Gibertini}}, \bibinfo {author}
  {\bibfnamefont {D.}~\bibnamefont {Gresch}}, \bibinfo {author} {\bibfnamefont
  {C.}~\bibnamefont {Johnson}}, \bibinfo {author} {\bibfnamefont
  {T.}~\bibnamefont {Koretsune}}, \emph {et~al.},\ }\bibfield  {title}
  {\bibinfo {title} {{Wannier90} as a community code: new features and
  applications},\ }\href {https://doi.org/10.1088/1361-648x/ab51ff} {\bibfield
  {journal} {\bibinfo  {journal} {J. Phys.: Condens. Matter}\ }\textbf
  {\bibinfo {volume} {32}},\ \bibinfo {pages} {165902} (\bibinfo {year}
  {2020})}\BibitemShut {NoStop}%
\bibitem [{\citenamefont {Marzari}\ \emph {et~al.}(2012)\citenamefont
  {Marzari}, \citenamefont {Mostofi}, \citenamefont {Yates}, \citenamefont
  {Souza},\ and\ \citenamefont {Vanderbilt}}]{marzari2012}%
  \BibitemOpen
  \bibfield  {author} {\bibinfo {author} {\bibfnamefont {N.}~\bibnamefont
  {Marzari}}, \bibinfo {author} {\bibfnamefont {A.~A.}\ \bibnamefont
  {Mostofi}}, \bibinfo {author} {\bibfnamefont {J.~R.}\ \bibnamefont {Yates}},
  \bibinfo {author} {\bibfnamefont {I.}~\bibnamefont {Souza}},\ and\ \bibinfo
  {author} {\bibfnamefont {D.}~\bibnamefont {Vanderbilt}},\ }\bibfield  {title}
  {\bibinfo {title} {Maximally localized {Wannier} functions: Theory and
  applications},\ }\href {https://doi.org/10.1103/RevModPhys.84.1419}
  {\bibfield  {journal} {\bibinfo  {journal} {Rev. Mod. Phys.}\ }\textbf
  {\bibinfo {volume} {84}},\ \bibinfo {pages} {1419} (\bibinfo {year}
  {2012})}\BibitemShut {NoStop}%
\bibitem [{\citenamefont {Qiao}\ \emph {et~al.}(2023)\citenamefont {Qiao},
  \citenamefont {Pizzi},\ and\ \citenamefont
  {Marzari}}]{Qiao2023Projectability}%
  \BibitemOpen
  \bibfield  {author} {\bibinfo {author} {\bibfnamefont {J.}~\bibnamefont
  {Qiao}}, \bibinfo {author} {\bibfnamefont {G.}~\bibnamefont {Pizzi}},\ and\
  \bibinfo {author} {\bibfnamefont {N.}~\bibnamefont {Marzari}},\ }\bibfield
  {title} {\bibinfo {title} {Projectability disentanglement for accurate and
  automated electronic-structure {Hamiltonians}},\ }\href
  {https://doi.org/10.1038/s41524-023-01146-w} {\bibfield  {journal} {\bibinfo
  {journal} {npj Comput. Mater.}\ }\textbf {\bibinfo {volume} {9}},\ \bibinfo
  {pages} {208} (\bibinfo {year} {2023})}\BibitemShut {NoStop}%
\bibitem [{\citenamefont {Miyake}\ \emph {et~al.}(2009)\citenamefont {Miyake},
  \citenamefont {Aryasetiawan},\ and\ \citenamefont {Imada}}]{crpaw}%
  \BibitemOpen
  \bibfield  {author} {\bibinfo {author} {\bibfnamefont {T.}~\bibnamefont
  {Miyake}}, \bibinfo {author} {\bibfnamefont {F.}~\bibnamefont
  {Aryasetiawan}},\ and\ \bibinfo {author} {\bibfnamefont {M.}~\bibnamefont
  {Imada}},\ }\bibfield  {title} {\bibinfo {title} {{Ab initio procedure for
  constructing effective models of correlated materials with entangled band
  structure}},\ }\href {https://doi.org/10.1103/physrevb.80.155134} {\bibfield
  {journal} {\bibinfo  {journal} {Physical Review B}\ }\textbf {\bibinfo
  {volume} {80}},\ \bibinfo {pages} {155134} (\bibinfo {year}
  {2009})}\BibitemShut {NoStop}%
\bibitem [{\citenamefont {Parcollet}\ \emph {et~al.}(2015)\citenamefont
  {Parcollet}, \citenamefont {Ferrero}, \citenamefont {Ayral}, \citenamefont
  {Hafermann}, \citenamefont {Krivenko}, \citenamefont {Messio},\ and\
  \citenamefont {Seth}}]{triqs}%
  \BibitemOpen
  \bibfield  {author} {\bibinfo {author} {\bibfnamefont {O.}~\bibnamefont
  {Parcollet}}, \bibinfo {author} {\bibfnamefont {M.}~\bibnamefont {Ferrero}},
  \bibinfo {author} {\bibfnamefont {T.}~\bibnamefont {Ayral}}, \bibinfo
  {author} {\bibfnamefont {H.}~\bibnamefont {Hafermann}}, \bibinfo {author}
  {\bibfnamefont {I.}~\bibnamefont {Krivenko}}, \bibinfo {author}
  {\bibfnamefont {L.}~\bibnamefont {Messio}},\ and\ \bibinfo {author}
  {\bibfnamefont {P.}~\bibnamefont {Seth}},\ }\bibfield  {title} {\bibinfo
  {title} {{\texttt{TRIQS}: A toolbox for research on interacting quantum
  systems}},\ }\href {https://doi.org/10.1016/j.cpc.2015.04.023} {\bibfield
  {journal} {\bibinfo  {journal} {Computer Physics Communications}\ }\textbf
  {\bibinfo {volume} {196}},\ \bibinfo {pages} {398} (\bibinfo {year}
  {2015})}\BibitemShut {NoStop}%
\bibitem [{\citenamefont {Werner}\ \emph {et~al.}(2006)\citenamefont {Werner},
  \citenamefont {Comanac}, \citenamefont {de’ Medici}, \citenamefont
  {Troyer},\ and\ \citenamefont {Millis}}]{werner}%
  \BibitemOpen
  \bibfield  {author} {\bibinfo {author} {\bibfnamefont {P.}~\bibnamefont
  {Werner}}, \bibinfo {author} {\bibfnamefont {A.}~\bibnamefont {Comanac}},
  \bibinfo {author} {\bibfnamefont {L.}~\bibnamefont {de’ Medici}}, \bibinfo
  {author} {\bibfnamefont {M.}~\bibnamefont {Troyer}},\ and\ \bibinfo {author}
  {\bibfnamefont {A.~J.}\ \bibnamefont {Millis}},\ }\bibfield  {title}
  {\bibinfo {title} {{Continuous-Time Solver for Quantum Impurity Models}},\
  }\href {https://doi.org/10.1103/physrevlett.97.076405} {\bibfield  {journal}
  {\bibinfo  {journal} {Physical Review Letters}\ }\textbf {\bibinfo {volume}
  {97}},\ \bibinfo {pages} {076405} (\bibinfo {year} {2006})}\BibitemShut
  {NoStop}%
\bibitem [{\citenamefont {Werner}\ and\ \citenamefont {Millis}(2006)}]{cthybg}%
  \BibitemOpen
  \bibfield  {author} {\bibinfo {author} {\bibfnamefont {P.}~\bibnamefont
  {Werner}}\ and\ \bibinfo {author} {\bibfnamefont {A.~J.}\ \bibnamefont
  {Millis}},\ }\bibfield  {title} {\bibinfo {title} {{Hybridization expansion
  impurity solver: General formulation and application to Kondo lattice and
  two-orbital models}},\ }\href {https://doi.org/10.1103/physrevb.74.155107}
  {\bibfield  {journal} {\bibinfo  {journal} {Physical Review B}\ }\textbf
  {\bibinfo {volume} {74}},\ \bibinfo {pages} {155107} (\bibinfo {year}
  {2006})}\BibitemShut {NoStop}%
\bibitem [{\citenamefont {Gull}\ \emph {et~al.}(2011)\citenamefont {Gull},
  \citenamefont {Millis}, \citenamefont {Lichtenstein}, \citenamefont
  {Rubtsov}, \citenamefont {Troyer},\ and\ \citenamefont {Werner}}]{gull2011}%
  \BibitemOpen
  \bibfield  {author} {\bibinfo {author} {\bibfnamefont {E.}~\bibnamefont
  {Gull}}, \bibinfo {author} {\bibfnamefont {A.~J.}\ \bibnamefont {Millis}},
  \bibinfo {author} {\bibfnamefont {A.~I.}\ \bibnamefont {Lichtenstein}},
  \bibinfo {author} {\bibfnamefont {A.~N.}\ \bibnamefont {Rubtsov}}, \bibinfo
  {author} {\bibfnamefont {M.}~\bibnamefont {Troyer}},\ and\ \bibinfo {author}
  {\bibfnamefont {P.}~\bibnamefont {Werner}},\ }\bibfield  {title} {\bibinfo
  {title} {Continuous-time {Monte Carlo} methods for quantum impurity models},\
  }\href {https://doi.org/10.1103/RevModPhys.83.349} {\bibfield  {journal}
  {\bibinfo  {journal} {Rev. Mod. Phys.}\ }\textbf {\bibinfo {volume} {83}},\
  \bibinfo {pages} {349} (\bibinfo {year} {2011})}\BibitemShut {NoStop}%
\bibitem [{\citenamefont {Seth}\ \emph {et~al.}(2016)\citenamefont {Seth},
  \citenamefont {Krivenko}, \citenamefont {Ferrero},\ and\ \citenamefont
  {Parcollet}}]{cthyb}%
  \BibitemOpen
  \bibfield  {author} {\bibinfo {author} {\bibfnamefont {P.}~\bibnamefont
  {Seth}}, \bibinfo {author} {\bibfnamefont {I.}~\bibnamefont {Krivenko}},
  \bibinfo {author} {\bibfnamefont {M.}~\bibnamefont {Ferrero}},\ and\ \bibinfo
  {author} {\bibfnamefont {O.}~\bibnamefont {Parcollet}},\ }\bibfield  {title}
  {\bibinfo {title} {{\texttt{TRIQS/cthyb}: A continuous-time quantum Monte
  Carlo hybridisation expansion solver for quantum impurity problems}},\ }\href
  {https://doi.org/10.1016/j.cpc.2015.10.023} {\bibfield  {journal} {\bibinfo
  {journal} {Computer Physics Communications}\ }\textbf {\bibinfo {volume}
  {200}},\ \bibinfo {pages} {274} (\bibinfo {year} {2016})}\BibitemShut
  {NoStop}%
\bibitem [{\citenamefont {Bulla}\ \emph {et~al.}(1998)\citenamefont {Bulla},
  \citenamefont {Hewson},\ and\ \citenamefont {Pruschke}}]{bulla1998}%
  \BibitemOpen
  \bibfield  {author} {\bibinfo {author} {\bibfnamefont {R.}~\bibnamefont
  {Bulla}}, \bibinfo {author} {\bibfnamefont {A.~C.}\ \bibnamefont {Hewson}},\
  and\ \bibinfo {author} {\bibfnamefont {T.}~\bibnamefont {Pruschke}},\
  }\bibfield  {title} {\bibinfo {title} {Numerical renormalization group
  calculations for the self-energy of the impurity {Anderson} model},\ }\href
  {https://doi.org/10.1088/0953-8984/10/37/021} {\bibfield  {journal} {\bibinfo
   {journal} {Journal of Physics: Condensed Matter}\ }\textbf {\bibinfo
  {volume} {10}},\ \bibinfo {pages} {8365} (\bibinfo {year}
  {1998})}\BibitemShut {NoStop}%
\bibitem [{\citenamefont {Hafermann}\ \emph {et~al.}(2012)\citenamefont
  {Hafermann}, \citenamefont {Patton},\ and\ \citenamefont
  {Werner}}]{hafermann2012ie}%
  \BibitemOpen
  \bibfield  {author} {\bibinfo {author} {\bibfnamefont {H.}~\bibnamefont
  {Hafermann}}, \bibinfo {author} {\bibfnamefont {K.~R.}\ \bibnamefont
  {Patton}},\ and\ \bibinfo {author} {\bibfnamefont {P.}~\bibnamefont
  {Werner}},\ }\bibfield  {title} {\bibinfo {title} {Improved estimators for
  the self-energy and vertex function in hybridization-expansion
  continuous-time quantum {Monte Carlo} simulations},\ }\href
  {https://doi.org/10.1103/PhysRevB.85.205106} {\bibfield  {journal} {\bibinfo
  {journal} {Physical Review B}\ }\textbf {\bibinfo {volume} {85}},\ \bibinfo
  {pages} {205106} (\bibinfo {year} {2012})}\BibitemShut {NoStop}%
\bibitem [{\citenamefont {Guo}(2026)}]{cthybWGDev}%
  \BibitemOpen
  \bibfield  {author} {\bibinfo {author} {\bibfnamefont {W.}~\bibnamefont
  {Guo}},\ }\href@noop {} {\bibinfo {title} {{Partition-sector improved
  estimator for \texttt{TRIQS/cthyb}}}},\ \bibinfo {howpublished}
  {\url{https://github.com/weiyiguo9/cthyb/tree/wg_dev}} (\bibinfo {year}
  {2026}),\ \bibinfo {note} {commit
  \href{https://github.com/weiyiguo9/cthyb/commit/d08be557e6862104fbcf6e767b4b89f98384ad3b}{\texttt{d08be55}}}\BibitemShut
  {NoStop}%
\bibitem [{\citenamefont {Boehnke}\ \emph {et~al.}(2011)\citenamefont
  {Boehnke}, \citenamefont {Hafermann}, \citenamefont {Ferrero}, \citenamefont
  {Lechermann},\ and\ \citenamefont {Parcollet}}]{boehnke2011legendre}%
  \BibitemOpen
  \bibfield  {author} {\bibinfo {author} {\bibfnamefont {L.}~\bibnamefont
  {Boehnke}}, \bibinfo {author} {\bibfnamefont {H.}~\bibnamefont {Hafermann}},
  \bibinfo {author} {\bibfnamefont {M.}~\bibnamefont {Ferrero}}, \bibinfo
  {author} {\bibfnamefont {F.}~\bibnamefont {Lechermann}},\ and\ \bibinfo
  {author} {\bibfnamefont {O.}~\bibnamefont {Parcollet}},\ }\bibfield  {title}
  {\bibinfo {title} {Orthogonal polynomial representation of imaginary-time
  {Green}'s functions},\ }\href {https://doi.org/10.1103/PhysRevB.84.075145}
  {\bibfield  {journal} {\bibinfo  {journal} {Physical Review B}\ }\textbf
  {\bibinfo {volume} {84}},\ \bibinfo {pages} {075145} (\bibinfo {year}
  {2011})}\BibitemShut {NoStop}%
\bibitem [{\citenamefont {Silver}\ \emph {et~al.}(1990)\citenamefont {Silver},
  \citenamefont {Sivia},\ and\ \citenamefont {Gubernatis}}]{silver1990}%
  \BibitemOpen
  \bibfield  {author} {\bibinfo {author} {\bibfnamefont {R.~N.}\ \bibnamefont
  {Silver}}, \bibinfo {author} {\bibfnamefont {D.~S.}\ \bibnamefont {Sivia}},\
  and\ \bibinfo {author} {\bibfnamefont {J.~E.}\ \bibnamefont {Gubernatis}},\
  }\bibfield  {title} {\bibinfo {title} {{Maximum-entropy method for analytic
  continuation of quantum Monte Carlo data}},\ }\href
  {https://doi.org/10.1103/PhysRevB.41.2380} {\bibfield  {journal} {\bibinfo
  {journal} {Physical Review B}\ }\textbf {\bibinfo {volume} {41}},\ \bibinfo
  {pages} {2380} (\bibinfo {year} {1990})}\BibitemShut {NoStop}%
\bibitem [{\citenamefont {Jarrell}\ and\ \citenamefont
  {Gubernatis}(1996)}]{jarrell1996}%
  \BibitemOpen
  \bibfield  {author} {\bibinfo {author} {\bibfnamefont {M.}~\bibnamefont
  {Jarrell}}\ and\ \bibinfo {author} {\bibfnamefont {J.~E.}\ \bibnamefont
  {Gubernatis}},\ }\bibfield  {title} {\bibinfo {title} {Bayesian inference and
  the analytic continuation of imaginary-time quantum {Monte Carlo} data},\
  }\href {https://doi.org/10.1016/0370-1573(95)00074-7} {\bibfield  {journal}
  {\bibinfo  {journal} {Physics Reports}\ }\textbf {\bibinfo {volume} {269}},\
  \bibinfo {pages} {133} (\bibinfo {year} {1996})}\BibitemShut {NoStop}%
\bibitem [{\citenamefont {Kraberger}\ \emph {et~al.}(2026)\citenamefont
  {Kraberger}, \citenamefont {Zingl} \emph {et~al.}}]{triqsMaxent}%
  \BibitemOpen
  \bibfield  {author} {\bibinfo {author} {\bibfnamefont {G.~J.}\ \bibnamefont
  {Kraberger}}, \bibinfo {author} {\bibfnamefont {M.}~\bibnamefont {Zingl}},
  \emph {et~al.},\ }\href@noop {} {\bibinfo {title}
  {{\texttt{TRIQS/maxent}}}},\ \bibinfo {howpublished} {version 4.0.1, Zenodo
  archive
  \href{https://doi.org/10.5281/zenodo.21691475}{10.5281/zenodo.21691475}}
  (\bibinfo {year} {2026})\BibitemShut {NoStop}%
\bibitem [{\citenamefont {Kraberger}\ \emph {et~al.}(2017)\citenamefont
  {Kraberger}, \citenamefont {Triebl}, \citenamefont {Zingl},\ and\
  \citenamefont {Aichhorn}}]{PhysRevB.96.155128}%
  \BibitemOpen
  \bibfield  {author} {\bibinfo {author} {\bibfnamefont {G.~J.}\ \bibnamefont
  {Kraberger}}, \bibinfo {author} {\bibfnamefont {R.}~\bibnamefont {Triebl}},
  \bibinfo {author} {\bibfnamefont {M.}~\bibnamefont {Zingl}},\ and\ \bibinfo
  {author} {\bibfnamefont {M.}~\bibnamefont {Aichhorn}},\ }\bibfield  {title}
  {\bibinfo {title} {Maximum entropy formalism for the analytic continuation of
  matrix-valued {Green's} functions},\ }\href
  {https://doi.org/10.1103/PhysRevB.96.155128} {\bibfield  {journal} {\bibinfo
  {journal} {Phys. Rev. B}\ }\textbf {\bibinfo {volume} {96}},\ \bibinfo
  {pages} {155128} (\bibinfo {year} {2017})}\BibitemShut {NoStop}%
\bibitem [{\citenamefont {Kavokine}\ \emph {et~al.}(2025)\citenamefont
  {Kavokine}, \citenamefont {Lu}, \citenamefont {Ayral}, \citenamefont
  {Ferrero}, \citenamefont {Wentzell},\ and\ \citenamefont
  {Parcollet}}]{ctsegKavokine2025}%
  \BibitemOpen
  \bibfield  {author} {\bibinfo {author} {\bibfnamefont {N.}~\bibnamefont
  {Kavokine}}, \bibinfo {author} {\bibfnamefont {H.}~\bibnamefont {Lu}},
  \bibinfo {author} {\bibfnamefont {T.}~\bibnamefont {Ayral}}, \bibinfo
  {author} {\bibfnamefont {M.}~\bibnamefont {Ferrero}}, \bibinfo {author}
  {\bibfnamefont {N.}~\bibnamefont {Wentzell}},\ and\ \bibinfo {author}
  {\bibfnamefont {O.}~\bibnamefont {Parcollet}},\ }\bibfield  {title} {\bibinfo
  {title} {{\texttt{CTSEG}: A segment picture quantum impurity solver based on
  \texttt{TRIQS}}},\ }\href {https://doi.org/10.21105/joss.07425} {\bibfield
  {journal} {\bibinfo  {journal} {Journal of Open Source Software}\ }\textbf
  {\bibinfo {volume} {10}},\ \bibinfo {pages} {7425} (\bibinfo {year}
  {2025})}\BibitemShut {NoStop}%
\bibitem [{\citenamefont {Lin}\ \emph {et~al.}(2022)\citenamefont {Lin},
  \citenamefont {Gawryluk}, \citenamefont {Klein}, \citenamefont {Huangfu},
  \citenamefont {Pomjakushina}, \citenamefont {von Rohr},\ and\ \citenamefont
  {Schilling}}]{glass}%
  \BibitemOpen
  \bibfield  {author} {\bibinfo {author} {\bibfnamefont {H.}~\bibnamefont
  {Lin}}, \bibinfo {author} {\bibfnamefont {D.~J.}\ \bibnamefont {Gawryluk}},
  \bibinfo {author} {\bibfnamefont {Y.~M.}\ \bibnamefont {Klein}}, \bibinfo
  {author} {\bibfnamefont {S.}~\bibnamefont {Huangfu}}, \bibinfo {author}
  {\bibfnamefont {E.}~\bibnamefont {Pomjakushina}}, \bibinfo {author}
  {\bibfnamefont {F.}~\bibnamefont {von Rohr}},\ and\ \bibinfo {author}
  {\bibfnamefont {A.}~\bibnamefont {Schilling}},\ }\bibfield  {title} {\bibinfo
  {title} {{Universal spin-glass behaviour in bulk LaNiO$_2$, PrNiO$_2$ and
  NdNiO$_2$}},\ }\href {https://doi.org/10.1088/1367-2630/ac465e} {\bibfield
  {journal} {\bibinfo  {journal} {New Journal of Physics}\ }\textbf {\bibinfo
  {volume} {24}},\ \bibinfo {pages} {013022} (\bibinfo {year}
  {2022})}\BibitemShut {NoStop}%
\bibitem [{\citenamefont {Toschi}\ \emph {et~al.}(2007)\citenamefont {Toschi},
  \citenamefont {Katanin},\ and\ \citenamefont {Held}}]{Toschi2007DGA}%
  \BibitemOpen
  \bibfield  {author} {\bibinfo {author} {\bibfnamefont {A.}~\bibnamefont
  {Toschi}}, \bibinfo {author} {\bibfnamefont {A.~A.}\ \bibnamefont
  {Katanin}},\ and\ \bibinfo {author} {\bibfnamefont {K.}~\bibnamefont
  {Held}},\ }\bibfield  {title} {\bibinfo {title} {Dynamical vertex
  approximation: A step beyond dynamical mean-field theory},\ }\href
  {https://doi.org/10.1103/PhysRevB.75.045118} {\bibfield  {journal} {\bibinfo
  {journal} {Phys. Rev. B}\ }\textbf {\bibinfo {volume} {75}},\ \bibinfo
  {pages} {045118} (\bibinfo {year} {2007})}\BibitemShut {NoStop}%
\bibitem [{\citenamefont {Rubtsov}\ \emph {et~al.}(2005)\citenamefont
  {Rubtsov}, \citenamefont {Savkin},\ and\ \citenamefont
  {Lichtenstein}}]{Rubtsov2005CTINT}%
  \BibitemOpen
  \bibfield  {author} {\bibinfo {author} {\bibfnamefont {A.~N.}\ \bibnamefont
  {Rubtsov}}, \bibinfo {author} {\bibfnamefont {V.~V.}\ \bibnamefont
  {Savkin}},\ and\ \bibinfo {author} {\bibfnamefont {A.~I.}\ \bibnamefont
  {Lichtenstein}},\ }\bibfield  {title} {\bibinfo {title} {Continuous-time
  quantum {Monte Carlo} method for fermions},\ }\href
  {https://doi.org/10.1103/PhysRevB.72.035122} {\bibfield  {journal} {\bibinfo
  {journal} {Phys. Rev. B}\ }\textbf {\bibinfo {volume} {72}},\ \bibinfo
  {pages} {035122} (\bibinfo {year} {2005})}\BibitemShut {NoStop}%
\bibitem [{\citenamefont {Wentzell}\ \emph {et~al.}(2026)\citenamefont
  {Wentzell}, \citenamefont {Simon}, \citenamefont {Menke}, \citenamefont
  {Hahn}, \citenamefont {Hampel}, \citenamefont {Parcollet}, \citenamefont
  {Kiese}, \citenamefont {Strand}, \citenamefont {{Philipp D.}}, \citenamefont
  {Coulter}, \citenamefont {Klett}, \citenamefont {Barbone},\ and\
  \citenamefont {Ferrero}}]{triqsCtint}%
  \BibitemOpen
  \bibfield  {author} {\bibinfo {author} {\bibfnamefont {N.}~\bibnamefont
  {Wentzell}}, \bibinfo {author} {\bibfnamefont {D.}~\bibnamefont {Simon}},
  \bibinfo {author} {\bibfnamefont {H.}~\bibnamefont {Menke}}, \bibinfo
  {author} {\bibfnamefont {T.}~\bibnamefont {Hahn}}, \bibinfo {author}
  {\bibfnamefont {A.}~\bibnamefont {Hampel}}, \bibinfo {author} {\bibfnamefont
  {O.}~\bibnamefont {Parcollet}}, \bibinfo {author} {\bibfnamefont
  {D.}~\bibnamefont {Kiese}}, \bibinfo {author} {\bibfnamefont {H.~U.~R.}\
  \bibnamefont {Strand}}, \bibinfo {author} {\bibnamefont {{Philipp D.}}},
  \bibinfo {author} {\bibfnamefont {J.}~\bibnamefont {Coulter}}, \bibinfo
  {author} {\bibfnamefont {M.}~\bibnamefont {Klett}}, \bibinfo {author}
  {\bibfnamefont {M.}~\bibnamefont {Barbone}},\ and\ \bibinfo {author}
  {\bibfnamefont {M.}~\bibnamefont {Ferrero}},\ }\href
  {https://doi.org/10.5281/zenodo.21793099} {\bibinfo {title}
  {{\texttt{TRIQS/ctint}: Version 4.0.2}}},\ \bibinfo {howpublished} {Zenodo
  archive
  \href{https://doi.org/10.5281/zenodo.21793099}{10.5281/zenodo.21793099}}
  (\bibinfo {year} {2026})\BibitemShut {NoStop}%
\bibitem [{\citenamefont {Strand}\ \emph {et~al.}()\citenamefont {Strand} \emph
  {et~al.}}]{strand_tprf}%
  \BibitemOpen
  \bibfield  {author} {\bibinfo {author} {\bibfnamefont {H.~U.~R.}\
  \bibnamefont {Strand}} \emph {et~al.},\ }\href
  {https://doi.org/10.5281/zenodo.2638058} {\bibinfo {title}
  {{\texttt{TRIQS/TPRF}: Two-Particle Response Function Toolbox}}},\ \bibinfo
  {howpublished} {Zenodo archive
  \href{https://doi.org/10.5281/zenodo.2638058}{10.5281/zenodo.2638058}}\BibitemShut
  {NoStop}%
\bibitem [{TPR()}]{TPRFnotation}%
  \BibitemOpen
  \bibinfo {note} {For the \texttt{TRIQS/tprf} conventions, see
  \href{https://triqs.github.io/tprf/4.0.x/theory/notation.html}{Response
  function notation},
  \href{https://triqs.github.io/tprf/4.0.x/theory/vertex.html}{Vertex
  functions}, and
  \href{https://triqs.github.io/tprf/4.0.x/theory/eliashberg.html}{Linearized
  Eliashberg equation}. The frequency-matrix normalization is illustrated by
  \href{https://github.com/TRIQS/tprf/blob/4.0.x/python/triqs_tprf/bse.py}{\texttt{solve\_local\_bse}}.}\BibitemShut
  {Stop}%
\bibitem [{\citenamefont {Kaye}\ \emph {et~al.}(2022)\citenamefont {Kaye},
  \citenamefont {Chen},\ and\ \citenamefont {Parcollet}}]{Kaye2022DLR}%
  \BibitemOpen
  \bibfield  {author} {\bibinfo {author} {\bibfnamefont {J.}~\bibnamefont
  {Kaye}}, \bibinfo {author} {\bibfnamefont {K.}~\bibnamefont {Chen}},\ and\
  \bibinfo {author} {\bibfnamefont {O.}~\bibnamefont {Parcollet}},\ }\bibfield
  {title} {\bibinfo {title} {Discrete {Lehmann} representation of imaginary
  time {Green}'s functions},\ }\href
  {https://doi.org/10.1103/PhysRevB.105.235115} {\bibfield  {journal} {\bibinfo
   {journal} {Phys. Rev. B}\ }\textbf {\bibinfo {volume} {105}},\ \bibinfo
  {pages} {235115} (\bibinfo {year} {2022})}\BibitemShut {NoStop}%
\bibitem [{\citenamefont {Kaye}\ \emph {et~al.}(2024)\citenamefont {Kaye},
  \citenamefont {Strand},\ and\ \citenamefont {Wentzell}}]{cppdlr2024}%
  \BibitemOpen
  \bibfield  {author} {\bibinfo {author} {\bibfnamefont {J.}~\bibnamefont
  {Kaye}}, \bibinfo {author} {\bibfnamefont {H.~U.~R.}\ \bibnamefont
  {Strand}},\ and\ \bibinfo {author} {\bibfnamefont {N.}~\bibnamefont
  {Wentzell}},\ }\bibfield  {title} {\bibinfo {title} {{cppdlr}: Imaginary time
  calculations using the discrete {Lehmann} representation},\ }\href
  {https://doi.org/10.21105/joss.06297} {\bibfield  {journal} {\bibinfo
  {journal} {J. Open Source Softw.}\ }\textbf {\bibinfo {volume} {9}},\
  \bibinfo {pages} {6297} (\bibinfo {year} {2024})}\BibitemShut {NoStop}%
\bibitem [{\citenamefont {Kiese}\ \emph {et~al.}(2025)\citenamefont {Kiese},
  \citenamefont {Strand}, \citenamefont {Chen}, \citenamefont {Wentzell},
  \citenamefont {Parcollet},\ and\ \citenamefont {Kaye}}]{PhysRevB.111.035135}%
  \BibitemOpen
  \bibfield  {author} {\bibinfo {author} {\bibfnamefont {D.}~\bibnamefont
  {Kiese}}, \bibinfo {author} {\bibfnamefont {H.~U.~R.}\ \bibnamefont
  {Strand}}, \bibinfo {author} {\bibfnamefont {K.}~\bibnamefont {Chen}},
  \bibinfo {author} {\bibfnamefont {N.}~\bibnamefont {Wentzell}}, \bibinfo
  {author} {\bibfnamefont {O.}~\bibnamefont {Parcollet}},\ and\ \bibinfo
  {author} {\bibfnamefont {J.}~\bibnamefont {Kaye}},\ }\bibfield  {title}
  {\bibinfo {title} {Discrete {Lehmann} representation of three-point
  functions},\ }\href {https://doi.org/10.1103/PhysRevB.111.035135} {\bibfield
  {journal} {\bibinfo  {journal} {Phys. Rev. B}\ }\textbf {\bibinfo {volume}
  {111}},\ \bibinfo {pages} {035135} (\bibinfo {year} {2025})}\BibitemShut
  {NoStop}%
\bibitem [{\citenamefont {Wentzell}\ and\ \citenamefont
  {Barbone}(2025)}]{WentzellBarbone2025CTQMC}%
  \BibitemOpen
  \bibfield  {author} {\bibinfo {author} {\bibfnamefont {N.}~\bibnamefont
  {Wentzell}}\ and\ \bibinfo {author} {\bibfnamefont {M.}~\bibnamefont
  {Barbone}},\ }\href@noop {} {\bibinfo {title} {{CTQMC Vertex Measurement
  Improvements using HPC Techniques}}},\ \bibinfo {howpublished}
  {\href{https://www.simonsfoundation.org/events/triqs-developers-workshop-2025/}{TRIQS
  Developers Meeting}, Paris, June~5} (\bibinfo {year} {2025})\BibitemShut
  {NoStop}%
\bibitem [{\citenamefont {Kaye}(2026)}]{Kaye2026CTQMC}%
  \BibitemOpen
  \bibfield  {author} {\bibinfo {author} {\bibfnamefont {J.}~\bibnamefont
  {Kaye}},\ }\href@noop {} {\bibinfo {title} {{Compressed grid sampling in
  CTQMC}}},\ \bibinfo {howpublished} {TRIQS Developers Meeting, Paris, July~1}
  (\bibinfo {year} {2026}),\ \bibinfo {note} {in collaboration with
  N.~Wentzell, C.~Zhang, and M.~Barbone}\BibitemShut {NoStop}%
\bibitem [{cti()}]{ctintDLRDev}%
  \BibitemOpen
  \bibinfo {note} {For the original two-frequency DLR measurements of the
  particle--hole and particle--particle three-point functions, see the work of
  N.~Wentzell and M.~Barbone in the
  \href{https://github.com/TRIQS/ctint/tree/DLR2D_SIMD}{\texttt{DLR2D\_SIMD}}
  branch of \texttt{TRIQS/ctint}. See also their
  \href{https://github.com/TRIQS/ctint/tree/DEV_M4_OPTIMIZATION}{\texttt{DEV\_M4\_OPTIMIZATION}}
  branch for the SIMD implementation of the three- and four-point contractions.
  J.~Kaye's \href{https://github.com/jasonkaye/cppdlr2d}{\texttt{cppdlr2d}}
  library implements the two-frequency discrete Lehmann representation of
  three-point functions. Following the implementation in
  Refs.~\cite{WentzellBarbone2025CTQMC,Kaye2026CTQMC}, we added direct
  four-point measurements on three-frequency grids to \texttt{TRIQS/ctint}. For
  production, we used the
  \href{https://github.com/weiyiguo9/ctint/tree/wg_dev_production}{\texttt{wg\_dev\_production}}
  branch of \texttt{weiyiguo9/ctint} (commit
  \href{https://github.com/weiyiguo9/ctint/commit/d999a62d4bad3841c910974be5f21abad0ef52af}{\texttt{d999a62}}),
  which runs one independent chain per MPI rank for a fixed number of cycles.
  These CT-INT calculations used the
  \href{https://github.com/TRIQS/triqs/tree/DLR2D}{\texttt{DLR2D}} branch of
  \texttt{TRIQS/triqs} (commit
  \href{https://github.com/TRIQS/triqs/commit/24e12e865483e17240924c0f0f176102273f5c74}{\texttt{24e12e8}}).
  We implemented the joint three-frequency grid, its reflection and diagonal
  augmentation, and the interpolation of four-point data in the
  \href{https://github.com/weiyiguo9/cppdlr2d/tree/mc_fit}{\texttt{mc\_fit}}
  branch of \texttt{weiyiguo9/cppdlr2d} (commit
  \href{https://github.com/weiyiguo9/cppdlr2d/commit/a2c74319a76075df2fb824f1d2bd695c259fb65a}{\texttt{a2c7431}})}\BibitemShut
  {NoStop}%
\bibitem [{\citenamefont {Mabille}\ \emph {et~al.}()\citenamefont {Mabille},
  \citenamefont {Corlay},\ and\ \citenamefont {{xtensor-stack
  contributors}}}]{xsimd}%
  \BibitemOpen
  \bibfield  {author} {\bibinfo {author} {\bibfnamefont {J.}~\bibnamefont
  {Mabille}}, \bibinfo {author} {\bibfnamefont {S.}~\bibnamefont {Corlay}},\
  and\ \bibinfo {author} {\bibnamefont {{xtensor-stack contributors}}},\
  }\href@noop {} {\bibinfo {title} {{\texttt{xsimd}}: {C++} wrappers for {SIMD}
  intrinsics and parallelized, optimized mathematical functions}},\ \bibinfo
  {howpublished} {\url{https://github.com/xtensor-stack/xsimd}},\ \bibinfo
  {note} {version 14.3.0}\BibitemShut {NoStop}%
\bibitem [{\citenamefont {Barnett}\ \emph {et~al.}(2019)\citenamefont
  {Barnett}, \citenamefont {Magland},\ and\ \citenamefont
  {af~Klinteberg}}]{Barnett2019FINUFFT}%
  \BibitemOpen
  \bibfield  {author} {\bibinfo {author} {\bibfnamefont {A.~H.}\ \bibnamefont
  {Barnett}}, \bibinfo {author} {\bibfnamefont {J.}~\bibnamefont {Magland}},\
  and\ \bibinfo {author} {\bibfnamefont {L.}~\bibnamefont {af~Klinteberg}},\
  }\bibfield  {title} {\bibinfo {title} {A parallel nonuniform fast {Fourier}
  transform library based on an ``exponential of semicircle'' kernel},\ }\href
  {https://doi.org/10.1137/18M120885X} {\bibfield  {journal} {\bibinfo
  {journal} {SIAM J. Sci. Comput.}\ }\textbf {\bibinfo {volume} {41}},\
  \bibinfo {pages} {C479} (\bibinfo {year} {2019})}\BibitemShut {NoStop}%
\bibitem [{\citenamefont {Peil}(2026)}]{DGAmoreCode}%
  \BibitemOpen
  \bibfield  {author} {\bibinfo {author} {\bibfnamefont {J.}~\bibnamefont
  {Peil}},\ }\href@noop {} {\bibinfo {title} {{DGAmore}: Multi-orbital ladder
  dynamical vertex approximation and {Eliashberg} solver}},\ \bibinfo
  {howpublished}
  {\href{https://github.com/Julpe/DGAmore}{\texttt{Julpe/DGAmore}}, version
  1.0.0, commit
  \href{https://github.com/Julpe/DGAmore/commit/25c140a41c6183cd6e9239a3692f714535a07ce8}{\texttt{25c140a4}}}
  (\bibinfo {year} {2026})\BibitemShut {NoStop}%
\bibitem [{\citenamefont {Peil}(2025)}]{Peil2025}%
  \BibitemOpen
  \bibfield  {author} {\bibinfo {author} {\bibfnamefont {J.}~\bibnamefont
  {Peil}},\ }\emph {\bibinfo {title} {Multi-orbital dynamical vertex
  approximation}},\ \href {https://doi.org/10.34726/hss.2025.130528} {Master's
  thesis},\ \bibinfo  {school} {TU Wien} (\bibinfo {year} {2025})\BibitemShut
  {NoStop}%
\bibitem [{\citenamefont {van Loon}\ and\ \citenamefont
  {Strand}(2024)}]{vanLoonStrand2024}%
  \BibitemOpen
  \bibfield  {author} {\bibinfo {author} {\bibfnamefont {E.~G. C.~P.}\
  \bibnamefont {van Loon}}\ and\ \bibinfo {author} {\bibfnamefont {H.~U.~R.}\
  \bibnamefont {Strand}},\ }\bibfield  {title} {\bibinfo {title} {Dual
  {Bethe-Salpeter} equation for the multiorbital lattice susceptibility within
  dynamical mean-field theory},\ }\href
  {https://doi.org/10.1103/PhysRevB.109.155157} {\bibfield  {journal} {\bibinfo
   {journal} {Physical Review B}\ }\textbf {\bibinfo {volume} {109}},\ \bibinfo
  {pages} {155157} (\bibinfo {year} {2024})}\BibitemShut {NoStop}%
\bibitem [{\citenamefont {Wallerberger}\ \emph {et~al.}(2019)\citenamefont
  {Wallerberger}, \citenamefont {Hausoel}, \citenamefont {Gunacker},
  \citenamefont {Kowalski}, \citenamefont {Parragh}, \citenamefont {Goth},
  \citenamefont {Held},\ and\ \citenamefont {Sangiovanni}}]{Wallerberger2019}%
  \BibitemOpen
  \bibfield  {author} {\bibinfo {author} {\bibfnamefont {M.}~\bibnamefont
  {Wallerberger}}, \bibinfo {author} {\bibfnamefont {A.}~\bibnamefont
  {Hausoel}}, \bibinfo {author} {\bibfnamefont {P.}~\bibnamefont {Gunacker}},
  \bibinfo {author} {\bibfnamefont {A.}~\bibnamefont {Kowalski}}, \bibinfo
  {author} {\bibfnamefont {N.}~\bibnamefont {Parragh}}, \bibinfo {author}
  {\bibfnamefont {F.}~\bibnamefont {Goth}}, \bibinfo {author} {\bibfnamefont
  {K.}~\bibnamefont {Held}},\ and\ \bibinfo {author} {\bibfnamefont
  {G.}~\bibnamefont {Sangiovanni}},\ }\bibfield  {title} {\bibinfo {title}
  {{w2dynamics}: Local one- and two-particle quantities from dynamical mean
  field theory},\ }\href {https://doi.org/10.1016/j.cpc.2018.09.007} {\bibfield
   {journal} {\bibinfo  {journal} {Comput. Phys. Commun.}\ }\textbf {\bibinfo
  {volume} {235}},\ \bibinfo {pages} {388} (\bibinfo {year}
  {2019})}\BibitemShut {NoStop}%
\bibitem [{\citenamefont {Kitatani}\ \emph {et~al.}(2019)\citenamefont
  {Kitatani}, \citenamefont {Sch{\"a}fer}, \citenamefont {Aoki},\ and\
  \citenamefont {Held}}]{Kitatani2019Pairing}%
  \BibitemOpen
  \bibfield  {author} {\bibinfo {author} {\bibfnamefont {M.}~\bibnamefont
  {Kitatani}}, \bibinfo {author} {\bibfnamefont {T.}~\bibnamefont
  {Sch{\"a}fer}}, \bibinfo {author} {\bibfnamefont {H.}~\bibnamefont {Aoki}},\
  and\ \bibinfo {author} {\bibfnamefont {K.}~\bibnamefont {Held}},\ }\bibfield
  {title} {\bibinfo {title} {Why the critical temperature of high-{$T_{\rm c}$}
  cuprate superconductors is so low: The importance of the dynamical vertex
  structure},\ }\href {https://doi.org/10.1103/PhysRevB.99.041115} {\bibfield
  {journal} {\bibinfo  {journal} {Phys. Rev. B}\ }\textbf {\bibinfo {volume}
  {99}},\ \bibinfo {pages} {041115(R)} (\bibinfo {year} {2019})}\BibitemShut
  {NoStop}%
\bibitem [{\citenamefont {Hirayama}\ \emph {et~al.}(2018)\citenamefont
  {Hirayama}, \citenamefont {Yamaji}, \citenamefont {Misawa},\ and\
  \citenamefont {Imada}}]{cRPA_Cuprate_2018}%
  \BibitemOpen
  \bibfield  {author} {\bibinfo {author} {\bibfnamefont {M.}~\bibnamefont
  {Hirayama}}, \bibinfo {author} {\bibfnamefont {Y.}~\bibnamefont {Yamaji}},
  \bibinfo {author} {\bibfnamefont {T.}~\bibnamefont {Misawa}},\ and\ \bibinfo
  {author} {\bibfnamefont {M.}~\bibnamefont {Imada}},\ }\bibfield  {title}
  {\bibinfo {title} {Ab initio effective hamiltonians for cuprate
  superconductors},\ }\href {https://doi.org/10.1103/PhysRevB.98.134501}
  {\bibfield  {journal} {\bibinfo  {journal} {Phys. Rev. B}\ }\textbf {\bibinfo
  {volume} {98}},\ \bibinfo {pages} {134501} (\bibinfo {year}
  {2018})}\BibitemShut {NoStop}%
\bibitem [{\citenamefont {Mor{\'e}e}\ \emph {et~al.}(2022)\citenamefont
  {Mor{\'e}e}, \citenamefont {Hirayama}, \citenamefont {Schmid}, \citenamefont
  {Yamaji},\ and\ \citenamefont {Imada}}]{cRPA_Cuprates_2022}%
  \BibitemOpen
  \bibfield  {author} {\bibinfo {author} {\bibfnamefont {J.-B.}\ \bibnamefont
  {Mor{\'e}e}}, \bibinfo {author} {\bibfnamefont {M.}~\bibnamefont {Hirayama}},
  \bibinfo {author} {\bibfnamefont {M.~T.}\ \bibnamefont {Schmid}}, \bibinfo
  {author} {\bibfnamefont {Y.}~\bibnamefont {Yamaji}},\ and\ \bibinfo {author}
  {\bibfnamefont {M.}~\bibnamefont {Imada}},\ }\bibfield  {title} {\bibinfo
  {title} {Ab initio low-energy effective hamiltonians for the high-temperature
  superconducting cuprates
  ${\mathrm{bi}}_{2}{\mathrm{sr}}_{2}{\mathrm{cuo}}_{6},$
  ${\mathrm{bi}}_{2}{\mathrm{sr}}_{2}{\mathrm{cacu}}_{2}{\mathrm{o}}_{8},$
  ${\mathrm{hgba}}_{2}{\mathrm{cuo}}_{4},$ and ${\mathrm{cacuo}}_{2}$},\ }\href
  {https://doi.org/10.1103/PhysRevB.106.235150} {\bibfield  {journal} {\bibinfo
   {journal} {Phys. Rev. B}\ }\textbf {\bibinfo {volume} {106}},\ \bibinfo
  {pages} {235150} (\bibinfo {year} {2022})}\BibitemShut {NoStop}%
\bibitem [{\citenamefont {Sun}\ \emph {et~al.}(2025)\citenamefont {Sun},
  \citenamefont {Jiang}, \citenamefont {Xia}, \citenamefont {Hao},
  \citenamefont {Yan}, \citenamefont {Wang}, \citenamefont {Li}, \citenamefont
  {Liu}, \citenamefont {Ding}, \citenamefont {Liu}, \citenamefont {Liu},
  \citenamefont {Liu}, \citenamefont {Chen}, \citenamefont {Shen},\ and\
  \citenamefont {Nie}}]{arpes}%
  \BibitemOpen
  \bibfield  {author} {\bibinfo {author} {\bibfnamefont {W.}~\bibnamefont
  {Sun}}, \bibinfo {author} {\bibfnamefont {Z.}~\bibnamefont {Jiang}}, \bibinfo
  {author} {\bibfnamefont {C.}~\bibnamefont {Xia}}, \bibinfo {author}
  {\bibfnamefont {B.}~\bibnamefont {Hao}}, \bibinfo {author} {\bibfnamefont
  {S.}~\bibnamefont {Yan}}, \bibinfo {author} {\bibfnamefont {M.}~\bibnamefont
  {Wang}}, \bibinfo {author} {\bibfnamefont {Y.}~\bibnamefont {Li}}, \bibinfo
  {author} {\bibfnamefont {H.}~\bibnamefont {Liu}}, \bibinfo {author}
  {\bibfnamefont {J.}~\bibnamefont {Ding}}, \bibinfo {author} {\bibfnamefont
  {J.}~\bibnamefont {Liu}}, \bibinfo {author} {\bibfnamefont {Z.}~\bibnamefont
  {Liu}}, \bibinfo {author} {\bibfnamefont {J.}~\bibnamefont {Liu}}, \bibinfo
  {author} {\bibfnamefont {H.}~\bibnamefont {Chen}}, \bibinfo {author}
  {\bibfnamefont {D.}~\bibnamefont {Shen}},\ and\ \bibinfo {author}
  {\bibfnamefont {Y.}~\bibnamefont {Nie}},\ }\bibfield  {title} {\bibinfo
  {title} {{Electronic structure of superconducting infinite-layer lanthanum
  nickelates}},\ }\href {https://doi.org/10.1126/sciadv.adr5116} {\bibfield
  {journal} {\bibinfo  {journal} {Science Advances}\ }\textbf {\bibinfo
  {volume} {11}},\ \bibinfo {pages} {eadr5116} (\bibinfo {year}
  {2025})}\BibitemShut {NoStop}%
\bibitem [{\citenamefont {Wang}\ \emph
  {et~al.}(2020{\natexlab{b}})\citenamefont {Wang}, \citenamefont {Kang},
  \citenamefont {Miao},\ and\ \citenamefont {Kotliar}}]{wangyl2020}%
  \BibitemOpen
  \bibfield  {author} {\bibinfo {author} {\bibfnamefont {Y.}~\bibnamefont
  {Wang}}, \bibinfo {author} {\bibfnamefont {C.-J.}\ \bibnamefont {Kang}},
  \bibinfo {author} {\bibfnamefont {H.}~\bibnamefont {Miao}},\ and\ \bibinfo
  {author} {\bibfnamefont {G.}~\bibnamefont {Kotliar}},\ }\bibfield  {title}
  {\bibinfo {title} {Hund's metal physics: From ${\mathrm{srnio}}_{2}$ to
  ${\mathrm{lanio}}_{2}$},\ }\href
  {https://doi.org/10.1103/PhysRevB.102.161118} {\bibfield  {journal} {\bibinfo
   {journal} {Phys. Rev. B}\ }\textbf {\bibinfo {volume} {102}},\ \bibinfo
  {pages} {161118(R)} (\bibinfo {year} {2020}{\natexlab{b}})}\BibitemShut
  {NoStop}%
\bibitem [{\citenamefont {Lane}\ \emph {et~al.}(2023)\citenamefont {Lane},
  \citenamefont {Zhang}, \citenamefont {Barbiellini}, \citenamefont
  {Markiewicz}, \citenamefont {Bansil}, \citenamefont {Sun},\ and\
  \citenamefont {Zhu}}]{gtype}%
  \BibitemOpen
  \bibfield  {author} {\bibinfo {author} {\bibfnamefont {C.}~\bibnamefont
  {Lane}}, \bibinfo {author} {\bibfnamefont {R.}~\bibnamefont {Zhang}},
  \bibinfo {author} {\bibfnamefont {B.}~\bibnamefont {Barbiellini}}, \bibinfo
  {author} {\bibfnamefont {R.~S.}\ \bibnamefont {Markiewicz}}, \bibinfo
  {author} {\bibfnamefont {A.}~\bibnamefont {Bansil}}, \bibinfo {author}
  {\bibfnamefont {J.}~\bibnamefont {Sun}},\ and\ \bibinfo {author}
  {\bibfnamefont {J.-X.}\ \bibnamefont {Zhu}},\ }\bibfield  {title} {\bibinfo
  {title} {{Competing incommensurate spin fluctuations and magnetic excitations
  in infinite-layer nickelate superconductors}},\ }\href
  {https://doi.org/10.1038/s42005-023-01213-0} {\bibfield  {journal} {\bibinfo
  {journal} {Communications Physics}\ }\textbf {\bibinfo {volume} {6}},\
  \bibinfo {pages} {90} (\bibinfo {year} {2023})}\BibitemShut {NoStop}%
\bibitem [{\citenamefont {Han}\ \emph {et~al.}(2018)\citenamefont {Han},
  \citenamefont {Chakrabarti},\ and\ \citenamefont {Haule}}]{hanCRPA2018}%
  \BibitemOpen
  \bibfield  {author} {\bibinfo {author} {\bibfnamefont {Q.}~\bibnamefont
  {Han}}, \bibinfo {author} {\bibfnamefont {B.}~\bibnamefont {Chakrabarti}},\
  and\ \bibinfo {author} {\bibfnamefont {K.}~\bibnamefont {Haule}},\
  }\href@noop {} {\bibinfo {title} {{Investigation into the inadequacy of cRPA
  in reproducing screening in strongly correlated systems}}},\ \bibinfo
  {howpublished} {\href{https://arxiv.org/abs/1810.06116}{arXiv:1810.06116}}
  (\bibinfo {year} {2018})\BibitemShut {NoStop}%
\bibitem [{\citenamefont {Honerkamp}\ \emph {et~al.}(2018)\citenamefont
  {Honerkamp}, \citenamefont {Shinaoka}, \citenamefont {Assaad},\ and\
  \citenamefont {Werner}}]{PhysRevB.98.235151}%
  \BibitemOpen
  \bibfield  {author} {\bibinfo {author} {\bibfnamefont {C.}~\bibnamefont
  {Honerkamp}}, \bibinfo {author} {\bibfnamefont {H.}~\bibnamefont {Shinaoka}},
  \bibinfo {author} {\bibfnamefont {F.~F.}\ \bibnamefont {Assaad}},\ and\
  \bibinfo {author} {\bibfnamefont {P.}~\bibnamefont {Werner}},\ }\bibfield
  {title} {\bibinfo {title} {Limitations of constrained random phase
  approximation downfolding},\ }\href
  {https://doi.org/10.1103/PhysRevB.98.235151} {\bibfield  {journal} {\bibinfo
  {journal} {Phys. Rev. B}\ }\textbf {\bibinfo {volume} {98}},\ \bibinfo
  {pages} {235151} (\bibinfo {year} {2018})}\BibitemShut {NoStop}%
\bibitem [{\citenamefont {Carta}\ \emph {et~al.}(2026)\citenamefont {Carta},
  \citenamefont {Timrov}, \citenamefont {Beck},\ and\ \citenamefont
  {Ederer}}]{nkm7-wycf}%
  \BibitemOpen
  \bibfield  {author} {\bibinfo {author} {\bibfnamefont {A.}~\bibnamefont
  {Carta}}, \bibinfo {author} {\bibfnamefont {I.}~\bibnamefont {Timrov}},
  \bibinfo {author} {\bibfnamefont {S.}~\bibnamefont {Beck}},\ and\ \bibinfo
  {author} {\bibfnamefont {C.}~\bibnamefont {Ederer}},\ }\bibfield  {title}
  {\bibinfo {title} {Bridging constrained random-phase approximation and linear
  response theory for computing hubbard parameters},\ }\href
  {https://doi.org/10.1103/nkm7-wycf} {\bibfield  {journal} {\bibinfo
  {journal} {Phys. Rev. Lett.}\ }\textbf {\bibinfo {volume} {137}},\ \bibinfo
  {pages} {046503} (\bibinfo {year} {2026})}\BibitemShut {NoStop}%
\bibitem [{\citenamefont {Deng}\ \emph {et~al.}(2026)\citenamefont {Deng},
  \citenamefont {Kitatani}, \citenamefont {Jiang}, \citenamefont {Guo},
  \citenamefont {Witt}, \citenamefont {Zhang}, \citenamefont {Wu},
  \citenamefont {Jiang}, \citenamefont {Held},\ and\ \citenamefont
  {Si}}]{siliang_prl2026}%
  \BibitemOpen
  \bibfield  {author} {\bibinfo {author} {\bibfnamefont {C.}~\bibnamefont
  {Deng}}, \bibinfo {author} {\bibfnamefont {M.}~\bibnamefont {Kitatani}},
  \bibinfo {author} {\bibfnamefont {G.}~\bibnamefont {Jiang}}, \bibinfo
  {author} {\bibfnamefont {S.}~\bibnamefont {Guo}}, \bibinfo {author}
  {\bibfnamefont {N.}~\bibnamefont {Witt}}, \bibinfo {author} {\bibfnamefont
  {A.}~\bibnamefont {Zhang}}, \bibinfo {author} {\bibfnamefont
  {W.}~\bibnamefont {Wu}}, \bibinfo {author} {\bibfnamefont {M.}~\bibnamefont
  {Jiang}}, \bibinfo {author} {\bibfnamefont {K.}~\bibnamefont {Held}},\ and\
  \bibinfo {author} {\bibfnamefont {L.}~\bibnamefont {Si}},\ }\bibfield
  {title} {\bibinfo {title} {Heterostructuring as gateway to electron doping of
  nickelate superconductors},\ }\href {https://doi.org/10.1103/qp4p-x6g3}
  {\bibfield  {journal} {\bibinfo  {journal} {Phys. Rev. Lett.}\ }\textbf
  {\bibinfo {volume} {137}},\ \bibinfo {pages} {086004} (\bibinfo {year}
  {2026})}\BibitemShut {NoStop}%
\bibitem [{\citenamefont {Sakakibara}\ \emph {et~al.}(2020)\citenamefont
  {Sakakibara}, \citenamefont {Usui}, \citenamefont {Suzuki}, \citenamefont
  {Kotani}, \citenamefont {Aoki},\ and\ \citenamefont {Kuroki}}]{sakakibara}%
  \BibitemOpen
  \bibfield  {author} {\bibinfo {author} {\bibfnamefont {H.}~\bibnamefont
  {Sakakibara}}, \bibinfo {author} {\bibfnamefont {H.}~\bibnamefont {Usui}},
  \bibinfo {author} {\bibfnamefont {K.}~\bibnamefont {Suzuki}}, \bibinfo
  {author} {\bibfnamefont {T.}~\bibnamefont {Kotani}}, \bibinfo {author}
  {\bibfnamefont {H.}~\bibnamefont {Aoki}},\ and\ \bibinfo {author}
  {\bibfnamefont {K.}~\bibnamefont {Kuroki}},\ }\bibfield  {title} {\bibinfo
  {title} {{Model Construction and a Possibility of Cupratelike Pairing in a
  New $d^9$ Nickelate Superconductor (Nd,Sr)NiO$_2$}},\ }\href
  {https://doi.org/10.1103/PhysRevLett.125.077003} {\bibfield  {journal}
  {\bibinfo  {journal} {Physical Review Letters}\ }\textbf {\bibinfo {volume}
  {125}},\ \bibinfo {pages} {077003} (\bibinfo {year} {2020})}\BibitemShut
  {NoStop}%
\end{thebibliography}
\end{document}